\documentclass[aps,prb,twocolumn,superscriptaddress,10pt]{revtex4-2}
\usepackage{bm}
\usepackage{amsmath}
\usepackage{amssymb}
\usepackage{booktabs}
\usepackage{xcolor}
\usepackage{graphicx}
\usepackage{tikz}
\usetikzlibrary{decorations.markings,decorations.pathmorphing}

\newcommand{\eff}{\mathrm{eff}}
\newcommand{\HF}{\mathrm{HF}}
\newcommand{\bra}[1]{\langle #1|}
\newcommand{\ket}[1]{|#1\rangle}
\newcommand{\braket}[2]{\langle #1|#2\rangle}
\newcommand{\no}[1]{:\!#1\!:}
\newcommand{\cF}{\mathcal F}

\newcommand{\cell}[2]{\parbox[t]{#1}{\raggedright #2\strut}}

\begin{document}

\title{Bosonization, Quantum Geometry, and Nonreciprocal Plasmons\\
in Inversion- and Time-Reversal-Breaking One-Dimensional Metals}

\author{Miguel A. Cazalilla}
\affiliation{Donostia International Physics Center (DIPC), 20018 Donostia-San Sebastian, Spain}
\affiliation{Ikerbasque, Basque Foundation for Science, 48013 Bilbao, Spain}

\date{\today}

\begin{abstract}
In one-dimensional (1D) metals breaking both inversion ($\mathcal P$) and time reversal
($\mathcal T$), plasmons acquire a nonreciprocal dispersion and
damping. We apply bosonization to a
multi-band 1D metal, in which Bloch band geometry enters  through the form
factors of the band-projected density.  By normal ordering the interaction, we first separate the  Hartree-Fock self-energy from a residual vertex. The  Hartree-Fock band is asymmetric, and its Fermi points $k_{F,R}$ and $k_{F,L}\neq-k_{F,R}$ are fixed self-consistently by requiring zero ground-state current. Bosonizing with gauge-invariant
(Wannier-dressed) chiral fields, we show that (i) exchange
makes the intra- and interbranch couplings differ ($g_4\neq g_2$),
geometrically renormalizing the Drude weight; and (ii) at the Gaussian level,
the nonreciprocal splitting is $\omega(q)-\omega(-q)=\Delta
v\,q+(\Delta\tilde\gamma/12-V_{\rm QM}\mathcal G)q^3+\cdots$, where $\Delta v$ and
$\Delta\tilde\gamma$ are the velocity and cubic-dispersion asymmetries of the
Hartree-Fock band, $\mathcal G=(g_R-g_L)/2\pi\hbar$ is the quantum-metric
dipole (QMD), and $V_{\rm QM}$ is the
long-wavelength interaction.  The
chirality-dependent cubic operators that control the nonreciprocal plasmon damping are also derived. Generally, the QMD term is hard to isolate from
other corrections: $\Delta v$ dominates as $q\to 0$, 
and at $O(q^3)$ the QMD term
competes with $\Delta\tilde\gamma$ and one-loop corrections from cubic and higher
operators, small only if the plasmon is much faster than the carriers. For the
Coulomb interaction, the QMD term is only logarithmically enhanced over the other
$O(q^3)$ terms. In the chain of Arora, Rudner, and Song with short-range interactions, $\Delta v$ dominates and the $O(q^3)$ terms lie below the curvature linewidth. Finally, we discuss the Hartree-Fock terms required for different input band structures.
\end{abstract}

\maketitle

%=====================================================================
\section{Introduction}
%=====================================================================

Bosonization is a cornerstone of our understanding of one-dimensional (1D) interacting
quantum systems~\cite{Haldane,GNT,Giamarchi}. It rests on an exact correspondence between the
low-energy excitations of a broad class of interacting 1D  models---Tomonaga-Luttinger
liquids (TLLs)---and a system of weakly interacting or non-interacting bosons
(referred to as plasmons or phonons, depending on the range of the interaction). Taking the TLL as a starting
point and incorporating operators that are non-Gaussian in the bosonic fields makes it possible
to analyze phase transitions to other (possibly gapped) states~\cite{Haldane1982,GNT,Giamarchi,Cazalilla_rmp}, as well as the plasmon
dispersion and damping non-perturbatively~\cite{Pereira2006,Sirker2008,ISG}.

Beyond the single-particle dispersion $\epsilon_n(k)$, one ingredient has remained largely
absent from most treatments of 1D bosonization, namely the geometry of the Bloch eigenstates,
\begin{equation}
  \Psi_{n,k}(x)=\braket{x}{\Psi_{n,k}}=\frac{e^{ikx}}{\sqrt N}\,u_{n,k}(x).
  \label{eq:Bloch}
\end{equation}
The geometry is encoded in the cell-periodic envelopes $u_{n,k}(x)=\braket{x}{u_{n,k}}$, where
$u_{n,k}(x+R_j)=u_{n,k}(x)$, $R_j=ja$ ($j=0,\dots,N-1$), $L=Na$ is the length of the chain, $n$ is
the band index, and $k\in$1BZ, i.e.\ the first Brillouin zone 1BZ $\equiv[-\pi/a,\pi/a)$. When both
$\mathcal P$ and $\mathcal T$ are broken, the envelopes at $k$ and $-k$ are inequivalent even if the
band dispersion is tuned to be symmetric, i.e.\  $\epsilon_n(k)=\epsilon_n(-k)$. As we show below, in a TLL
quantum geometry mostly enters through non-universal prefactors or through operators that are
irrelevant in the renormalization-group sense, which may explain why this subject has received little
attention so far. However, being irrelevant does not mean it is not important.
The leading non-Gaussian geometric corrections are cubic in the boson fields. In particular, the
asymmetric backscattering vertex generates a cubic operator of scaling dimension $3$, with the
same scaling dimension as the band-curvature terms that underlie the theory of non-linear
Luttinger liquids~\cite{Pereira2006,imambekov2009,ISG}, whereas the intra-branch
gradient of the quantum metric enters with two additional spatial derivatives (scaling
dimension $5$). Such terms control the plasmon lifetime, the threshold singularities of the
spectral functions and the relaxation of the liquid, none of which the quadratic TLL Hamiltonian
can describe.

What geometry adds is chirality-dependent coefficients:
In a $\mathcal P$- and $\mathcal T$-breaking crystal it makes the plasmon dispersion, and the non-linear effects themselves, nonreciprocal~\cite{ARS,Dutta2023,Dutta2024}. In this context, Arora, Rudner, and Song (ARS)~\cite{ARS} recently analyzed  the plasmon dispersion within the random phase
approximation (RPA)  for 1D $\mathcal P$-breaking metallic magnets. They found
that plasmons in such systems can acquire a nonreciprocal dispersion and  traced one of the asymmetry sources to the quantum metric dipole (QMD)~\cite{Gao2019},
which has also been invoked to explain nonreciprocal nonlinear transport, 
such as the electric magnetochiral anisotropy of noncentrosymmetric polar materials~\cite{Fontana2025}. 
For a single band in 1D at $T=0$ the QMD is defined as
$\mathcal G=\Delta g/2\pi\hbar$ where $\Delta g=g_n(k_{F,R})-g_n(k_{F,L})\neq0$ ($k_{F,R/L}$ being the position of the Fermi points within the 1BZ, see below), and
\begin{equation}
  \begin{split}
g_n(k)&=\bra{\partial_ku_{n,k}}\big(1-\ket{u_{n,k}}\bra{u_{n,k}}\big)\ket{\partial_ku_{n,k}}\\
  &=\braket{\partial_ku_{n,k}}{\partial_ku_{n,k}}-A_n^2(k)
  \end{split}
  \label{eq:metric}
\end{equation}
is the gauge-invariant Fubini--Study metric~\cite{cheng2013,Kitamura2026}. In the same
definition, we have also introduced $A_n(k)=i\braket{u_{n,k}}{\partial_ku_{n,k}}$, which is
the Berry connection~\cite{Zak,cheng2013}. From the high-frequency expansion of the intraband Lindhard function,
ARS found the QMD to yield an $O(q^3)$ nonreciprocal correction to the plasmon dispersion. In addition to $\mathcal P$- and $\mathcal T$-breaking systems, nonreciprocal plasmons have also
been predicted in current driven carbon nanotubes by  Rodr\'{\i}guez-Echarri et al.~\cite{RodriguezEcharri2026}.

In this article, we revisit the nonreciprocity of the plasmon properties in 1D systems lacking $\mathcal P$ and $\mathcal T$  by extending the bosonization formalism to bands with non-trivial quantum geometry. Bosonization is often believed to lead to the same results as RPA. However, as we argue below, the latter omits exchange (i.e. Hartree-Fock)
corrections and backscattering (i.e. the $g_1$ channel of $g$-ology~\cite{Solyom,Giamarchi}, see Fig.~\ref{fig:gology}). In a
spin-polarized multi-band crystal with non-trivial  geometry, retaining them modifies the
description of the low-energy physics in several ways. In the following, we list the main modifications, which are the main results of this work, and provide an outline of the rest of the article:
\begin{enumerate}
\item \textbf{Band geometry enters only through form factors.} All geometric effects follow from the
overlaps $\braket{u_{n,k+q}}{u_{m,k}}$ in the band-projected density. However, the Berry connection relates
band coordinates to positions and, because it is not gauge invariant, enters physical results only
through gauge-invariant combinations such as the Zak and Pancharatnam phases. We build an auxiliary
Luttinger model (LM) using band fermions dressed with a Berry-phase Wilson line and a Zak-phase term
(Wannier dressing), so that all operators are manifestly gauge invariant. The Wannier center
$\bar x=\gamma_{\rm Zak}a/2\pi$ cancels from the interaction and from the plasmon spectrum, but it
sets the polarization of the carriers and the end charges of an open chain
(see Secs.~\ref{sec:auxLM}--\ref{sec:Efield}).
\item \textbf{Hartree-Fock  band dispersion:} Normal ordering the
antisymmetrized, band-projected interaction with respect to the carriers' Fermi sea yields a
Hartree-Fock dispersion $E_n(k)$ that is asymmetric when $\mathcal P$ and $\mathcal T$ are broken.
Its Fermi points $k_{F,R}$, $k_{F,L}$ are not related by symmetry; they are fixed
non-perturbatively by the density and by the absence of a ground-state current, which requires
equal chemical potentials at both Fermi points (see Sec.~\ref{sec:model}). Bosonization is carried out
around these asymmetric Fermi points (see Sec.~\ref{sec:boson}).
\item \textbf{Geometric corrections to g-ology:} The Fermi-sea exchange generates a
geometric correction $\delta g^{G}_{4,\alpha}$ to the intra-branch coupling. For spinless
fermions $g_1$ enters both the interbranch coupling $g_2^{\eff}=g_2-g_1$ and the Hartree-Fock correction to the Fermi velocity. Consequently, the 
phase stiffness $v_J$ and the splitting $\Delta\omega(q)$ are independent of $g_1$, which only enters
 the density stiffness $v_N$ (see Secs.~\ref{sec:Fveccurv}
 and \ref{sec:plasmon}).
\item \textbf{Umklapp and backscattering:} The matrix elements  for these processes carry the overlap
$|\braket{u_{k_{F,L}}}{u_{k_{F,R}}}|$. We show that the gauge-invariant position of a pinned commensurate
density wave is fixed by $\tfrac12(\Gamma_{\rm occ}-\Gamma_{\rm emp}-\gamma_{\rm Zak})$, a
combination of two Pancharatnam phases and the Zak phase (see Secs.~\ref{sec:2kF} and
\ref{sec:vertex}).
\item \textbf{Geometric Curvature Corrections:} band curvature, the gradient of the metric and the
asymmetric backscattering overlap yield chirality-dependent cubic boson operators, which control
the nonreciprocal damping of the plasmon (see Sec.~\ref{sec:ARS-cubic}). The 
calculation of the plasmon self-energy that includes these effects will be pursued elsewhere~\cite{unpub}. 
Here we focus on the plasmon properties at the Gaussian level, and estimate when the one-loop corrections can be neglected (see Sec.~\ref{sec:NRPlasmon}).
\item \textbf{Input band structure:} Which Hartree-Fock  (HF) self-energies must be added depends on
what the input bands already contain. For example, for quasiparticle bands of the doped crystal (e.g.\ from Hartree-Fock or
hybrid-functional calculations at the filling of interest) no HF corrections are needed. However, for quasiparticle bands of the undoped crystal  we must account for the  exchange  with the carriers. And for bare bands,  Fermi-sea and  interband exchange are needed (see the discussion in Sec.~\ref{sec:dc}).
\item \textbf{Deformed Kac-Moody algebra:} The
band-projected chiral currents still obey a $U(1)$ Kac-Moody algebra, with Schwinger term
multiplied by $1-g_n(k) q^2$ and operator corrections $\propto\partial_kg_n(k)$ 
evaluated at the self-consistent Fermi points $k = k_{F,R/L}$ (Appendix~\ref{app:algebra}).
\end{enumerate}
Results 1 to 5 are discussed  
for  systems  defined both by continuum Bloch bands and by
tight-binding models. The tight-binding formalism is then applied in Sec.~\ref{sec:ARS} to the 1D chain introduced in
Ref.~\cite{ARS} assuming a short-range (i.e.\ nearest-neighbor, inter-sublattice) interaction~\cite{KBF,ARS}.
At the Gaussian level, our approach recovers the
structure of the RPA result of Ref.~\cite{ARS}, i.e.\ a nonreciprocal $O(q^3)$ term controlled by the
QMD, but it extends that result by accounting for the self-consistent
 exchange with the Fermi sea. The latter shifts the Fermi points and makes the velocities
 asymmetric even when the
reference band is symmetric (model A of Ref.~\cite{ARS}), which generates a nonreciprocal term
linear in $q$ that RPA does not contain. For short-range interactions this $O(q)$ term dominates the QMD term at long wavelengths. 
For a symmetric reference band and interactions of range $\xi$ that are smooth on the scale of $a$ and $Q_B^{-1}=(2k_F)^{-1}$, $\Delta v$ is suppressed by the range of the interaction (see Sec.~\ref{sec:gradexp}). This opens an intermediate window $q_\ast<|q|\ll\xi^{-1}$ in which the QMD term can exceed the $O(q)$ term, provided the one-loop corrections are also suppressed (see Sec.~\ref{sec:NRPlasmon}). By contrast, for the long-range Coulomb interaction the QMD term is enhanced only by a factor $\sim \ln(1/|q|d)/\ln(1/k_Fd)$, $d$ being the width of the wire, relative to other $O(q^3)$ contributions (see Sec.~\ref{sec:NRPlasmon}). Moreover,  the asymmetry of the cubic band dispersion yields an $O(q^3)$ term,
which was not discussed in Ref.~\cite{ARS} and for short-range (screened) interactions can be a sizeable fraction of the QMD term (model A of Ref.~\cite{ARS}) or even exceed it (model B of Ref.~\cite{ARS} at weak coupling). Finally, at $O(q^3)$ the Gaussian result competes with the one-loop corrections from cubic boson operators, which are suppressed only when the plasmon is much faster than the carriers (see Sec.~\ref{sec:NRPlasmon}). 
Therefore, in general the QMD contribution is not easily separated from other corrections, mainly the $O(q)$ term $\Delta v$ and these one-loop corrections.

Besides the plasmon dispersion, geometric
contributions to the Drude weight and the superfluid density, for instance, have been under intensive investigation in recent years both in 1D~\cite{Salerno,Tovmasyan} and  flat band systems~\cite{Herzog,Antebi} in general.  The exchange mechanism encountered below by which quantum distance generates
dispersion is fairly well established for flat bands in two dimensions (see e.g. ~\cite{Abouelkomsan,JiYang,Wu} and references therein). In addition, quantum geometry has also been found to have important consequences for  semiclassical wave-packet dynamics~\cite{LapaHughes} as well as the  proper formulation  of kinetic equations in Bloch bands~\cite{Park2026}.   

{\bf Note on notation:} There is a wide spread in bosonization notations~\cite{Haldane,GNT,Giamarchi}. We largely follow the notation of Ref.~\cite{Giamarchi}, with a few minor differences, see Table~\ref{tab:notation}. Thus, (up to an overall sign), $\phi$ denotes the density field and therefore $\delta\rho=\partial_x\phi/\pi$ is the smooth part of the density operator; 
$\theta$ is the phase field, $j = \partial_x \theta/\pi$ the smooth part of the current operator.  The chiral boson fields are
$\phi_{R,L}=\phi\pm\theta$.  For the
couplings, we use the $g$-ology labels of Refs.~\cite{Solyom,Giamarchi}: $g_2$
for interbranch forward scattering, $g_4$  for intra-branch forward scattering, and $g_1$ for backscattering (see Fig.~\ref{fig:gology}). 
\begin{table*}[t]
\caption{Bosonization conventions and other notations used in this article.}
\label{tab:notation}
\renewcommand{\arraystretch}{1.15}
\begin{ruledtabular}
\begin{tabular}{ll}
\cell{5.6cm}{Symbol} & \cell{11.2cm}{Meaning}\\
\hline
\cell{5.6cm}{$k_{F,R}$, $k_{F,L}$; $Q_B=k_{F,R}-k_{F,L}=2k_F$} & \cell{11.2cm}{Self-consistent Fermi points (not related by symmetry when $\mathcal P$ and $\mathcal T$ are broken); backscattering wavevector, $Q_B=2\pi\rho_F$}\\
\cell{5.6cm}{$E_n(k)=\epsilon_n(k)+\Sigma^{\HF}_n(k)$; $v_\alpha$, $m_\alpha$} & \cell{11.2cm}{Hartree-Fock dispersion of the doped band; its velocity and curvature at $k_{F,\alpha}$}\\
\cell{5.6cm}{$\gamma_\alpha$; $\tilde\gamma_\alpha$} & \cell{11.2cm}{Cubic coefficient of $E_n(k)$ at $k_{F,\alpha}$, $\hbar\gamma_\alpha=\eta_\alpha\partial_k^3E_n|_{k_{F,\alpha}}$; same, without the exchange with the states at the same Fermi point [Eq.~\eqref{eq:gammatilde}]}\\
\cell{5.6cm}{$\alpha\in\{R,L\}$, $\eta_{\alpha = R} = \eta_R =+1$, $\eta_{\alpha  = L} = \eta_L =-1$} & \cell{11.2cm}{Branch and chirality sign}\\
\cell{5.6cm}{$c_{n,k}$; $\psi_\alpha(p)=e^{-i\tilde\Lambda}c_{n,k_{F,\alpha}+\eta_\alpha p}$} & \cell{11.2cm}{Band fermions; gauge-invariant (Wannier-dressed) chiral fermions of the auxiliary Luttinger model}\\
\cell{5.6cm}{$J_\alpha(q)=\sum_p\no{\psi^\dagger_\alpha(p+q)\psi_\alpha(p)}$} & \cell{11.2cm}{Chiral currents, $[J_\alpha(q),J_\beta(q')]=\frac{q'L}{2\pi}\delta_{q+q',0}\delta_{\alpha\beta}$}\\
\cell{5.6cm}{$\phi_\alpha$, with $J_\alpha=\partial_x\phi_\alpha/2\pi$} & \cell{11.2cm}{Chiral bosons, $\psi_\alpha(x) =\chi_\alpha e^{i\eta_\alpha\phi_\alpha(x)}/\sqrt{2\pi a_0}$}\\
\cell{5.6cm}{$\phi=\tfrac12(\phi_R+\phi_L)$; $\theta=\tfrac12(\phi_R-\phi_L)$} & \cell{11.2cm}{Density field, $\delta\rho=J_R+J_L=\partial_x\phi/\pi$; phase field, $\theta$}\\
\cell{5.6cm}{$\chi_\alpha$; $\Gamma=\chi_L\chi_R$} & \cell{11.2cm}{Majorana Klein factors; $\Gamma^2=-1$}\\
\cell{5.6cm}{$v_N$, $v_J$, $v_s=\sqrt{v_Nv_J}$, $K=\sqrt{v_J/v_N}$} & \cell{11.2cm}{Density stiffness, phase stiffness, plasmon velocity, Luttinger parameter}\\
\cell{5.6cm}{$v_\pm$} & \cell{11.2cm}{Velocities of the plasmons propagating to the right ($+$) and to the left ($-$)}\\
\cell{5.6cm}{$g_1$, $g_2$, $g_4$} & \cell{11.2cm}{Backscattering, interbranch forward, intra-branch forward couplings ($g$-ology labels of Refs.~\cite{Solyom,Giamarchi})}\\
\cell{5.6cm}{$\cF_q(k)=\braket{u_{n,k+q}}{u_{n,k}}$; $F(k,q)=|\cF_q(k)|^2$} & \cell{11.2cm}{Intraband form factor; coherence factor}\\
\cell{5.6cm}{$\lambda(k)$; $\tilde\Lambda(k)=\int_{k_c}^k(A-\bar x)\,dk'$} & \cell{11.2cm}{Gauge phase; Wilson-line phase with Zak-phase term, $\bar x=\gamma_{\rm Zak}a/2\pi$ (Wannier center)}\\
\cell{5.6cm}{$P$; $\vartheta_E=Q_B\bar x-2\phi$} & \cell{11.2cm}{Polarization of the carriers, $P=e\vartheta_E/2\pi$ (mod $e$), relative to the neutralizing background [Eq.~\eqref{eq:Ptheta}]; $P/e\rho_F=\bar x+u$ is the displacement of the carriers}\\
\cell{5.6cm}{$\Gamma_{\rm occ}$, $\Gamma_{\rm emp}$, $\gamma_{\rm Zak}$} & \cell{11.2cm}{Pancharatnam phases of the occupied and empty arcs; Zak phase}\\
\cell{5.6cm}{$\mathcal G=\Delta g/2\pi\hbar$} & \cell{11.2cm}{Quantum metric dipole of Ref.~\cite{ARS} in 1D at $T=0$, $\Delta g=g(k_{F,R})-g(k_{F,L})$}\\
\cell{5.6cm}{$\vartheta(k)$; $\Phi$} & \cell{11.2cm}{Spinor azimuthal angle; synthetic flux for model of Ref.~\cite{ARS}}\\
\cell{5.6cm}{$\tilde n_B(x)$; $F_1$, $F_2$} & \cell{11.2cm}{Backscattering transition density between the Fermi points; its cell average and first harmonic}\\
\cell{5.6cm}{$\delta=2Q_B-G$; $g_u$; $\varpi$} & \cell{11.2cm}{Umklapp incommensurability; umklapp coupling; offset of a pinned commensurate density wave}\\
\end{tabular}
\end{ruledtabular}
\end{table*}

%=====================================================================
\section{Model, band projection and Hartree-Fock decomposition}\label{sec:model}
%=====================================================================

\subsection{Model}

 In order to illustrate the required modifications to the bosonization method, we shall consider a general multiband system of spin-polarized electrons interacting in a 1D crystal of $N$ unit cells of length
$a$ ($L=Na$ is the system length) and  described by the following Hamiltonian:
\begin{equation}
  \begin{split}
  H&=H_{\rm ref}+H_{\rm int}-H_{\rm dc},\\
  H_{\rm ref}&=\sum_m \sum_{k\in{\rm 1BZ}}\epsilon_m(k)\,c^\dagger_{m,k}c_{m,k}.
  \end{split}
  \label{eq:Hmodel}
\end{equation}
$H_{\rm ref}$ is the band Hamiltonian of a reference state which we assume to be the undoped insulator. In the latter state,  the
bands $m<n$ are filled and band $n$ is empty. We assume that the reference insulator band structure has already been
obtained, e.g.\ from a hybrid-functional or GW calculation on the undoped
crystal, so that $\epsilon_m(k)$ and the Bloch envelopes $u_{m,k}(x) $ already contain the Hartree and
exchange (Fock) corrections of the filled bands. $H_{\rm int}$ is the density--density interaction, and
$H_{\rm dc}$ subtracts the part of its mean field that is already contained in $H_{\rm ref}$
(see Sec.~\ref{sec:dc}, Eq.~\eqref{eq:Endc}). Doping adds carriers with density $\rho_F$ to band $n$, which crosses the
chemical potential $\mu$. Virtual interband excitations contribute to screening the interaction between  carriers. Interband scattering is neglected.  Thus, the only interaction
effects to be added to $H_{\rm ref}$ are then those of the carriers among themselves, which we
obtain by projecting $H_{\rm int}$ onto band $n$. Section~\ref{sec:dc} discusses when some of these 
assumptions hold and what must be added when they do not.

The procedure to extract  the parameters of the low-energy effective field theory consists of the
following steps: (i) we first write the interaction in the Bloch basis and  we project it onto band
$n$; (ii) the resulting interaction vertex is antisymmetrized and normal-ordered with respect to the
Fermi sea of the carriers using Wick's theorem, which separates a Hartree-Fock one-body term
from a residual two-body vertex; (iii) finally, we determine the Hartree-Fock dispersion and the
self-consistent Fermi points. The resulting one-body (quasiparticle) Hamiltonian is bosonized in
Sec.~\ref{sec:boson}, and the residual vertex in Sec.~\ref{sec:interaction}. 
Step (iii) follows earlier treatments of the XXZ and $J_1$--$J_2$ chains by
Fogedby~\cite{Fogedby1978}, Fowler~\cite{Fowler1980}, and Haldane~\cite{Haldane1982}. As in those systems, for short-range interactions this should be a good approximation in the weakly interacting limit (i.e. for interaction strength smaller than the 
bandwidth or the interband gap) although it often compares remarkably well with exact results like the Bethe ansatz, e.g. for the XXZ chain~\cite{Fogedby1978,Fowler1980}. In this section, we work with
continuum Bloch waves and their cell-periodic envelopes $u_{n,k}(x)$. The required modifications 
for tight-binding models are described in Sec.~\ref{sec:TB}.

\subsection{Bloch states, form factors and geometry}\label{sec:conventions}

The envelopes $u_{n,k}(x)$ of the Bloch waves~\eqref{eq:Bloch} live in a Hilbert space whose
support is the unit cell of the crystal lattice and satisfy
\begin{equation}
  \braket{u_{n,k}}{u_{m,k}} = \int_0^a dx\,u^*_{n,k}(x)u_{m,k}(x)=\delta_{nm}.
\end{equation}
Since the Bloch wave $\Psi_{n,k}(x)$ is unchanged by $k\to k-G$, with $G=2\pi/a$, the envelopes obey
the boundary condition
\begin{equation}
  u_{n,k-G}(x)=e^{iGx}u_{n,k}(x),
  \label{eq:bc}
\end{equation}
{i.e.} $\ket{u_{n,k-G}}=e^{iG\hat x}\ket{u_{n,k}}$ where $\hat x$ is the position operator within the unit cell. Eq.~\eqref{eq:bc} extends the envelopes
beyond the first Brillouin zone, and we correspondingly identify $c_{n,k+G}\equiv c_{n,k}$.

In order to express physical observables such as the density in terms of the Bloch-wave operators $c_{n,k}$ we begin by expanding the field operator in Bloch waves,
\begin{equation}
\begin{split}
  \Psi(x)&=\sum_n\sum_{k\in{\rm 1BZ}}\Psi_{n,k}(x)\,c_{n,k} \\
  &=\sum_{n,k}\frac{e^{ikx}}{\sqrt N}u_{n,k}(x)\,c_{n,k},
\end{split}
  \label{eq:Psibloch}
\end{equation}
so that the physical density operator becomes
\begin{align}
\rho_{\rm phys}(q)&=\int_0^Ldx\,e^{iqx}\Psi^\dagger(x)\Psi(x) \nonumber\\
&=\sum_{n',n}\sum_{k',k}\left[ \int_0^Ldx\,e^{iqx}\Psi^*_{n',k'}(x)\Psi_{n,k}(x)\right]\nonumber \\ 
&\qquad\qquad \times c^\dagger_{n',k'}c_{n,k}.
\end{align}
Writing $x=R_j+r$ with $r\in[0,a)$, the matrix element is
\begin{equation}
  \begin{split}
  \int_0^L&dx\,e^{iqx}\Psi^*_{n',k'}(x)\Psi_{n,k}(x)\\
  &=\frac1N\sum_je^{i(k+q-k')R_j}\\
  &\times\int_0^adr\,e^{i(k+q-k')r}u^*_{n',k'}(r)u_{n,k}(r).
  \end{split}
\end{equation}
The lattice sum equals $N\sum_G\delta_{k',k+q-G}$, where $G$ is the reciprocal lattice vector (here any multiple of $2\pi/a$; zero
unless umklapp occurs) that brings $k+q$ back to the first Brillouin zone. The cell integral then
becomes $\bra{u_{n',k+q-G}}e^{iG\hat x}\ket{u_{n,k}}$, and by Eq.~\eqref{eq:bc},
$\bra{u_{n',k+q-G}}=\bra{u_{n',k+q}}e^{-iG\hat x}$, so the phases $e^{\pm iG\hat x}$ cancel. Hence
\begin{equation}
  \int_0^Ldx\,e^{iqx}\Psi^*_{n',k'}(x)\Psi_{n,k}(x)=\delta_{k',k+q}\,\braket{u_{n',k+q}}{u_{n,k}},
  \label{eq:me}
\end{equation}
with momenta defined modulo $G$, and
\begin{equation}
  \rho_{\rm phys}(q)=\sum_{n,m}\sum_k\braket{u_{n,k+q}}{u_{m,k}}\,c^\dagger_{n,k+q}c_{m,k}.
  \label{eq:rhophys}
\end{equation}
Eq.~\eqref{eq:rhophys} holds for all $q$: Umklapp processes are included through the extended
envelopes. At $q=0$, Eq.~\eqref{eq:me} gives the orthonormality
$\braket{\Psi_{n,k}}{\Psi_{m,k'}}=\delta_{kk'}\delta_{nm}$. The overlaps
$\braket{u_{n,k+q}}{u_{m,k}}$ are the form factors of the physical density and 
they are the only
place where the band geometry enters the theory.

The intraband form factor (we drop the band index for notational simplicity)  as well as the coherence factor can be expanded for
small $q$ as follows:
\begin{align}
\cF_q(k)&\equiv\braket{u_{n,k+q}}{u_{n,k}}\nonumber\\
  &=1+i q A_n-\frac{q^2}{2}\big[g_n+A^2_n-i\partial_kA_n\big]+O(q^3),\label{eq:overlap}\\
F(k,q)&\equiv|\cF_q(k)|^2=1-g_n\,q^2-\tfrac12\partial_kg_n\,q^3+O(q^4),\label{eq:fidelity}
\end{align}
with $A_n$, $g_n$ evaluated at $k$. The Berry connection $A_n$ cancels from $F$, as required by gauge invariance. In 1D the quantum
geometric tensor has a single component and the Berry curvature vanishes identically. In the following, we list the most important geometric quantities characterizing the band structure:
\begin{itemize}
  \item The metric $g_n(k)$ and its interband-resolved parts $g^{nm}(k)=|\braket{u_{m,k}}{\partial_ku_{n,k}}|^2$. 
  \item The Zak phase $\gamma_{\rm Zak}=\int_{k-G}^{k}A_n(k')\,dk'$, evaluated with the boundary
  condition~\eqref{eq:bc} (for tight-binding models, in the atomic gauge of Sec.~\ref{sec:TB}). The Zak phase is gauge invariant but depends
  on the origin of the position operator $\hat{x}$. The Wannier or band  center~\cite{Zak1982,Zak} reads
  \begin{equation}
  \bar x= \frac{a}{2\pi} \gamma_{\rm Zak}  = \frac{\gamma_{\rm Zak}}{G}.
  \label{eq:Zakphase}
  \end{equation}
  The gauge-invariant Wannier spread~\cite{MarzariRMP} is
  \begin{equation}
  \Omega_I=\frac{a}{2\pi}\int_{\rm 1BZ}g_n(k)\,dk
  \end{equation}
  \item The quantum distance within the partially occupied band,
  $D^2_n(k,k')=1-|\braket{u_{n,k}}{u_{n,k'}}|^2$, with $D^2_n(k,k+q)\simeq g_n(k) q^2$ for
  $|q| \ll \pi/a$.
  \item The open-path Pancharatnam phases between the Fermi points $k_{F,L}<k_{F,R}$ (defined in
  Sec.~\ref{sec:zerocurrent}), along the occupied arc $[k_{F,L},k_{F,R}]$ and along the empty arc from
  $k_{F,L}$ to $k_{F,R}-G$:
  \begin{align}
  \Gamma_{\rm occ}&=\arg\braket{u_{n,k_{F,L}}}{u_{n,k_{F,R}}}\nonumber\\
&\quad+\int_{k_{F,L}}^{k_{F,R}}dk\,A_n(k),\label{eq:Gammaocc}\\
  \Gamma_{\rm emp}&=\arg\braket{u_{n,k_{F,L}}}{u_{n,k_{F,R}-G}} \nonumber\\
&\quad+\int_{k_{F,L}}^{k_{F,R}-G}dk\,A_n(k),
  \label{eq:Gamma}
\end{align}
 These phases are gauge
invariant, and $\Gamma_{\rm occ}$ equals $\arg\braket{u_{n,k_{F,L}}}{u_{n,k_{F,R}}}$ in the gauge
that is parallel-transported along the occupied arc.
\end{itemize}
In what follows we denote $A_\alpha=A_n(k_{F,\alpha})$, $A'_\alpha=\partial_kA_n(k_{F,\alpha})$,
$g_\alpha=g_n(k_{F,\alpha})$, $\bar g=\tfrac12(g_{R}+g_{L})$ and $\Delta g=g_R-g_L$, with
$\eta_{R}=+1$ and $\eta_L=-1$.

\subsection{The interaction in the Bloch basis}\label{sec:Bloch-int}

Consider a translation-invariant two-body interaction,
\begin{equation}
  H_{\rm int}=\frac12\int dx\,dx'\,V(x-x')\Psi^\dagger(x)\Psi^\dagger(x')\Psi(x')\Psi(x),
  \label{eq:Hint}
\end{equation}
with $V(x)=V(-x)$ and real. Its Fourier transform is
\begin{align}
  V(q)&=\int dx\,e^{-iqx}V(x),\nonumber\\
  V(x)&=\frac1L\sum_q e^{iqx}V(q),
  \label{eq:Vq}
\end{align}
so that $V(q)=V(-q)$ is real. Here $q=2\pi m/L$ ($m\in\mathbb Z$) is not restricted to the 1BZ. Substituting the Fourier expansion
of $V(x-x')$ in Eq.~\eqref{eq:Hint},
we encounter the double integral
\begin{align}
&\int dx\,dx'\,e^{iq(x-x')}\Psi^\dagger(x)\Psi^\dagger(x')\Psi(x')\Psi(x)\nonumber\\
&\qquad=\int dx\,dx'\,e^{iq(x-x')}
N[\rho_{\rm phys}(x) \rho_{\rm phys}(x^{\prime})]\nonumber\\
&\qquad =N[\rho_{\rm phys}(q)\rho_{\rm phys}(-q)],\label{eq:nrhophys}
\end{align}
where $N[\ldots]$ denotes normal ordering with respect to the empty Fock state $\ket0$. We will reserve the notation 
$:\ldots:$ for the normal ordering with respect to the Fermi sea $\ket F$  defined
below, which becomes the normal ordering with respect to the Dirac sea $\ket D$ of the auxiliary Luttinger
model after projection onto the Fermi-point momentum shells. The distinction between the two is central
in what follows. Using Eqs.~\eqref{eq:nrhophys} and 
\eqref{eq:rhophys}, we obtain the
expression for the interaction Hamiltonian:
\begin{align}
H_{\rm int}
&= \frac1{2L}\sum_q V(q) \: N\left[ \rho_{\rm phys}(-q)\rho_{\rm phys}(q)\right]\nonumber\\
&= \frac{1}{2L} \sum_{n_1',n_1,n_2',n_2}\sum_{q,k_1,k_2} V(q)
 \nonumber \\
&\qquad\times\braket{u_{n_1',k_1+q}}{u_{n_1,k_1}}\braket{u_{n_2',k_2-q}}{u_{n_2,k_2}}
 \nonumber \\
&\qquad \times c^{\dagger}_{n_1',k_1+q} c^{\dagger}_{n_2',k_2-q} c_{n_2,k_2} c_{n_1,k_1}.
\label{eq:int1}
\end{align}
Thus the interaction couples fermions in all bands.

\subsection{Projection onto the partially filled band}\label{sec:proj}

The terms of Eq.~\eqref{eq:int1} in which all four operators belong to the same partially filled band
$n$ form the projected interaction
\begin{equation}
  H^{(n)}_{\rm int}=\frac1{2L}\sum_{k_1,k_2,q}V_n(k_1,k_2;q)\,
  c^\dagger_{n,k_1+q}c^\dagger_{n,k_2-q}c_{n,k_2}c_{n,k_1},
  \label{eq:Hn}
\end{equation}
with the projected vertex
\begin{equation}
  V_n(k_1,k_2;q)=V(q)\,\cF_q(k_1)\,\cF_{-q}(k_2),
  \label{eq:Vn}
\end{equation}
where $\cF_q(k)=\braket{u_{n,k+q}}{u_{n,k}}$ is the intraband form factor of
Sec.~\ref{sec:conventions}. Equivalently,
$H^{(n)}_{\rm int}=\frac1{2L}\sum_qV(q)N[\rho_n(-q)\rho_n(q)]$, with the band-projected density
$\rho_n(q)=\sum_k\cF_q(k)c^\dagger_{n,k+q}c_{n,k}$. The terms with one or two operators in the
filled bands produce their mean field, contained in $H_{\rm ref}$ and removed by $H_{\rm dc}$, and
virtual interband excitations, which screen the interaction (see Sec.~\ref{sec:dc}).

Although the bare interaction depends only on the momentum transfer $q$, the projected vertex
depends on the individual momenta $k_1$ and $k_2$ through the form factors. The projected
interaction is therefore a general momentum-conserving interaction. This is the origin of all
the geometric effects derived below. In terms of the Wannier-dressed operators
$\tilde c_{n,k}=e^{-i\tilde\Lambda(k)}c_{n,k}$ of Sec.~\ref{sec:auxLM}, the form factors are
replaced by $\tilde\cF_q(k)$ of Eq.~\eqref{eq:Ftilde}, and the factors $e^{\pm iq\bar x}$ of the
two form factors cancel:
\begin{equation}
  \begin{split}
  \tilde V_n(k_1,k_2;q)&=V(q)\,\tilde\cF_q(k_1)\,\tilde\cF_{-q}(k_2)\\
  &\simeq V(q)\,e^{-\frac12\left[g_n(k_1+\frac q2)+g_n(k_2-\frac q2)\right]q^2},
  \end{split}
  \label{eq:Vntilde}
\end{equation}
up to phases of order $q^3$. The dressed vertex is gauge invariant.

\subsection{Antisymmetrization}\label{sec:antisym}

Since $c^\dagger_{n,k_1+q}c^\dagger_{n,k_2-q}=-c^\dagger_{n,k_2-q}c^\dagger_{n,k_1+q}$ and
$c_{n,k_2}c_{n,k_1}=-c_{n,k_1}c_{n,k_2}$, any part of $V_n$ that is symmetric under the exchange
of the two incoming or the two outgoing particles drops out of Eq.~\eqref{eq:Hn}. Thus, we can isolate the
physical amplitude by antisymmetrizing the vertex. Exchanging the outgoing momenta at fixed
$k_1,k_2$ maps the transfer $q$ to $k_2-k_1-q$, and the projected interaction becomes
\begin{equation}
  H^{(n)}_{\rm int}=\frac1{4L}\sum_{k_1,k_2,q}\Gamma_n(k_1,k_2;q)\,
  c^\dagger_{n,k_1+q}c^\dagger_{n,k_2-q}c_{n,k_2}c_{n,k_1},
  \label{eq:Hantisym}
\end{equation}
where the factor $\frac14=1/(2!)^2$ accounts for the unrestricted sums over identical
two-fermion states and
\begin{equation}
  \begin{split}
  \Gamma_n(k_1,k_2;q)=\tfrac12\big[&V_n(k_1,k_2;q)\\
  &-V_n(k_1,k_2;k_2-k_1-q)\\
  &-V_n(k_2,k_1;k_1-k_2+q)\\
  &+V_n(k_2,k_1;-q)\big].
  \end{split}
\end{equation}
Since $V(q)$ is even, $V_n(k_2,k_1;-q)=V_n(k_1,k_2;q)$, and the vertex reduces to the difference
between the direct and exchange channels,
\begin{equation}
  \Gamma_n(k_1,k_2;q)=V_n(k_1,k_2;q)-V_n(k_1,k_2;k_2-k_1-q).
  \label{eq:GammaV}
\end{equation}
Explicitly, in terms of the Bloch envelopes,
\begin{equation}
  \begin{split}
  \Gamma_n&(k_1,k_2;q)=V(q)\,\braket{u_{n,k_1+q}}{u_{n,k_1}}\braket{u_{n,k_2-q}}{u_{n,k_2}}\\
  &-V(k_2-k_1-q)\,\braket{u_{n,k_2-q}}{u_{n,k_1}}\braket{u_{n,k_1+q}}{u_{n,k_2}}.
  \end{split}
  \label{eq:Gammaexplicit}
\end{equation}
The vertex obeys the Pauli symmetries
$\Gamma_n(k_1,k_2;q)=-\Gamma_n(k_1,k_2;k_2-k_1-q)$ and vanishes on the manifolds $k_1=k_2$
(equal incoming momenta) and $k_1+q=k_2-q$ (equal outgoing momenta); see Fig.~\ref{fig:gology} for the corresponding $g$-ology
diagrams. Its forward scattering (i.e. $q = 0$)  part is gauge invariant,
\begin{equation}
\Gamma_n(k_1,k_2;0)=V(0)-X_n(k_1,k_2),
\end{equation}
with the intraband exchange kernel
\begin{equation}
  \begin{split}
X_n(k_1,k_2)&=V(k_2-k_1)\,|\braket{u_{n,k_2}}{u_{n,k_1}}|^2\\
  &=V(k_2-k_1)\big[1-D^2_n(k_1,k_2)\big].
  \end{split}
  \label{eq:X}
\end{equation}
The kernel is symmetric, i.e. $X_n(k_1,k_2)=X_n(k_2,k_1)$, and has the property $X_n(k,k)=V(0)$~\cite{fn_localfield}.

\subsection{Normal ordering with respect to the Fermi sea}\label{sec:wick}

Let $\ket F$ be the ground state of the one-body Hamiltonian determined below, in which band $n$
is occupied on the interval $\mathcal S=[k_{F,L},k_{F,R}]$ and the lower bands are filled. We
assume that $\mathcal S$ is a single interval, i.e.\ that band $n$ has two Fermi points. When
$\mathcal P$ and $\mathcal T$ are both broken, nothing forces $k_{F,L}=-k_{F,R}$. Particle-number
conservation (Luttinger's theorem) fixes only the width of $\mathcal S$,
\begin{equation}
  Q_B\equiv k_{F,R}-k_{F,L}=2\pi\rho_F\equiv2k_F,
  \label{eq:QB}
\end{equation}
which is also the wavevector of the backscattering processes. Here $k_F$ denotes the half-width of the
Fermi sea. Its center $k_c=\frac12(k_{F,R}+k_{F,L})$ is fixed by the equilibrium
condition discussed in Sec.~\ref{sec:zerocurrent}.

 When applying Wick's theorem to the expectation value of fermion operator products over $\ket F$, the only non-zero contractions of $\ket F$ within band $n$ are $\langle c^\dagger_{n,k}c_{n,k'}\rangle=\delta_{kk'}\,n_F(k)$ and 
  $\langle c_{n,k}c^\dagger_{n,k'}\rangle=\delta_{kk'}\,[1-n_F(k)]$ 
with $n_F(k)=1$ for $k\in\mathcal S$ and zero otherwise, and
$\langle\ldots\rangle=\bra F\ldots\ket F$. Normal ordering $:\ldots:$ with respect to $\ket F$
places to the right the operators that annihilate $\ket F$, i.e.\ $c_{n,k}$ for $k\notin\mathcal S$
and $c^\dagger_{n,k}$ for $k\in\mathcal S$.
Let us relabel the four operators in Eq.~\eqref{eq:Hantisym} as $1=(k_1+q)$, $2=(k_2-q)$, $3=(k_2)$ and
$4=(k_1)$. Wick's theorem~\cite{AGD} expresses their product as the normal-ordered product plus
all contractions, each with the sign of the permutation needed to bring the contracted
operators next to each other:
\begin{equation}
  \begin{split}
  c^\dagger_1c^\dagger_2c_3c_4={}&\no{c^\dagger_1c^\dagger_2c_3c_4}
  +\langle c^\dagger_2c_3\rangle\no{c^\dagger_1c_4}+\langle c^\dagger_1c_4\rangle\no{c^\dagger_2c_3}\\
  &-\langle c^\dagger_1c_3\rangle\no{c^\dagger_2c_4}-\langle c^\dagger_2c_4\rangle\no{c^\dagger_1c_3}\\
  &+\langle c^\dagger_1c_4\rangle\langle c^\dagger_2c_3\rangle-\langle c^\dagger_1c_3\rangle\langle c^\dagger_2c_4\rangle.
  \end{split}
  \label{eq:wick}
\end{equation}
Inserting Eq.~\eqref{eq:wick} into Eq.~\eqref{eq:Hantisym} and collecting the resulting expressions yields the following terms:
\begin{itemize}
  \item \emph{Hartree one-body terms:} The second term gives
\begin{equation}
\frac1{4L}\sum_{k_1,k_2}\Gamma_n(k_1,k_2;0)\,n_F(k_2)\no{c^\dagger_{n,k_1}c_{n,k_1}}
\end{equation}
 The third   term gives the same after relabeling $k_1\leftrightarrow k_2$, since $\Gamma_n(k_2,k_1;0)=\Gamma_n(k_1,k_2;0)$.
\item \emph{Fock one-body terms:} In the fourth term $q=k_2-k_1$, so $c^\dagger_2=c^\dagger_{n,k_1}$,
  and the term is 
 \begin{equation} 
  \qquad -\frac1{4L}\sum_{k_1,k_2}\Gamma_n(k_1,k_2;k_2-k_1)\,n_F(k_2)\no{c^\dagger_{n,k_1}c_{n,k_1}}
 \end{equation}
The Pauli symmetry implies that $\Gamma_n(k_1,k_2;k_2-k_1)=-\Gamma_n(k_1,k_2;0)$, and therefore this term equals the
direct Hartree one. The fifth term gives the same result after relabeling.
  
\item \emph{HF Interaction Energy:} The two fully contracted terms add up, by the same symmetry, to the constant
 $E^{(n)}_0=\bra FH^{(n)}_{\rm int}\ket F$, where
\begin{equation} E^{(n)}_0=\frac1{2L}\sum_{k_1,k_2}\Gamma_n(k_1,k_2;0)\,n_F(k_1)n_F(k_2).
\end{equation}
\end{itemize}
The four one-body terms are equal, and the final  result reads
\begin{equation}
  \begin{split}
  H^{(n)}_{\rm int}={}&E^{(n)}_0+\sum_k\Sigma^{\HF}_n(k)\no{c^\dagger_{n,k}c_{n,k}}\\
  &+\frac1{4L}\sum_{k_1,k_2,q}\Gamma_n(k_1,k_2;q)\\
  &\qquad\times\no{c^\dagger_{n,k_1+q}c^\dagger_{n,k_2-q}c_{n,k_2}c_{n,k_1}},
  \end{split}
  \label{eq:HnNO}
\end{equation}
with the intraband Hartree-Fock self-energy given by
\begin{equation}
  \begin{split}
  \Sigma^{\HF}_n(k)&=\frac1L\sum_{k'}\Gamma_n(k,k';0)\,n_F(k')\\
  &=\int_{k_{F,L}}^{k_{F,R}}\frac{dk'}{2\pi}\big[V(0)-X_n(k,k')\big].
  \end{split}
  \label{eq:Sigmab}
\end{equation}
Eq.~\eqref{eq:HnNO} separates the projected interaction into a one-body operator for band $n$,
generated by the  states  in the Fermi sea $\mathcal S$, along with a residual normal-ordered two-body vertex, whose projection  onto the Fermi-point energy shells is described in  Sec.~\ref{sec:vertex}. Both $\Sigma^{\HF}_n(k)$ and
$\Gamma_n(k,k^{\prime};0)$ are gauge invariant.

\subsection{Hartree-Fock band structure}\label{sec:HF}

Collecting the one-body terms of $H_{\rm ref}$  and of Eq.~\eqref{eq:HnNO}, the
carriers in band $n$ are described by the following single-particle Hamiltonian:
\begin{equation}
  \begin{split}
  H_{\rm qp}&=\sum_k\big[E_n(k)-\mu\big]\no{c^\dagger_{n,k}c_{n,k}},\\
E_n(k)&=\epsilon_n(k)+\Sigma^{\HF}_n(k).
  \end{split}
  \label{eq:Hqp}
\end{equation}
This  Hamiltonian does not include the residual vertex. Here $E_n(k)$ is the Hartree-Fock (quasiparticle) dispersion of the partially filled (doped) band. Using Eq.~\eqref{eq:X}, the self-energy splits as
\begin{equation}
  \begin{split}
  \Sigma^{\HF}_n(k)={}&\Sigma_H-\int_{k_{F,L}}^{k_{F,R}}\frac{dk'}{2\pi}V(k'-k)\\
  &+\int_{k_{F,L}}^{k_{F,R}}\frac{dk'}{2\pi}V(k'-k)\,D^2_n(k,k').
  \end{split}
  \label{eq:Sigmasplit}
\end{equation}
Within the approximation described in footnote~\cite{fn_localfield}, the Hartree term $\Sigma_H=V(0)\rho_F$ is a
constant ($\rho_F$ is the band occupation per unit length), which can be absorbed in the chemical
potential. The  terms containing higher harmonics  of the interaction $\propto V(\ell G)$ with $\ell\neq0$  add a $k$-dependent periodic Hartree potential,
$\sum_{\ell\neq0}V(\ell G)\rho_k(\ell G)\bar\rho_F(-\ell G)$, the continuum counterpart of the
$k$-dependent Hartree self-energy of Sec.~\ref{sec:TB}. For the Coulomb interaction, $\Sigma_H$ is a divergent constant that needs to be  canceled by the interaction energy with the uniform part of ion density of the lattice. The second term in Eq.~\eqref{eq:Sigmasplit}  is the exchange of a band with
trivial geometry, and the last one is the geometric contribution, which depends on the quantum
distance $D_n(k,k^{\prime})$. Even when $\epsilon_n(k)$ is symmetric about some point $k_0$, $E_n(k)$ in general is
not because the quantum distance is in general not symmetric about $k_0$, i.e.\
$D^2_n(k_0+x,k_0+y)\neq D^2_n(k_0-x,k_0-y)$.

\subsection{Zero-current ground state}\label{sec:zerocurrent}

The Fermi sea $\mathcal S$ is not known before $\Sigma^{\HF}_n(k)$ is, and vice versa. At fixed
density $\rho_F$, the only freedom left by Eq.~\eqref{eq:QB} is the center $k_c$. In the Hartree-Fock ground
state the energy changes to first order in the occupations by $\delta E=\sum_k E_n(k)\,\delta
n_F(k)$. Moving one carrier from $k_{F,L}$ to $k_{F,R}$ therefore costs
$E_n(k_{F,R})-E_n(k_{F,L})$, which must vanish in the ground state. Equivalently, we can consider a
rigid displacement $\delta$ of the occupied momenta, which is what a flux threading the ring
produces. Because both $\epsilon_n(k)$ and the Bloch envelopes entering $\Gamma_n(k,k^{\prime};0)$ are evaluated at
the displaced momenta, the exchange energy is displaced as well, giving
$E_{\HF}(\delta)=\sum_{k\in\mathcal S}\epsilon_n(k+\delta)
+\frac{1}{2L}\sum_{k,k'\in\mathcal S}\Gamma_n(k+\delta,k'+\delta;0)$. Using
$\Gamma_n(k,k';0)=\Gamma_n(k',k;0)$, the derivative with respect to $\delta$ reads
\begin{align}
  \left.\frac{dE_{\HF}}{d\delta}\right|_{\delta=0}&=\sum_k\partial_k E_n(k)\,n_F(k)\nonumber\\
  &=\frac{L}{2\pi}\big[E_n(k_{F,R})-E_n(k_{F,L})\big],
  \label{eq:currentHF}
\end{align}
where $n_F(k)=1$ for $k\in\mathcal S$ and zero otherwise. The second equality follows from
$\sum_{k\in\mathcal S}\partial_k E_n=\frac{L}{2\pi}\int_{k_{F,L}}^{k_{F,R}}dk\,\partial_k E_n$,
which holds also when $\mathcal S$ contains the zone boundary, since $E_n(k)$ is periodic over
the zone. This derivative is proportional to the
ground-state current~\cite{Kohn1964}, which is thus carried by the Hartree-Fock velocities rather than by those
of $\epsilon_n(k)$. By Bloch's theorem~\cite{Bohm,WatanabeBloch}, the ground state carries no
current. Either way, the Fermi points are fixed by
\begin{align}
E_n(k_{F,R})=E_n(k_{F,L})&=\mu,\label{eq:enrl}\\
  k_{F,R}-k_{F,L}&=2\pi\rho_F,
  \label{eq:kc}
\end{align}
i.e.\ equal chemical potentials at the two Fermi points, vanishing current, and the density
prescribed by Luttinger's theorem. The Fermi sea carries a momentum $\hbar k_c$ per
particle but no current since, in a lattice, momentum and current are not proportional.

Eqs.~\eqref{eq:enrl} and \eqref{eq:kc} form a set of self-consistency conditions for the HF dispersion $E_n(k)$, the Fermi sea $\mathcal S$, and the Hartree-Fock self-energy (Eq.~\eqref{eq:Sigmab}). Since the band envelopes are fixed by the
projection, at fixed density the conditions reduce to a single equation for $k_c$:
\begin{equation}
  E_n[k_c](k_c+k_F)-E_n[k_c](k_c-k_F)=0,
  \label{eq:kcroot}
\end{equation}
where $E_n[k_c]$ is the dispersion~\eqref{eq:Hqp} with $\Sigma^{\HF}_n$ evaluated on the sea
$[k_c-k_F,k_c+k_F]$. Eq.~\eqref{eq:kcroot} can be solved by standard root finding at any
interaction strength, followed by a check that $E_n(k)<\mu$ inside and $E_n(k)>\mu$ outside
$\mathcal S$. If several roots exist, the one with the lowest Hartree-Fock energy,
$\sum_k\epsilon_n(k)n_F(k)+E^{(n)}_0=\sum_k E_n(k)n_F(k)-E^{(n)}_0$, is taken. For strong enough
interactions, the Fermi sea may break into several intervals and there will be more than two
Fermi points, meaning that the bosonization procedure described below must be extended
accordingly; we shall not consider this case here. All band and geometric parameters in what
follows ($v_\alpha$, $m_\alpha$, $g_\alpha$, $F_1$, \dots), unless otherwise stated, are evaluated at the self-consistent
Fermi points $k_{F,\alpha}$. Any part of $\Sigma^{\HF}_n(k)$ that merely displaces the
band rigidly in momentum is absorbed by $k_c$ and produces no asymmetry between the two Fermi
points.

\subsection{Fermi velocities and band curvature}\label{sec:Fveccurv}

Expanding $E_n(k)$ around each Fermi
point $k = k_{F,\alpha}$ as  $E_n(k_{F,\alpha}+\eta_\alpha p)-\mu=\hbar v_\alpha p+\hbar^2p^2/2m_\alpha+\dots$, where
\begin{align}
v_\alpha&=\eta_\alpha\hbar^{-1}\partial_kE_n\big|_{k_{F,\alpha}},\label{eq:valphaparam}\\
\frac1{m_\alpha}&=\hbar^{-2}\partial_k^2E_n\big|_{k_{F,\alpha}}.
\label{eq:bandparam}
\end{align}
The bare velocities $v^{(0)}_\alpha$ and curvatures $1/m^{(0)}_\alpha$ are defined in the same way from $\epsilon_n(k)$, at the same (self-consistent) Fermi points, and
\begin{align}
v_\alpha&=v^{(0)}_\alpha+\frac{g_{4,\alpha}}{2\pi\hbar},\\
g_{4,\alpha}&\equiv2\pi\eta_\alpha\,\partial_k\Sigma^{\HF}_n(k)\big|_{k=k_{F,\alpha}}.
  \label{eq:g4b}
\end{align}
In bosonized form (see Sec.~\ref{sec:auxLM}), $g_{4,\alpha}$ has the form of the intra-branch
coupling of the LM. We next analyze its structure.

 Let us  differentiate Eq.~\eqref{eq:Sigmab}, writing
$\partial_k=-\partial_{k'}+(\partial_k+\partial_{k'})$ inside the integral. The
$-\partial_{k'}$ piece integrates to a boundary term evaluated at the Fermi points:
\begin{equation}
  \begin{split}
  \partial_k\Sigma^{\HF}_n(k)={}&\frac1{2\pi}\big[X_n(k,k_{F,R})-X_n(k,k_{F,L})\big]\\
  &-\int_{k_{F,L}}^{k_{F,R}}\frac{dk'}{2\pi}(\partial_k+\partial_{k'})X_n(k,k').
  \label{eq:dSigma}
  \end{split}
\end{equation}
At $k=k_{F,\alpha}$, using $X_n(k,k)=V(0)$ and the symmetry of $X_n$, the boundary term is
$\eta_\alpha/2\pi$ times the zero-transfer exchange $X_n(k_{F,\alpha},k_{F,\alpha})=V(0)$, equal to
the direct forward coupling $g_2$, minus the backscattering exchange $X_n(k_{F,R},k_{F,L})=g_1$.
It is the same for both branches, and
reads
\begin{equation}
  g_{4,\alpha}=g_2^{\eff}+\delta g^{G}_{4,\alpha},
  \label{eq:g4split}
\end{equation}
where $g_2^{\eff}=g_2-g_1$ is the interbranch coupling that is derived in Sec.~\ref{sec:vertex} and
\begin{equation}
  \begin{split}
  \delta g^{G}_{4,\alpha}&=-\eta_\alpha\!\int_{k_{F,L}}^{k_{F,R}}\!dk'\,(\partial_k+\partial_{k'})X_n(k,k')\\
&=\eta_\alpha\!\int_{k_{F,L}}^{k_{F,R}}\!dk'\,V(k'-k)\,(\partial_k+\partial_{k'})D^2_n(k,k'),
  \end{split}
  \label{eq:dg4b}
\end{equation}
evaluated at $k=k_{F,\alpha}$. We refer to $\delta g^{G}_{4,\alpha}$ as the geometric term: It
arises from the bulk of the Fermi sea, as opposed to the Fermi-surface boundary term, and it
vanishes whenever $X_n$ depends only on $k'-k$, i.e.\ for Bloch envelopes independent of $k$. It is therefore a purely geometric quantity. In particular, in a Galilean invariant system or for continuum band with trivial geometry, we have  $X_n=V(k'-k)$, 
$\delta g^{G}_{4,\alpha}=0$, $g_{4,\alpha}=g_2^{\eff}=V(0)-V(Q_B)$. Therefore, as we shall see below, the Drude weight
does  not renormalize. See  discussion at the end of Sec.~\ref{sec:luttparam}.

\subsection{Gradient expansion for long-range  interactions}\label{sec:gradexp}
We can simplify the above expressions if we assume a non-singular interaction
 of range $\xi\gg \max\{a,\sqrt{g_n}\}$, and a density such that $k_F\xi\gg1$ (for the
 Coulomb interaction, see Sec.~\ref{sec:Coulomb}). Let us define
\begin{equation}
  M_2=\int\!\frac{dq}{2\pi}q^2V(q)=-\partial_x^2V(x)\big|_{x=0}.
  \label{eq:M2}
\end{equation}
For an interaction of strength $V_0$ at short distances and range $\xi$, i.e.\ $V(x)\simeq V_0f(x/\xi)$ with $f$ smooth, $f(0)=1$, we have $M_2\sim V_0/\xi^2\sim V(q=0)/\xi^3$, since $V(q=0)\sim V_0\xi$. For instance, for $V(x)=V_0e^{-x^2/2\xi^2}$, $M_2=V_0/\xi^2=V(q=0)/\sqrt{2\pi}\,\xi^3$.
Using $D^2_n(k,k')\simeq g_n(\bar k)(k-k')^2$, where $\bar k=(k+k')/2$ is the midpoint, the
derivative in Eq.~\eqref{eq:dg4b} acts only on the midpoint,
$(\partial_k+\partial_{k'})D^2_n(k,k')\simeq\partial_kg_n(\bar k)(k-k')^2$. Since $V(k'-k)$
restricts the integral to $|k'-k|\lesssim\xi^{-1}\ll k_F$, we can set $\bar k\simeq k_{F,\alpha}$
and, because $k'$ lies on one side of the Fermi point only, extend the integration to a half-line.
With $\int_0^\infty dq\,q^2V(q)=\pi M_2$, Eq.~\eqref{eq:dg4b} yields
\begin{align}
  \delta g^{G}_{4,\alpha}&\simeq\pi M_2\,\eta_\alpha(\partial_kg_n)_\alpha ,\nonumber\\
  \hbar v^{G}_\alpha&=\frac{\delta g^{G}_{4,\alpha}}{2\pi}\simeq\frac{M_2}2\,\eta_\alpha(\partial_kg_n)_\alpha,
  \label{eq:vgeo}
\end{align}
where $v^{G}_\alpha$ is the geometric contribution to the Hartree-Fock velocity [cf.\
Eq.~\eqref{eq:g4b}]. Only the gradient of the metric appears. Thus, a uniform metric
shifts the band rigidly, consistent with the algebra of Appendix~\ref{app:algebra}, whose first
non-commutativity is $\propto\partial_kg$. For $g_n(k)=\bar g-\delta g\cos ka$,
$|\hbar v^{G}_\alpha|\le\frac{M_2a}2\delta g\le\frac{M_2a}2\Omega_I$, that is, the geometric velocity is
bounded by the Wannier spread. Finally, evaluated in the same way at the Fermi points, the geometric
part of Eq.~\eqref{eq:Sigmasplit} is $\simeq\frac12M_2g_\alpha$, so that the geometric exchange also
shifts the Fermi points through Eq.~\eqref{eq:enrl}, by $\delta k_c\simeq-M_2\Delta g/4\hbar\bar v$. Keep in mind that
even for weak interactions this shift cannot be neglected because it changes the velocity asymmetry of the
reference band by $\hbar\,\delta k_c\big(1/m^{(0)}_R+1/m^{(0)}_L\big)$, which is of the same order as
$(\delta g^{G}_{4,R}-\delta g^{G}_{4,L})/2\pi\hbar$ (cf.\ Sec.~\ref{sec:ARS-HF}). Only in the
couplings that are already of first order in the interaction ($\delta g^{G}_{4,\alpha}$,
$g_2^{\eff}$, and $\Delta g$ in the QMD term) does it produce corrections of second order. 
Both contributions to the velocity asymmetry of a symmetric reference band, the shift $\delta k_c$ and $\delta g^{G}_{4,R}-\delta g^{G}_{4,L}$, are thus of order $M_2\ell^3/\hbar\sim V_0\ell^3/\hbar\xi^2$, with $\ell\sim\max\{a,\sqrt{g_n}\}$ the geometric length. By contrast, the QMD coefficient of the plasmon splitting [Eq.~\eqref{eq:dw}] is of order $V(q=0)\Delta g/\hbar\sim V_0\xi\ell^2/\hbar$. The $O(q)$ and $O(q^3)$ terms of $\Delta\omega(q)$ are therefore comparable at $q_\ast\sim(\ell/\xi^3)^{1/2}$, independently of the interaction strength, and $q_\ast\xi\sim(\ell/\xi)^{1/2}\ll1$. Thus, the QMD term can exceed the $O(q)$ term in the window $q_\ast<|q|\ll\xi^{-1}$, provided the one-loop corrections are also suppressed (see Sec.~\ref{sec:NRPlasmon}).

%=====================================================================
\section{Bosonization with asymmetric Fermi points}\label{sec:boson}
%=====================================================================

In this section, we  bosonize the quasiparticle Hamiltonian, Eq.~\eqref{eq:Hqp}. This is the one-body part of the
problem, for a band whose Fermi points $k_{F,R}$ and $k_{F,L}$ are not related by symmetry. The
residual two-body vertex is bosonized in Sec.~\ref{sec:interaction}.

\subsection{Gauge-invariant chiral fields}\label{sec:auxLM}

As discussed above, the band $n$ crosses the chemical potential $\mu$ at the self-consistent Fermi points $k_{F,L}<k_{F,R}$ of
Eqs.~\eqref{eq:enrl} and \eqref{eq:kc}. All lower bands ($m<n$) are filled and higher bands empty, separated by gaps.
The band operators and envelopes are defined only up to the gauge transformation
\begin{equation}
  c_{n,k}\to e^{i\lambda(k)}c_{n,k},\qquad \ket{u_{n,k}}\to e^{-i\lambda(k)}\ket{u_{n,k}},
  \label{eq:gauge}
\end{equation}
which leaves $\Psi(x)$ invariant and shifts $A_n(k) \to A_n(k) +\partial_k \lambda(k)$. Operators built from the
$c_{n,k}$ of a fixed gauge are therefore not physical by themselves. We shall remove this redundancy
from the outset by dressing the band fermions with a Berry-phase Wilson line that includes a
Zak-phase term. With the Wannier center $\bar x=\gamma_{\rm Zak}a/2\pi$ and the center $k_c$ of the
Fermi sea as base point, we define:
\begin{equation}
\tilde\Lambda(k)=\int_{k_c}^{k}\big[A_n(k')-\bar x\big]\,dk' ,
  \label{eq:Lambdatilde}
\end{equation}
and introduce the right- and left-moving fields of the auxiliary Luttinger model (LM) as follows:
\begin{equation}
  \begin{split}
  \psi_\alpha(p)&\equiv e^{-i\tilde\Lambda(k_{F,\alpha}+\eta_\alpha p)}\,c_{n,k_{F,\alpha}+\eta_\alpha p},\\
  \psi_\alpha(x)&=\frac1{\sqrt L}\sum_{p}  e^{i\eta_\alpha px}\psi_\alpha(p),
  \end{split}
  \label{eq:aux}
\end{equation}
where $\eta_R=+1$, $\eta_L=-1$. The first line defines $\psi_\alpha(p)$ within the momentum shells
$|p|<\Lambda_c<k_F$ around each Fermi point, where the band dispersion is expanded.  In our convention here, $p>0$ labels the states that lie outside the Fermi sea for \emph{both} chiralities. At the end of the subsection, we discuss 
the field-theoretic limit, in which the sum runs over all $p$. The two Fermi momenta enter only through the
envelopes and the phase factors $e^{ik_{F,\alpha}x}$ below. The dressed envelopes are
$\ket{\tilde u_{n,k}}=e^{i\tilde\Lambda(k)}\ket{u_{n,k}}$, so that the combinations
$\tilde u_{n,k}(x)\,e^{-i\tilde\Lambda(k)}c_{n,k}=u_{n,k}(x)c_{n,k}$, and hence $\Psi(x)$, are
unchanged by gauge transformations. The dressing has the following three important properties:
\begin{enumerate}
  \item \emph{Gauge invariance:} Under Eq.~\eqref{eq:gauge},
$\tilde\Lambda(k)\to\tilde\Lambda(k)+\lambda(k)-\lambda(k_c)$, so
  $\psi_\alpha(p)\to e^{i\lambda(k_c)}\psi_\alpha(p)$, i.e.\ only a global phase survives.
  Densities, the currents $J_\alpha$ and the density field $\phi$ introduced below are all gauge
  invariant; the phase field $\theta$ shifts by the constant $\lambda(k_c)$, i.e.\ by a $U(1)$
  rotation generated by the total particle number.
  
  \item \emph{Periodicity and locality:} With the boundary condition~\eqref{eq:bc}, we have
  $\int_{k-G}^{k}(A-\bar x)\,dk'=\gamma_{\rm Zak}-G\bar x=0$, so the dressing is single valued
  over the Brillouin zone. A pure Wilson line ($\bar x\to 0$) would leave the mismatch
  $e^{i\gamma_{\rm Zak}}$ after one circuit, i.e.\ a discontinuity of $\tilde\Lambda(k)$ somewhere in the
  1BZ; the Zak-phase term removes it. In the dressed gauge the connection is the
  constant $\tilde A=\bar x$: this corresponds to the 1D maximally localized (smooth
  parallel-transport) gauge~\cite{MarzariRMP}, and the fields $\psi_\alpha(x)$ are local
  everywhere. The Wannier center $\bar x$ is gauge invariant modulo $a$ and it is measured from the origin of the position operator $\hat x$. The Wannier
center informs us about  where the band charge sits within the unit cell.
  \item \emph{Compatibility with bosonization:} $\tilde\Lambda$ is a c-number function (i.e.\ not
  an operator). Therefore, Eq.~\eqref{eq:aux} is a $k$-dependent phase redefinition. The
  anti-commutators of the dressed operators are canonical and the filled Fermi sea is the same
  vacuum (it is gauge invariant). Thus, normal ordering and the Schwinger term in the Kac-Moody
  algebra (see Table~\ref{tab:notation}) are not modified, the quasiparticle Hamiltonian is diagonal
  in $k$, and the Klein factors pick up only a global phase. The standard bosonization dictionary~\cite{GNT,Giamarchi} used below
  therefore applies directly.
\end{enumerate}

Expanding the field operator near the Fermi points,
\begin{equation}
  \begin{split}
  \Psi(x)\simeq\sqrt a\big[&\Psi_0(x)+e^{ik_{F,R}x}\tilde u_{n,k_{F,R}}(x)\psi_R(x)\\
  &+e^{ik_{F,L}x}\tilde u_{n,k_{F,L}}(x)\psi_L(x)\big]+\dots,
  \end{split}
  \label{eq:Psiexp}
\end{equation}
where $\Psi_0(x)$ annihilates fermions in the gapped bands. The ellipsis denotes gradient
corrections from the expansion of the $k$-dependence of $\tilde u_{n,k}(x)$.

Let us next discuss how the field-theoretic (continuum) limit must be taken. The auxiliary LM is obtained by stripping off the
envelopes and  extending the momentum sum to all $p$ over an infinitely deep Dirac sea
$\ket D$~\cite{GNT,Giamarchi}, with anti-periodic boundary conditions, $p=\frac{2\pi}L(m-\frac12)$.
Formally this is the continuum limit of the lattice, $a\to0$, in which $G=2\pi/a\to\infty$ and the
Brillouin zone becomes the real line. The limit is taken at fixed values of the Fermi-point band/geometric data
($v_\alpha$, $m_\alpha$, $g_\alpha$, $(\partial_kg)_\alpha$, $\bar x$, $F_1$, $F_2$), which enter the
low-energy theory as coupling constants. Thus, only the momentum range of the auxiliary fields is extended, and  not the
lattice structure encoded in these couplings. In addition, the following three remarks are in order:
\begin{enumerate}
  \item \emph{Choice of the base point:} With the base point $k_c$ in Eq.~\eqref{eq:Lambdatilde}, the dressing phases at
  the two Fermi points are $\tilde\Lambda(k_{F,R})=\int_{k_c}^{k_{F,R}}(A-\bar x)\,dk$ and
  $\tilde\Lambda(k_{F,L})=-\int_{k_{F,L}}^{k_c}(A-\bar x)\,dk$, and their difference is the dressed
  phase along the occupied arc,
  \begin{equation}
    \begin{split}
    \tilde\Lambda(k_{F,R})-\tilde\Lambda(k_{F,L})&=\int_{k_{F,L}}^{k_{F,R}}(A-\bar x)\,dk\\
    &=\Gamma_{\rm occ}-\arg F_1-Q_B\bar x .
    \end{split}
    \label{eq:relphase}
  \end{equation}
  This fixes the relative phase of $\psi_R$ and $\psi_L$ and hence the phase of $\tilde F_1$ in
  Eq.~\eqref{eq:F1} below. The arc is finite and lies inside the physical band, so the relative phase of
  the two branches is a property of the physical Fermi sea, not of the auxiliary Dirac sea. A different choice for the base point multiplies both branches by the same constant phase. 
  \item \emph{Dirac sea:} 
  In the physical band the two branches share one Fermi sea, $[k_{F,L}, k_{F,R}]$. The auxiliary LM instead gives each branch its own momentum line, $p \in \left[ -\infty, +\infty\right]$, adding filled states at $p < -\Lambda_c$ and empty ones at $p > \Lambda_c$. The added states have no physical counterpart (see remark 3); outside the shells the label $k = k_{F,\alpha} + \eta_{\alpha} p$ is bookkeeping only. The physical low-energy subspace ($\ket F$ and its particle--hole and zero-mode excitations within the shells) is identified with the corresponding subspace built on $\ket D$, with $\ket F \leftrightarrow \ket D$ at $N_R = N_L = 0$. The occupied arc between the physical Fermi points is unaffected by the extension, which is why the relative phase~\eqref{eq:relphase} of remark 1 is a property of the physical band.
\item \emph{The Bloch envelopes need not be continued outside the physical band:} The auxiliary LM is the free theory of
two chiral fermions on $\ket D$ and it has no envelopes. Physical operators enter through the
dictionary of Sec.~\ref{sec:density}, as finite sums of normal-ordered current polynomials
($J_\alpha$, $\no{J_\alpha^2}$, \dots) whose coefficients are Taylor coefficients at
$k_{F,\alpha}$. These polynomials are defined on $\ket D$ without reference to any band.
Nothing in this construction requires form factors for the added states. The physical matrix elements and the Schwinger term
(Appendix~\ref{app:algebra}) depend on the form factors only near the Fermi points $k_{F,\alpha}$,
because Pauli blocking confines all low-energy particle--hole transfers to the shells. The
non-local data of the theory, the arc phase~\eqref{eq:relphase} and the umklapp phases, are
integrals over the physical band. Similarly, $\tilde\Lambda$ is needed only inside the
shells and in the occupied arc. The gradient expansion requires that the form factors vary 
slowly on the scale of the transfers involved, $q\sqrt{g_\alpha}\ll1$ and
$|q\,(\partial_kg)_\alpha|\ll g_\alpha$.

\end{enumerate}

\subsection{Auxiliary Luttinger model}

Using the above definitions, we can introduce the chiral currents:
\begin{align} J_\alpha(x)&=\no{\psi_\alpha^\dagger(x)\psi_\alpha(x)}=\frac1L\sum_qe^{-i\eta_\alpha qx}J_\alpha(q),\\
J_\alpha(q)&=\int_0^Ldx\,e^{i\eta_\alpha qx}J_\alpha(x) \\
&=\sum_p\no{\psi_\alpha^\dagger(p+q)\psi_\alpha(p)},
\end{align}
which obey the $u(1)_R\otimes u(1)_L$ Kac-Moody algebra~\cite{Haldane,GNT,Giamarchi}:
\begin{equation}
[J_\alpha(q),J_\beta(q')]=\frac{q'L}{2\pi}\,\delta_{q+q',0}\,\delta_{\alpha\beta}.
  \label{eq:KM}
\end{equation}
The c-number is the result of  $\sum_p(n_{p+q}-n_p)$, which is $-qL/2\pi$ at $q>0$ for both branches~\cite{Giamarchi,GNT}. For the LM, it does
not depend on where the Fermi points are. The operator $J_\alpha(q)$ with $q>0$ increases the energy and changes
the momentum by $\eta_\alpha q$ around the Fermi point $k_{F,\alpha}$ ($\alpha = R, L$). The zero modes $N_\alpha=J_\alpha(q=0)$ measure the additional carriers added to or removed from  each branch. As usual, it is also useful to introduce $N=N_R+N_L$, i.e. the total particle number (relative to $\ket D$ with $N = 0$) and the total current $J=N_R-N_L$
($J = 0$ for $\ket D$).

The chiral boson fields are defined 
by~\cite{Giamarchi,GNT}:
\begin{equation}
J_\alpha(x)=\partial_x\phi_\alpha(x)/2\pi
\end{equation}
Using them, we can bosonize the chiral fields~\cite{Giamarchi,GNT}:
\begin{equation}
\psi_\alpha(x)=\frac{\chi_\alpha}{\sqrt{2\pi a_0}}e^{i\eta_\alpha\phi_\alpha(x)},
  \label{eq:bosonization}
\end{equation}
where $a_0\to0^+$ is the short-distance cutoff (distinct from $a$) and $\chi_\alpha$ are Majorana
Klein factors, $\{\chi_\alpha,\chi_\beta\}=2\delta_{\alpha\beta}$. The density and phase fields
$\phi=\frac12(\phi_R+\phi_L)$, 
$\theta=\frac12(\phi_R-\phi_L)$ are canonically conjugate to each other, i.e. they 
obey
$[\theta(x),\partial_{x'}\phi(x')]=[\phi(x),\partial_{x'}\theta(x')]=-i\pi\delta(x-x')$. Finally, 
\begin{align}
\delta\rho(x)&=J_R(x)+J_L(x)=\frac{1}{\pi}\partial_x\phi(x),\label{eq:drho}\\
j(x) &= J_R(x) - J_L(x) = \frac{1}{\pi} \partial_x \theta(x),
  \label{eq:j}
\end{align}
describe the fluctuations of the auxiliary LM density ($\delta \rho$) and current ($j$).
Expanding the Hartree-Fock dispersion around each Fermi
point, $E_n(k_{F,\alpha}+\eta_\alpha p)-\mu=\hbar v_\alpha p+\hbar^2p^2/2m_\alpha+\hbar\gamma_\alpha p^3/6$, with
$\hbar\gamma_\alpha=\eta_\alpha\partial_k^3E_n|_{k_{F,\alpha}}$, $v_\alpha$ and $m_\alpha$ given by Eqs.~\eqref{eq:valphaparam} and ~\eqref{eq:bandparam}, and using point splitting
(Appendix~\ref{app:pointsplit}),
we obtain the following expression for the quasiparticle Hamiltonian:
\begin{equation}
  \begin{split}
  H_{\rm qp}=\sum_{\alpha}\int_0^Ldx\Big[&\pi\hbar v_\alpha\no{J_\alpha^2(x)}
  +\frac{2\pi^2\hbar^2}{3m_\alpha}\no{J_\alpha^3(x)}\\
  &+\frac{\pi\hbar\gamma_\alpha}{12}\no{(\partial_xJ_\alpha)^2}\\
  &+\frac{\pi^3\hbar\gamma_\alpha}{3}\no{J_\alpha^4(x)}\Big].
  \end{split}
  \label{eq:Hkin}
\end{equation}
The velocities and curvatures of the two branches are in general different.
Notice that there is no term
linear in the zero modes: The constant terms of the expansion give
$\sum_\alpha[E_n(k_{F,\alpha})-\mu]N_\alpha$, which vanishes because both Fermi points lie at the
same chemical potential, Eq.~\eqref{eq:enrl}. A term $\frac12[E_n(k_{F,R})-E_n(k_{F,L})]J$ would
displace the current zero mode $J$ and give the ground state a persistent current; the equilibrium
condition~\eqref{eq:enrl} is the statement that such a term is absent. The leading (marginal) quadratic part of Eq.~\eqref{eq:Hkin} reads
\begin{equation}
  \begin{split}
  H_{\rm qp}^{(2)}={}&\frac{\hbar\bar v}{2\pi}\int dx\,\big[\no{(\partial_x\phi)^2}+\no{(\partial_x\theta)^2}\big]\\
  &+\frac{\hbar\Delta v}{2\pi}\int dx\,\no{\partial_x\phi\,\partial_x\theta},
  \end{split}
\end{equation}
with $\bar v=\frac12(v_R+v_L)$ and $\Delta v=v_R-v_L$; for $\Delta v=0$ it takes the familiar
form~\cite{Giamarchi,GNT}.
The irrelevant quadratic term $\propto\gamma_\alpha$ in Eq.~\eqref{eq:Hkin} contributes at $O(q^2)$ to the mode matrix in Sec.~\ref{sec:quadH}.
The same bosonization dictionary maps momentum-weighted fermion bilinears to higher
powers of the currents, $\sum_pp\no{\psi^\dagger_\alpha(p)\psi_\alpha(p)}=\pi\int dx\no{J_\alpha^2(x)}$.
It is by this route that the $k$-dependence of the form factors produces marginal and irrelevant
operators in the bosonization formulas below.

\subsection{Band-projected density: Smooth component}\label{sec:density}

Projecting the physical density onto band $n$ gives
$\rho_n(x)\simeq\bar\rho_n(x)+m_B(x)$, i.e. a smooth part and a backscattering part. In this section we
discuss the bosonized form of the smooth part, $\bar\rho_n(x)$. In terms of the dressed
fields~\eqref{eq:aux}, $\bar\rho_n(q)=\bar\rho_{n,R}(q)+\bar\rho_{n,L}(q)$ with
\begin{equation}
  \begin{split}
\bar\rho_n(q)=\sum_{|p|<\Lambda_c}\Big[&\tilde\cF_q(k_{F,R}+p)\,\psi^\dagger_R(p+q)\psi_R(p)\\
  &+\tilde\cF_q(k_{F,L}-p)\,\psi^\dagger_L(p-q)\psi_L(p)\Big],
  \end{split}
  \label{eq:rhoB}
\end{equation}
where $\Lambda_c<k_F$ is a momentum cutoff and the form factor is
\begin{equation}
  \begin{split}
\tilde\cF_q(k)&=\braket{\tilde u_{k+q}}{\tilde u_k}=\cF_q(k)\,e^{-i\int_k^{k+q}(A-\bar x)}\\
  &=e^{iq\bar x}\exp\!\Big[-\tfrac12g(\bar k)\,q^2 + O(q^3)\Big],
  \end{split}
  \label{eq:Ftilde}
\end{equation}
where $\bar k=k+q/2$ denotes the midpoint of the integration limits. Up to the common factor $e^{iq\bar x}$, $\tilde\cF_q$ is the Pancharatnam
invariant of the segment $[k,k+q]$. The terms proportional to $A$ and $\partial_k A$ in Eq.~\eqref{eq:overlap}
cancel identically and therefore $|\tilde\cF_q|^2=F(k,q)$. Expanding around $p=0$ using
$g(k_{F,\alpha}+\eta_\alpha p)\simeq g_\alpha+\eta_\alpha(\partial_kg)_\alpha p$ and transforming
back to real space,
\begin{equation}
  \begin{split}
  \bar\rho_{n,\alpha}(x)&=e^{-\bar x\partial_x}\Big[J_\alpha(x) +\tfrac12g_\alpha\,\partial_x^2J_\alpha(x)\\
  &+\tfrac12\eta_\alpha\pi(\partial_kg)_\alpha\,\partial_x^2\left( \no{J_\alpha^2(x)}\right)+\cdots\Big],
  \end{split}
  \label{eq:rhochiral}
\end{equation}
or, to leading order in Fourier space,
$\bar\rho_{n,\alpha}(q)\simeq e^{iq\bar x}e^{-g_\alpha q^2/2}J_\alpha(\eta_\alpha q)$. Every
coefficient in Eq.~\eqref{eq:rhochiral} is gauge invariant, and the result has the same form as
for symmetric Fermi points, with the geometric data evaluated at $k_{F,\alpha}$. We can liken the above expression to a multipolar expansion.  The translation
$e^{-\bar x\partial_x}$ is common to both chiralities and has the physical effect of placing the band charge at
its Wannier center relative to the origin of  the position operator $\hat x$. The first geometrically non-trivial effect is the second moment of the charge distribution
(the 1D analogue of a quadrupole): each chiral charge density is smeared over the quantum-metric
length $\ell_\alpha=\sqrt{g_\alpha}$, which is the gauge-invariant spread of the wave packet at each Fermi point.
This is consistent with the interpretation of the quantum metric as the electric quadrupole
moment of the Bloch states put forward in Ref.~\cite{Gao2019}: Upon coupling to an external
potential, the term $\tfrac12 g_\alpha\partial_x^2J_\alpha$ couples to the electric-field gradient
$\partial_xE$, like the quadrupolar energy correction found there.
It is worth mentioning that these results imply that, when $\mathcal P$ and $\mathcal T$ are both broken,
right and left movers carry clouds of different size since $\Delta g\neq0$. This leads to  the
$O(q^3)$ nonreciprocity of 
plasmon dispersion~\cite{ARS} discussed below, in Sec.~\ref{sec:plasmon}. Notice that there is no chirality-dependent dipole
displacement.

\subsection{Backscattering component  of the density}\label{sec:2kF}

The cross term of Eq.~\eqref{eq:Psiexp} gives the backscattering (B) part of the density,
\begin{equation}
  \begin{split}
m_B(x)&=e^{iQ_Bx}\,\tilde n_B(x)\,\psi_L^\dagger(x) \psi_R(x) +{\rm H.c.},\\
  \tilde n_B(x)&=a\,\tilde u^*_{n,k_{F,L}}(x)\tilde u_{n,k_{F,R}}(x),
  \end{split}
  \label{eq:ntr}
\end{equation}
which oscillates with the backscattering wavevector $Q_B=k_{F,R}-k_{F,L}=2\pi\rho_F$ of
Eq.~\eqref{eq:QB}, whatever the position $k_c$ of the Fermi sea. $\tilde n_B(x)$ is the
transition density between the two Fermi points (in tight-binding models it lives on the orbitals,
Sec.~\ref{sec:TB}). Its cell average is
\begin{align}
  \tilde F_1&=\braket{\tilde u_{n,k_{F,L}}}{\tilde u_{n,k_{F,R}}}=|F_1|\,e^{i(\Gamma_{\rm occ}-Q_B\bar x)},
  \label{eq:F1}
\end{align}
with $F_1 \equiv\braket{u_{n,k_{F,L}}}{u_{n,k_{F,R}}}$. This follows from
$\arg F_1+\int_{k_{F,L}}^{k_{F,R}}(A-\bar x)\,dk=\Gamma_{\rm occ}-Q_B\bar x$ [cf.\
Eq.~\eqref{eq:Gammaocc}] and is manifestly gauge invariant. Using Eq.~\eqref{eq:bosonization},
$\psi_L^\dagger\psi_R=(\Gamma/2\pi a_0)e^{2i\phi}$, we arrive at
\begin{equation}
  m_B(x)=\frac{\Gamma}{2\pi a_0}\big[e^{iQ_Bx}\tilde n_B(x)e^{2i\phi(x)}-{\rm H.c.}\big].
\end{equation}
Next we average $m_B(x)$ over the unit cell, taking into account that $\phi(x)$ varies slowly on
the scale of $a$ and that $\tilde{n}_B(x)$ is periodic,
$\tilde{n}_B(x)= \sum_{\ell} c_\ell e^{i\ell G x}$, with $c_0 \propto \tilde{F}_1$. After setting
$\Gamma=i$,
\begin{equation}
  \overline{m_B(x)}_{\mathrm{cell}} \simeq-\frac{|F_1|}{\pi a_0}\sin\!\big(Q_B(x-\bar x)+2\phi(x)+\Gamma_{\rm occ}\big).
  \label{eq:rho2kF}
\end{equation}
The translation by $\bar x$ matches that of the smooth component~\eqref{eq:rhochiral}, and the
open-path Pancharatnam phase $\Gamma_{\rm occ}$ enters as the phase of the backscattering density
relative to the gauge-invariant field $\phi$. Keeping the momentum dependence of the overlap near
the Fermi points only adds gradient corrections.

In a translation-invariant TLL the zero mode of $\phi$ is free to fluctuate, i.e. the density waves slide and thus no phase in Eq.~\eqref{eq:rho2kF} fixes where the oscillation is pinned. Only the phase of $m_B$
relative to whatever pins $\phi$ is physical.
\begin{itemize}
\item \emph{Single impurity potential:} To first order in an impurity potential acting at $x_0$ on the  local density, the Friedel oscillation pattern of the induced density is given by
$\Delta\rho(x)\propto{\rm Re}\big[e^{iQ_B(x-x_0)}\tilde n_B(x)\tilde n^*_B(x_0)\big]$ times a
power law of $|x|$ (at zero temperature). If the impurity couples to the cell-averaged density,
then $\tilde n^*_B(x_0)$ is replaced by $\tilde F_1^*$, the phases cancel, and the pattern is
centered on the impurity.
\item \emph{Umklapp scattering at commensurate filling (i.e. $\delta=2Q_B-G=0$):} In an umklapp process, two electrons are
transferred from the right to the left Fermi point (or vice versa), one by each density factor of the interaction. The first transfer has overlap $\tilde F_1$. The second lands one electron at $k_{F,L}-Q_B\equiv k_{F,R}-G$. Since $\ket{u_{n,k-G}}=e^{iG\hat x}\ket{u_{n,k}}$, its bare overlap is
\begin{equation}
\begin{split}
    F_2&=\bra{u_{n,k_{F,L}}}e^{iG\hat x}\ket{u_{n,k_{F,R}}}\\
    &=\braket{u_{n,k_{F,L}}}{u_{n,k_{F,R}-G}},
\end{split}
  \end{equation}
  i.e.\ the first harmonic of the undressed transition density
  $n_B(x)=a\,u^*_{n,k_{F,L}}(x)u_{n,k_{F,R}}(x)$. Its dressed version is
  $\tilde F_2=|F_2|e^{i(\Gamma_{\rm emp}+\gamma_{\rm Zak}-Q_B\bar x)}$. The exchange term involves
  the same two transfers, so the antisymmetrized umklapp term reads
  \begin{equation}
  \begin{split}
  H_u&=g_u\int dx\, \Bigl[ \tilde F_1\tilde F_2\,e^{i\delta x} \psi_L^\dagger(x)\psi_R(x) \\
  &\qquad \times \psi_L^\dagger(x+a_0)\psi_R (x+a_0)  +{\rm H.c.}  \Bigr]
  \end{split}
  \end{equation}
  Here $g_u$ is a real coupling. In bosonizing this operator, the splitting cut-off $a_0$ is taken to zero
   in the slowly varying chiral Fermi fields. This yields
  \begin{equation}
  H_u=-\frac{2g_u|F_1F_2|}{(2\pi a_0)^2}\!\int\! dx\cos\!\big(4\phi+\tilde\beta+\delta x\big),\label{eq:Hu}
  \end{equation}
  where $\tilde\beta=\arg(\tilde F_1\tilde F_2)=\Gamma_{\rm occ}+\Gamma_{\rm emp}+\gamma_{\rm Zak}-2Q_B\bar x$,
  which reduces to $\Gamma_{\rm occ}+\Gamma_{\rm emp}$ at commensurability ($\delta = 0$), since
  $2Q_B\bar x=G\bar x=\gamma_{\rm Zak}$. Pinning $\phi$ at the minimum and inserting it into
  Eq.~\eqref{eq:rho2kF}, the translation $\bar x$ cancels and
  \begin{align}
   & \langle \overline{m_B(x)}_{\rm cell}\rangle \propto\pm\big(|F_1|-{\rm sgn}(g_u)\,|F_2|\big)\nonumber\\
   &\qquad\times
   \cos\big(Q_Bx+\varpi+c_u\big),\\
   &\varpi=\tfrac12\arg\frac{F_1}{F_2} \nonumber\\
   &=\tfrac12\big(\Gamma_{\rm occ}-\Gamma_{\rm emp}-\gamma_{\rm Zak}\big)\pmod\pi.
    \label{eq:varpi}
  \end{align}
  Here $c_u=-\pi/2$ for $g_u>0$ and $0$ for $g_u<0$; the sign labels the two degenerate pinned
  states, related by a translation by $a$. 
  At commensurability, the $\ell=-1$ harmonic of $\tilde n_B(x)$, whose amplitude is $\tilde F_2$, oscillates at $Q_B-G=-Q_B$ and therefore contributes to the same Fourier component as the cell average $\tilde F_1$. 
  At the minimum of Eq.~\eqref{eq:Hu} the two contributions are in phase for $g_u<0$ and in antiphase for $g_u>0$, so their sum has the phase $\varpi+c_u$ and the amplitude $|F_1|-{\rm sgn}(g_u)|F_2|$.
  The full spatial dependence of the charge-density wave
  is $\rho_{\rm CDW}(x)\propto\pm{\rm Re}[\bar c_u\,e^{iQ_Bx}n_B(x)e^{-i\beta/2}]$, with the
 combination $\beta=\arg(F_1F_2)$, and $\bar c_u=-i$ ($g_u>0$) or $1$
  ($g_u<0$).
\end{itemize}
The offset $\varpi$ is defined modulo $\pi$ (the $\pm$ label) and refers to the origin of the
position operator $\hat x$: Moving the origin by $a/2$ changes it by $\pi/2$. The position of a
commensurate density wave is thus fixed by the intracell structure of the transition density through the  operator $e^{iG\hat x}$  and can be written in terms of gauge invariants, namely the Zak and two Pancharatnam phases.

Let us finally discuss the amplitudes of  Friedel oscillations and CDW order. The latter are non-universal in general. However, as far as band geometry is concerned, the above results imply an overall reduction of the amplitude of backscattering oscillations and
density-wave order by $|F_1|\le1$ relative to a geometrically trivial band, and, for a commensurate density wave, by $|F_1|-{\rm sgn}(g_u)|F_2|$.
 
\subsection{Remarks on the gauge-invariant construction}\label{sec:gaugeinv}

 In this subsection, we briefly discuss the consequences of using  different types of dressings of the auxiliary LM Fermi operators $\psi_{\alpha}(p)$. For example, had we used the undressed operators $c_{n,k_{F,\alpha}+\eta_\alpha p}$ of an arbitrary gauge, the
same expansion with $\cF_q(k)$ would give
\begin{align}
  \bar\rho_{n,\alpha}(x)&=e^{-A_\alpha\partial_x}\Big[J_\alpha(x)-\eta_\alpha\pi A'_\alpha\,\partial_x
  \left( \no{J_\alpha^2(x)} \right) \nonumber\\
&\qquad\qquad +\tfrac12g_\alpha\,\partial_x^2J_\alpha(x) +\cdots\Big].
  \label{eq:rhochiral2}
\end{align}
The branch-dependent translations by $A_\alpha$ and the $A'_\alpha$ current term are gauge
artifacts. According to Eq.~\eqref{eq:gauge}, $c^\dagger_{n,k+q}c_{n,k}$ transforms into
$e^{-i[\lambda(k+q)-\lambda(k)]} c^\dagger_{n,k+q}c_{n,k}\simeq e^{-iq\lambda'_\alpha}(1-iq\bar p\lambda''_\alpha\eta_\alpha+\dots)c^\dagger_{n,k+q}c_{n,k}$,
where $\bar p$ is the offset of the mid-point $k+q/2$ from $k_{F,\alpha}$, i.e.\ $k+q/2=k_{F,\alpha}+\eta_\alpha\bar p$,
which translates $J_\alpha$ and mixes it with $\no{J_\alpha^2}$, while the shifts
$A_\alpha\to A_\alpha+\lambda'_\alpha$ and $A'_\alpha\to A'_\alpha+\lambda''_\alpha$ compensate this
exactly. Since $\lambda'(k_{F,R})$ and $\lambda'(k_{F,L})$ can be chosen independently, even
$\Delta A=A_R-A_L$ can be gauged away. The dressing of Eq.~\eqref{eq:aux} replaces these artifacts
by the gauge-invariant Wannier center $\bar x$. The Berry connection $A_n(k)$ is physical only in
gauge-invariant combinations: the Zak phase, the Pancharatnam phases, and the overlap ratios that
fix pinned density waves (see Sec.~\ref{sec:2kF}).

One may instead dress the operators with the pure Wilson line $e^{-i\int_{k_c}^kA}$ along one of
the two inequivalent arcs joining $k_{F,L}$ and $k_{F,R}$: the occupied arc $[k_{F,L},k_{F,R}]$ or
the empty arc from $k_{F,L}$ to $k_{F,R}-G$. Such a dressing is parallel transport ($\tilde A=0$),
but it cannot be periodic: it has a jump of $\gamma_{\rm Zak}$ somewhere in the zone, which must be
placed far from both Fermi points for the fields to be local, and processes routed across the
jump acquire its phase. Dressing along the occupied arc gives
$\tilde F_1=|F_1|e^{i\Gamma_{\rm occ}}$ and $\tilde F_2=|F_2|e^{i(\Gamma_{\rm emp}+\gamma_{\rm Zak})}$,
i.e.\ Eqs.~\eqref{eq:F1} and \eqref{eq:Hu} with $\bar x\to0$; the zero of $\phi$ is then fixed by
the arc convention, and the offset~\eqref{eq:varpi} is unchanged. The Wannier
dressing~\eqref{eq:aux} avoids the choice of arc altogether.

The Wilson lines in the above construction are built from the Bloch envelopes of a single band
(the one that crosses the Fermi level). If the band structure changes, e.g.\ under a
self-consistent mean-field treatment that mixes the bands, the dressing must be rebuilt from the
new band structure. In the present scheme the envelopes are those of the reference state and
$\Sigma^{\HF}_n(k)$ is diagonal in $k$, so only the dispersion and the Fermi points change.

\subsection{Coupling to an electric field}\label{sec:Efield}

The Wannier center $\bar x$ drops out of the projected interaction, Eq.~\eqref{eq:Vntilde}, because
each vertex contains two form factors, whose factors $e^{\pm iq\bar x}$ cancel. The same
cancellation occurs in any bulk response with two density vertices, such as the density--density
response function, and therefore $\bar x$ does not enter the plasmon dispersion (see
Sec.~\ref{sec:plasmon}). However, it does not cancel when the density couples linearly to a field
that is fixed in the lattice frame. Let us consider carriers of charge $e$ in an external potential
$A_0(x)$, with electric field $E=-\partial_xA_0$, and a neutralizing background of density
$\rho_F$ whose charge sits at the origin of $\hat x$ (only $\bar x$ relative to the background is
physical). By Eq.~\eqref{eq:rhochiral}, the carrier density is $\rho_F+\partial_x\phi/\pi$
translated by $\bar x$. Expanding $A_0(x+\bar x)\simeq A_0(x)-\bar xE(x)$ and integrating by parts,
we obtain
\begin{equation}
  \begin{split}
  H_{\rm ext}&=e\!\int\!dx\,\Big\{A_0(x+\bar x)\Big[\rho_F+\frac{\partial_x\phi(x)}{\pi}\Big]-A_0(x)\,\rho_F\Big\}\\
  &\simeq-\!\int\!dx\,P(x)\,E(x),
  \end{split}
  \label{eq:Hext}
\end{equation}
with the polarization
\begin{equation}
  P(x)=\frac{e}{2\pi}\,\vartheta_E(x),\qquad \vartheta_E(x)=Q_B\bar x-2\phi(x),
  \label{eq:Ptheta}
\end{equation}
up to corrections of order $\bar x\,\partial_x\phi\,E$ and the quadrupolar term
$\propto g_\alpha\partial_xE$ of Eq.~\eqref{eq:rhochiral}. The first term of $\vartheta_E$ is the
contribution of the carriers to the polarization of the crystal in the modern
theory~\cite{Zak,KingSmith1993}: $Q_B\bar x=2\pi\rho_F\bar x=\rho_Fa\,\gamma_{\rm Zak}$, i.e.\ each
carrier contributes the dipole $e\bar x$. The second term is the polarization $-e\phi/\pi$ of the
displacement field $u=-\phi/\pi\rho_F$ of the carriers, defined by $\delta\rho=-\rho_F\partial_xu$.
Thus $P=e\rho_F(\bar x+u)$, that is, the Wannier center and the boson displacement enter only through their sum. The same combination appears in the backscattering
density, Eq.~\eqref{eq:rho2kF}, whose phase is
$Q_B(x-\bar x)+2\phi=Q_Bx-2\pi P/e$, i.e.\ the density wave is displaced by $P/e\rho_F=\bar x+u$.
Since $\vartheta_E$ is defined modulo $2\pi$, $P$ is defined modulo $e$. The angle $\vartheta_E$ is also gauge
invariant: under a large gauge transformation, $\lambda(k+G)=\lambda(k)+2\pi m$ in
Eq.~\eqref{eq:gauge}, $\gamma_{\rm Zak}\to\gamma_{\rm Zak}+2\pi m$ and $\bar x\to\bar x+ma$, while
the dressing~\eqref{eq:Lambdatilde} relabels the dressed coordinate by $ma$, so that
$2\phi\to2\phi+mQ_Ba$ at fixed physical position and $\vartheta_E$ is unchanged.

For a uniform field in a translation-invariant bulk, the constant part of $P$ couples only to the
total voltage drop and has no effect on the dynamics. The term $Q_B\bar x$ becomes observable where
translation invariance is broken. To see how this comes about, let us
consider an open chain $0<x<L$, where both
the background and the carriers terminate. The background occupies $[0,L]$, whereas the carriers,
displaced by $\bar x+u(x)$, occupy $[\bar x+u(0),L+\bar x+u(L)]$. In the bulk the carrier density
differs from $\rho_F$ by $-\rho_F\partial_xu$, i.e.\ by the bound charge $-\partial_xP$. At the ends,
slivers of width $\bar x+u$ are left uncompensated: near $x=L$ the carriers protrude beyond the
background, and near $x=0$ the background is uncovered. Since $P$ vanishes outside the chain, the
charge density is the divergence of $P(x)\chi(x)$, with $\chi(x)=\Theta(x)\Theta(L-x)$:
\begin{equation}
  \begin{split}
  \rho_c(x)&=-\partial_x\big[P(x)\chi(x)\big]\\
  &=-\chi(x)\,\partial_xP+Q_R\,\delta(x-L)+Q_L\,\delta(x),
  \end{split}
  \label{eq:rhoc}
\end{equation}
with end charges $Q_R=P(L)$ and $Q_L=-P(0)$, which cancel the integrated bulk charge. Inserting
Eq.~\eqref{eq:rhoc} into $H_{\rm ext}=\int dx\,A_0\,\rho_c$ and integrating by parts reproduces
Eq.~\eqref{eq:Hext}, $H_{\rm ext}=-\int_0^Ldx\,P\,E$, without boundary terms. The end charges are
the steps of $P\chi$ at $x=0$ and $x=L$. Eq.~\eqref{eq:rhoc} holds on scales larger than the widths
of the slivers, of order $\bar x$ and the Wannier spread.  The bulk fixes $Q_{R,L}$ only modulo $e$, because moving one carrier to or from an end
shifts $\phi$ by $\pi$, $\vartheta_E$ by $2\pi$ and $P$ by $e$. The ambiguity $\bar x\to\bar x+a$
does not add to it, because $\vartheta_E$ is invariant under large gauge transformations. In the
gapless TLL, however, $P$ at the ends is not fixed by bulk data: The boundary condition
$\psi_R\propto\psi_L$ pins $2\phi$ at each end to a value set by the scattering phase shift of
the termination, and the Wannier center shows up only in the phase of the Friedel oscillations
near the ends [cf.\ Eq.~\eqref{eq:rho2kF}].
When a commensurate umklapp term, Eq.~\eqref{eq:Hu}, pins $\phi$, $\vartheta_E$ takes the gauge-invariant
value $\vartheta_E=\Gamma_{\rm occ}-\varpi+c_u+\pi/2$ (mod $\pi$), with $\varpi$ and $c_u$ given in and below
Eq.~\eqref{eq:varpi}, and the end charge is fixed modulo $e/2$, the two values corresponding to the
two degenerate pinned states. Likewise, if $\bar x$ varies adiabatically in time, e.g.\ under a slow
modulation of the hoppings, the polarization current $\partial_tP$ contains the pumping term
$e\rho_F\partial_t\bar x$. None of these effects enters the plasmon dispersion, which is a bulk
property involving two density vertices.

%=====================================================================
\section{Bosonization of the residual interaction}\label{sec:interaction}
%=====================================================================

\subsection{Projected two-body vertex}\label{sec:vertex}

Next, we will project the normal-ordered four-fermion term of Eq.~\eqref{eq:HnNO} onto the Fermi-point
shells, using the dressed operators, so that the vertex is $\tilde\Gamma_n$, i.e.\ $\Gamma_n$
built from the dressed form factors $\tilde\cF_q(k)$ introduced above. For a pair of particle--hole transfers in branches $\alpha$ and $\beta$ we use the
mid-point momenta $p_1$ and $p_2$:
\begin{align}
  k_1&=k_{F,\alpha}+\eta_\alpha p_1-\tfrac q2,\nonumber\\
  k_2&=k_{F,\beta}+\eta_\beta p_2+\tfrac q2 .
  \label{eq:midpoints}
\end{align}
The antisymmetrized vertex in the last term of Eq.~\eqref{eq:HnNO} has labelled legs: two
incoming ($k_1$, $k_2$) and two outgoing ($k_1+q$, $k_2-q$). Four relabellings leave each term
unchanged, because the signs of $\Gamma_n$ and of the operator product flip together: the
identity, the exchange of the incoming legs ($k_1\leftrightarrow k_2$), the exchange of the
outgoing legs ($k_1+q\leftrightarrow k_2-q$), and both exchanges. Each four-fermion operator
therefore appears four times in the sum, which the prefactor $\frac1{4L}=\frac1{(2!)^2L}$
compensates. To bosonize, each incoming leg is paired with an outgoing one, so that the vertex
becomes a product of two particle--hole pairs. Exchanging both pairs of legs keeps the pairing
and only reverses the order of the two pairs, $(p_1,p_2,q)\to(p_2,p_1,-q)$. Exchanging only the
incoming or only the outgoing legs changes the pairing, i.e.\ it regroups the operators into the
exchange diagram of Fig.~\ref{fig:gology}, and, when all four legs lie in the same branch $\alpha$, maps 
\begin{equation}
(p_1,p_2,q)\to\big(\tfrac{p_1+p_2\mp\eta_\alpha q}2,\tfrac{p_1+p_2\pm\eta_\alpha q}2,\pm\eta_\alpha(p_2-p_1)\big),
\end{equation}
exchanging the transferred momentum with the relative momentum of the pairs (upper signs
corresponding to the exchange of the outgoing legs).

\emph{Interbranch sector} [Fig.~\ref{fig:gology}(c)--(d)]: Assigning branches to the labelled
legs, with one right and one left mover in each pair of legs, gives $2\times2=4$ assignments:
either incoming leg can be the right mover, and so can either outgoing leg. These four assignments
are the images of one another under the four relabellings, so they contribute equally. We keep the
one in which the right movers are paired with each other, $(k_1,k_1+q)$ in $R$ and $(k_2,k_2-q)$ in
$L$, with the right-moving pair written first [the forward process $g_2$ of
Fig.~\ref{fig:gology}(c)], and multiply by four. This gives the prefactor
$4\times\frac1{4L}=\frac1L$. The two assignments that pair a right mover with a left mover are the
backscattering grouping of Fig.~\ref{fig:gology}(d), with transfer $\simeq Q_B$; they are not lost,
since the $g_1$ process is the exchange term of the antisymmetrized vertex $\Gamma_{RL}$ itself.

\emph{Intra-branch sector} [Fig.~\ref{fig:gology}(a)--(b)]: With all four legs in branch $\alpha$
there is a single branch assignment, and all four relabellings of each operator remain in it. Both
groupings, the Hartree one of Fig.~\ref{fig:gology}(a) and the exchange one of
Fig.~\ref{fig:gology}(b), now carry small transfers and cannot be told apart by branch labels. We
fix the grouping by hand, keeping the identity and the exchange of both pairs of legs (the two
orders of the same pairs), and fold in the two regroupings by symmetry. This gives the prefactor
$2\times\frac1{4L}=\frac1{2L}$, with each operator represented by one grouping only. We keep the
grouping with $|p_2-p_1|<|q|$, which contains the Gaussian point $p_1=p_2=0$; on low-energy states
Pauli blocking restricts each pair to $|p_i|<|q|/2$, so this grouping is selected automatically and
the restriction can be dropped from the sum. In both sectors the total weight per operator is
$\frac1L$; the two prefactors differ only in how many of its labelled versions are written out
explicitly. Thus,
\begin{align}
H_{\alpha\alpha}&=\frac1{2L}\sum_{p_1,p_2,q}\Gamma_{\alpha\alpha}(p_1,p_2;q)\no{\mathcal{O}_\alpha(p_1,q)\,\mathcal{O}_\alpha(p_2,-q)},\label{eq:Haa}\\
H_{RL}&=\frac1{L}\sum_{p_1,p_2,q}\Gamma_{RL}(p_1,p_2;q)\no{\mathcal{O}_R(p_1,q)\,
\mathcal{O}_L(p_2,-q)},\label{eq:HRL}
\end{align}
where $\mathcal{O}_\alpha(p,q)=\psi^\dagger_\alpha\big(p+\eta_\alpha q/2\big)\,\psi_\alpha\big(p-\eta_\alpha q/2\big)$
creates a particle--hole pair of mid-point momentum $k_{F,\alpha}+\eta_\alpha p$ and physical
transfer $q$, and the vertex $\Gamma_{\alpha\beta}(p_1,p_2;q)$ is $\tilde\Gamma_n$ evaluated at the
momenta in Eq.~\eqref{eq:midpoints}.

Next, following~\cite{GNT,ISG}, we expand the
vertices in a series of $p_1$, $p_2$ and $q$, and replace the momentum-weighted bilinears by higher chiral
currents, $J^{(m)}_\alpha(q)=\sum_pp^m\no{\psi^\dagger_\alpha(p+\frac q2)\psi_\alpha(p-\frac q2)}$,
with $J^{(0)}_\alpha=J_\alpha$ and $J^{(1)}_\alpha(q)=\pi\int dx\,e^{i\eta_\alpha qx}\no{J_\alpha^2(x)}$.
Since $\mathcal O_\alpha(p,q)$ carries the physical transfer $q$, whereas $J^{(m)}_\alpha(q)$ carries
the chiral momentum label $q$, $\sum_pp^m\mathcal O_\alpha(p,q)=J^{(m)}_\alpha(\eta_\alpha q)$. Terms independent of
$p_{1,2}$ give quadratic (Gaussian)  operators in the chiral currents (boson fields) whilst terms linear in $p_{1,2}$ result in cubic
operators in the chiral currents (boson fields).

\paragraph*{Intra-branch channel ($O(q^2)$ corrections to $g_4$):} For spinless fermions, Pauli's exclusion principle implies that $\Gamma_{\alpha\alpha}(0,0;0)=0$, therefore the
residual vertex has no $O(q^0)$ coupling within  the same branch. In other words, the entire $O(q^0)$ intra-branch coupling is
contained in the Hartree-Fock velocity $v_\alpha$, through the boundary term of
Eq.~\eqref{eq:g4split}. Expanding Eq.~\eqref{eq:Gammaexplicit} with the dressed form factors
around the mid-points yields
\begin{equation}
  \begin{split}
  \Gamma_{\alpha\alpha}(p_1,p_2;q)={}&\Big[V(0)g_\alpha-\tfrac12V''(0)\\
  &+\tfrac12\eta_\alpha V(0)(\partial_kg)_\alpha(p_1+p_2)\Big]\\
  &\times\big[(p_1-p_2)^2-q^2\big]+\dots,
  \end{split}
  \label{eq:Gammaaa}
\end{equation}
where $V''(0)=\partial_q^2V(q)|_{q=0}$ (we assume a non-singular $V(q)$; see
Sec.~\ref{sec:Coulomb} for the Coulomb interaction), and the $(p_1-p_2)^2$ terms are the exchange images of the
$q^2$ terms generated by the antisymmetrization that includes in the same interaction vertex the regrouping where $q\to k_2-k_1-q$ (see Fig.~\ref{fig:gology}). The Gaussian part is fixed by the
$p$-independent vertex,
\begin{equation}
  U_{0,\alpha}(q)\equiv\Gamma_{\alpha\alpha}(0,0;q)=-\big[V(0)g_\alpha-\tfrac12V''(0)\big]q^2,
  \label{eq:U0}
\end{equation}
which enters as $\frac1{2L}\sum_qU_{0,\alpha}(q)J_\alpha(q)J_\alpha(-q)$. This normalization
can be checked in the geometrically trivial case: together with the boundary term of
Eq.~\eqref{eq:g4split} it reproduces the exact same-branch coupling $V(q)$ of the bosonized
density--density interaction (up to the backscattering exchange). The term linear in $p_1+p_2$
gives the cubic operator
\begin{equation}
  H^{(3,G)}_{\alpha\alpha}=-\frac\pi2\,\eta_\alpha V(0)\,(\partial_kg)_\alpha\int dx\,\partial_x\no{J_\alpha^2}\,\partial_xJ_\alpha.
  \label{eq:H3G}
\end{equation}
and the higher-order terms give operators that do not shift the plasmon frequency at quadratic order, with one exception. The $(p_1-p_2)^2$ terms are not purely quartic: Since
$\sum_p p^2\,O_\alpha(p,q)=J^{(2)}_\alpha(\eta_\alpha q)$ contains the linear piece
$\frac{q^2}{12}J_\alpha(\eta_\alpha q)$ (see Appendix~\ref{app:pointsplit}), they add $\frac16\big[V(0)g_\alpha-\frac12V''(0)\big]q^2=-\frac16U_{0,\alpha}(q)$
to the Gaussian vertex. This term cancels the contribution of the exchange with the states at the
same Fermi point to the cubic coefficient of the Hartree-Fock dispersion (see Sec.~\ref{sec:quadH}). The $(p_1+p_2)(p_1-p_2)^2$ terms give additional cubic
operators of the same scaling dimension, through the quadratic part of $J^{(3)}_\alpha$ and the
linear part of $J^{(2)}_\alpha$ [Eq.~\eqref{eq:Osplit}], which we do not write out.
\paragraph*{Interbranch channel and the role of $g_1$.} For spin-polarized fermions in one band,
the direct interbranch forward scattering ($g_2$, $q\to0$) and the exchange backscattering
($g_1$, transfer $\simeq Q_B$) connect identical initial and final states, and
$:\psi_R^\dagger\psi_L\psi_L^\dagger\psi_R: =-J_R J_L$. Their amplitudes subtract, and $g_1$
enters only through the antisymmetrized interbranch vertex,
\begin{equation}
  \begin{split}
  g_2^{\eff}&=\Gamma_{RL}(0,0;0)=g_2-g_1\\
  &=V(0)-X_n(k_{F,R},k_{F,L}),
  \end{split}
  \label{eq:g2eff}
\end{equation}
i.e.\ $g_2^{\eff}=V(0)-V(Q_B)|F_1|^2$ with $F_1=\braket{u_{n,k_{F,L}}}{u_{n,k_{F,R}}}$. The
dressing phases of the two exchange overlaps cancel, so $g_2^{\eff}$ is gauge invariant. No
separate $g_1$ may be added on top; that would count backscattering twice. 
Including the $q$ dependence of the direct term and the linear piece of $J^{(2)}_\alpha$
[Eq.~\eqref{eq:J2lin}], we find
\begin{align}
M_{RL}(q)&=\Gamma_{RL}(0,0;q)+\frac{q^2}{24}\big(\partial_{p_1}^2+\partial_{p_2}^2\big)\Gamma_{RL}(p_1,p_2;0)\big|_{0}\nonumber\\
&=g^{\rm eff}_2+U_{0,RL}(q)+O(q^3),
  \label{eq:MRL}
\end{align}
with $U_{0,RL}(q)=-[V(0)\bar g-\frac12V''(0)]q^2+O\big(V(Q_B)q^2\big)$, where the last term comes from
the momentum dependence of the backscattering (exchange) part of $\Gamma_{RL}$.  With the Wannier dressing, the factors $e^{\pm iq\bar x}$ of
the two branches cancel, and only phases of order $q^3$ remain. The spectrum depends on $M_{RL}$
only through $|M_{RL}|$ (see Sec.~\ref{sec:plasmon}), so these phases never enter. Finally, the terms
of $\Gamma_{RL}$ linear in $p_{1,2}$,
$\Gamma_{RL}\simeq g_2^{\eff}+\Gamma^{(1)}_Rp_1+\Gamma^{(1)}_Lp_2$, yield the (irrelevant) operator
\begin{equation}
  H_{RL}^{(3)}=\pi\int dx\,\big[\Gamma^{(1)}_R\no{J_R^2}J_L+\Gamma^{(1)}_L\no{J_L^2}J_R\big].
  \label{eq:H3RL}
\end{equation}
When $\mathcal P$ and $\mathcal T$ are broken, $\Gamma^{(1)}_R\neq\Gamma^{(1)}_L$ because the
backscattering overlaps depend asymmetrically on the momenta of the two Fermi points
(see Sec.~\ref{sec:ARS-cubic}).

\paragraph*{Magnitude of $g_1$ and umklapp scattering:} For a total-density interaction,
$g_1=[1-D_n^2(k_{F,L},k_{F,R})]V(Q_B)$ is a
finite-distance effect across the whole Fermi sea. A large total metric allows, but does not
force, a small overlap, since the Fubini--Study distance is bounded by
$\int_{k_{F,L}}^{k_{F,R}}\sqrt{g_n(k)}\,dk$. A smaller overlap removes part of the Pauli cancellation,
increases $g_2-g_1$ and reduces the Luttinger parameter $K$. Likewise, the umklapp amplitude of Eq.~\eqref{eq:Hu} is
$\propto|F_1F_2|$, and a reduced overlap pushes the Mott transition at half filling to stronger
coupling.

The
band geometry enters through the exchange parts. Figure~\ref{fig:gology} shows the corresponding
diagrams: antisymmetrization removes the same-branch coupling from the vertex,
$\Gamma_{RR}\to g_4-g_4=0$, and turns the interbranch coupling into $\Gamma_{RL}=g_2-g_1$; the
same-branch coupling reappears in the Hartree-Fock velocity, whose Fermi-surface boundary term is
again $g_2-g_1$, so that $g_{4,\alpha}=g_2-g_1+\delta g^{G}_{4,\alpha}$.

\begin{figure*}[t]
\centering
\begin{tikzpicture}[
  fR/.style={thick,postaction={decorate},decoration={markings,mark=at position 0.55 with {\arrow[scale=1.1]{stealth}}}},
  fL/.style={fR,dashed},
  wv/.style={decorate,decoration={snake,amplitude=1.4pt,segment length=5pt},thick,purple!70!black},
  lab/.style={font=\footnotesize},
  tag/.style={font=\small\bfseries}]
% ---------------- generic vertex pair ----------------
% #1: x shift, #2,#3: styles of incoming lines (top,bottom), #4,#5: styles of outgoing lines
%   ending at top-right and bottom-right, #6: 0=direct, 1=exchange
\newcommand{\gdiag}[6]{%
  \begin{scope}[xshift=#1]
  \coordinate (v1) at (0,0.55); \coordinate (v2) at (0,-0.55);
  \draw[#2] (-1.05,1.0) -- (v1); \draw[#3] (-1.05,-1.0) -- (v2);
  \ifnum#6=0
    \draw[#4] (v1) -- (1.05,1.0); \draw[#5] (v2) -- (1.05,-1.0);
  \else
    \draw[#4] (v2) -- (1.05,1.0); \draw[#5] (v1) -- (1.05,-1.0);
  \fi
  \draw[wv] (v1) -- (v2);
  \fill (v1) circle (1.4pt); \fill (v2) circle (1.4pt);
  \end{scope}}
% ======================= row 1: same branch =======================
\begin{scope}[yshift=0cm]
  \node[tag] at (-1.3,1.35) {(a)};
  \gdiag{0cm}{fR}{fR}{fR}{fR}{0}
  \node[lab,left] at (-1.05,1.0) {$R,k_1$}; \node[lab,left] at (-1.05,-1.0) {$R,k_2$};
  \node[lab,right] at (1.05,1.0) {$R,k_1{+}q$}; \node[lab,right] at (1.05,-1.0) {$R,k_2{-}q$};
  \node[lab,right] at (0.05,0) {$V(q)$};
  \node at (2.55,0) {\large$-$};
  \node[tag] at (4.0,1.35) {(b)};
  \gdiag{5.3cm}{fR}{fR}{fR}{fR}{1}
  \node[lab,left] at (4.25,1.0) {$R,k_1$}; \node[lab,left] at (4.25,-1.0) {$R,k_2$};
  \node[lab,right] at (6.35,1.0) {$R,k_1{+}q$}; \node[lab,right] at (6.35,-1.0) {$R,k_2{-}q$};
  \node[lab,left] at (5.25,0) {$V(k_2{-}k_1{-}q)$};
  \node[anchor=west,text width=6.0cm,font=\small] at (8.6,0)
   {$=\Gamma_{RR}$: direct and exchange are both forward ($g_4$-type) and cancel as
    $q,\,k_2-k_1\to0$ (Pauli exclusion), $\Gamma_{RR}\to g_4-g_4=0$. The $O(q^0)$
    same-branch coupling reappears in the Hartree-Fock velocity, panels (e)--(f).};
\end{scope}
% ======================= row 2: opposite branches =======================
\begin{scope}[yshift=-3.1cm]
  \node[tag] at (-1.3,1.35) {(c)};
  \gdiag{0cm}{fR}{fL}{fR}{fL}{0}
  \node[lab,left] at (-1.05,1.0) {$R,k_1$}; \node[lab,left] at (-1.05,-1.0) {$L,k_2$};
  \node[lab,right] at (1.05,1.0) {$R,k_1{+}q$}; \node[lab,right] at (1.05,-1.0) {$L,k_2{-}q$};
  \node[lab,right] at (0.05,0) {$g_2$};
  \node at (2.55,0) {\large$-$};
  \node[tag] at (4.0,1.35) {(d)};
  \gdiag{5.3cm}{fR}{fL}{fR}{fL}{1}
  \node[lab,left] at (4.25,1.0) {$R,k_1$}; \node[lab,left] at (4.25,-1.0) {$L,k_2$};
  \node[lab,right] at (6.35,1.0) {$R,k_1{+}q$}; \node[lab,right] at (6.35,-1.0) {$L,k_2{-}q$};
  \node[lab,left] at (5.25,0) {$g_1$};
  \node[anchor=west,text width=6.0cm,font=\small] at (8.6,0)
   {$=\Gamma_{RL}$: the exchange partner of forward scattering $g_2$ (transfer $q\simeq0$)
    is backscattering $g_1$ (transfer $\simeq Q_B$, weighted by $|F_1|^2$). Both connect the
    same states, so $\Gamma_{RL}(0,0;0)=g_2-g_1=g_2^{\eff}$.};
\end{scope}
% ======================= row 3: Fock self-energy =======================
\begin{scope}[yshift=-6.0cm]
  \node[tag] at (-1.75,0.95) {(e)};
  \draw[fR] (-1.6,0) -- (-0.7,0); \draw[fR] (-0.7,0) -- (0.7,0); \draw[fR] (0.7,0) -- (1.6,0);
  \draw[wv] (-0.7,0) arc (180:0:0.7);
  \fill (-0.7,0) circle (1.4pt); \fill (0.7,0) circle (1.4pt);
  \node[lab,below] at (-1.15,0) {$R,k$}; \node[lab,below] at (0,0) {$R,k'$}; \node[lab,below] at (1.15,0) {$R,k$};
  \node[lab,above] at (0,0.75) {$X(k,k')$};
  \node at (2.55,0) {\large$-$};
  \node[tag] at (3.85,0.95) {(f)};
  \draw[fR] (4.0,0) -- (4.9,0); \draw[fL] (4.9,0) -- (6.3,0); \draw[fR] (6.3,0) -- (7.2,0);
  \draw[wv] (4.9,0) arc (180:0:0.7);
  \fill (4.9,0) circle (1.4pt); \fill (6.3,0) circle (1.4pt);
  \node[lab,below] at (4.45,0) {$R,k$}; \node[lab,below] at (5.6,0) {$L,k'$}; \node[lab,below] at (6.75,0) {$R,k$};
  \node[lab,above] at (5.6,0.75) {$X(k,k')$};
  \node[anchor=west,text width=6.0cm,font=\small] at (8.6,0)
   {Fock self-energy, $k'$ in the Fermi sea. In $\partial_k\Sigma$ at $k=k_{F,R}$ the edges of the sea,
    $k'=k_{F,R}$ (e) minus $k'=k_{F,L}$ (f), give $[X(k_{F,R},k_{F,R})-X(k_{F,R},k_{F,L})]/2\pi=(g_2-g_1)/2\pi$:
    $g_{4,R}=g_2-g_1+\delta g^{G}_{4,R}$.};
\end{scope}
\end{tikzpicture}
\caption{$g$-ology vertices and their antisymmetrization for spinless fermions. Solid (dashed)
lines are right (left) movers; wavy lines are the band-projected interaction. (a)--(b) Same-branch
scattering: The direct and exchange processes are both forward, so the antisymmetrized vertex
$\Gamma_{RR}$ vanishes at zero transfer and only the $O(q^2)$ part $U_{0,R}$ of
Eq.~\eqref{eq:U0} (geometric and range terms) survives. (c)--(d) Opposite branches: the exchange partner of $g_2$ is $g_1$, and
$\Gamma_{RL}=g_2-g_1$ [Eq.~\eqref{eq:g2eff}]. (e)--(f) The same-branch coupling removed from the
vertex reappears in the Hartree-Fock velocity: The Fermi-surface boundary term of the Fock
self-energy equals $g_2-g_1$ [Eq.~\eqref{eq:g4split}], so that the effective intra-branch coupling is
$g_{4,\alpha}=g_2-g_1+\delta g^{G}_{4,\alpha}$. As a result $g_1$ cancels from $v_J$ and from
$\Delta\omega$ and enters only $v_N$.}
\label{fig:gology}
\end{figure*}

\section{Bosonized Hamiltonian and plasmon dispersion}\label{sec:plasmon}

\subsection{Symmetry analysis} 

Table~\ref{tab:symmetry} summarizes how the quantities at the two
Fermi points transform under parity ($x\to-x$, $k\to-k$) and time reversal ($t\to-t$, $k\to-k$,
$i\to-i$). Whenever either symmetry is preserved, $k_{F,L}=-k_{F,R}$ (up to a reciprocal lattice
vector), $v_R=v_L$ and $g_R=g_L$. Breaking both permits $k_{F,L}\neq-k_{F,R}$, $\Delta v\neq0$ and
$\Delta g\neq0$. The Berry connections do not appear: they are gauge dependent and do not enter the
spectrum, and the Wannier center $\bar x$ is common to both branches.
\begin{table}[t]
\caption{Fermi points, Hartree-Fock velocities and geometric quantities under $\mathcal P$ and
$\mathcal T$.}
\label{tab:symmetry}
\begin{ruledtabular}
\begin{tabular}{lccc}
Quantity & $\mathcal P$ & $\mathcal T$ & $\mathcal P,\mathcal T$ broken\\
\hline
$k_{F,\alpha}$ & $k_{F,L}=-k_{F,R}$ & $k_{F,L}=-k_{F,R}$ & $k_{F,L}\neq -k_{F,R}$\\
$v_\alpha$, $m_\alpha^{-1}$ & $R=L$ & $R=L$ & $R\neq L$\\
$g_\alpha$ & $g_R=g_L$ & $g_R=g_L$ & $\Delta g\neq0$\\
\end{tabular}
\end{ruledtabular}
\end{table}
\subsection{Quadratic Hamiltonian and plasmon dispersion}\label{sec:quadH}

Collecting the quadratic terms of $H_{\rm qp}$,
Eq.~\eqref{eq:Hkin}, Eqs.~\eqref{eq:Haa} and \eqref{eq:HRL} (recall that $J_L(q)$ carries the physical momentum $-q$), the quadratic part of the bosonized Hamiltonian, after introducing   $\mathbf J(q)=(J_R(q),J_L(-q))^T$, can be written as follows:
\begin{equation}
H^{(2)}=\frac1{2L}\sum_q\mathbf J^\dagger(q)M(q)\mathbf J(q),
  \label{eq:Hquad}
\end{equation}
where $M(q)$ is a matrix in chirality space (i.e.\ $R,L$) with the following matrix elements:
\begin{align}
  M_{\alpha\alpha}(q)&=2\pi\hbar v_\alpha+U_{0,\alpha}(q)+\frac{\pi\hbar\tilde\gamma_\alpha}{6}q^2,\nonumber\\
  M_{RL}(q)&=M_{LR}(q)=g^{\rm eff}_2+U_{0,RL}(q),
  \label{eq:M}
\end{align}
where
\begin{equation}
  \hbar\tilde\gamma_\alpha=\eta_\alpha\,\partial_k^2\Big[\partial_kE_n(k)
  +\frac{\eta_\alpha}{2\pi}\,\Gamma_n(k,k_{F,\alpha};0)\Big]_{k=k_{F,\alpha}}.
  \label{eq:gammatilde}
\end{equation}
For a non-singular interaction this yields
\begin{equation}
\hbar\tilde\gamma_{\alpha} = \hbar\gamma_\alpha+\frac{1}{2\pi}\partial_p^2\Gamma_n(k_{F,\alpha}+p,k_{F,\alpha};0)|_{p=0},\label{eq:gammatilde2}
\end{equation}
and  for a total-density interaction, we have $\hbar\tilde\gamma_\alpha=\hbar\gamma_\alpha+[V(0)g_\alpha-\frac12V''(0)]/\pi$.
The last term of Eq.~\eqref{eq:M} comes from the cubic dispersion in Eq.~\eqref{eq:Hkin}
(Appendix~\ref{app:pointsplit}), from which Eq.~\eqref{eq:gammatilde} removes the contribution of
the Fermi-surface boundary term of Eq.~\eqref{eq:dSigma} at the same Fermi point. This contribution is already
contained in the Gaussian part of the residual vertex (see below Eq.~\eqref{eq:H3G}). Thus, 
for a geometrically trivial band with a linear  dispersion, $\tilde\gamma_\alpha=0$ and
Eq.~\eqref{eq:M} reproduces the exact same-branch coupling, $M_{\alpha\alpha}=2\pi\hbar v^{(0)}_\alpha+V(q)$
(up to backscattering).
The diagonal contains the Hartree-Fock velocities, Eq.~\eqref{eq:g4b},
$2\pi\hbar v_\alpha = 2\pi\hbar v_\alpha^{(0)} + g_2^{\eff} + \delta g^{G}_{4,\alpha}$, so
$g_2^{\eff}$ appears on the diagonal through Eq.~\eqref{eq:g4split} as well as off the
diagonal.

 Using the Kac-Moody algebra, Eq.~\eqref{eq:KM}, we can obtain the 
eigenmode equation by computing the commutators
\begin{align}
[H^{(2)},J_R(q)]&=\frac q{2\pi}[M_{RR}J_R(q)+M_{RL}J_L(-q)], \nonumber\\
[H^{(2)},J_L(-q)]&=-\frac q{2\pi}[M_{LR}J_R(q)+M_{LL}J_L(-q)].
\end{align}
For normal modes, $\mathbf J(q,t)=e^{iH^{(2)}t/\hbar}\mathbf J(q)e^{-iH^{(2)}t/\hbar}\sim e^{i\omega t}\mathbf J(q)$, we have
\begin{equation}
[H^{(2)},\mathbf J(q)]=\hbar\omega\,\mathbf J(q),
\end{equation}
and therefore the normal modes satisfy
\begin{equation}
  \hbar\omega\,\mathbf J(q)=\frac q{2\pi}\tau_zM(q)\,\mathbf J(q),
  \label{eq:eom}
\end{equation}
with $\tau_z={\rm diag}(1,-1)$. Hence, 
\begin{equation}
  \begin{split}
  \omega^2&-\frac q{2\pi\hbar}\big[M_{RR}(q)-M_{LL}(q)\big]\omega\\
  &-\Big(\frac q{2\pi\hbar}\Big)^2\big[M_{RR}(q)M_{LL}(q)-|M_{RL}(q)|^2\big]=0 .
  \end{split}
  \label{eq:secular}
\end{equation}
The positive root is the energy of the plasmon with momentum $q$ and the negative root is
$-\omega(-q)$ because $\mathbf J(q)$ also contains the annihilation part of the mode with momentum
$-q$. We analyze the solutions to this equation further below, in Sec.~\ref{sec:NRPlasmon}. 

\subsection{Luttinger parameters}\label{sec:luttparam}

For  a non-singular interaction in the limit $q\to0$ , we can  define $\bar v=\frac12(v_R+v_L)$, i.e. the mean Hartree-Fock velocity, and
\begin{equation}
  \tilde v\equiv\bar v-\frac{g_2^{\eff}}{2\pi\hbar}=\bar v^{(0)}_F+\frac{\delta\bar g^{G}_4}{2\pi\hbar},
  \label{eq:vtilde}
\end{equation}
with $\bar v^{(0)}_F=\frac12(v^{(0)}_R+v^{(0)}_L)$ and
$\delta\bar g^{G}_4=\frac12(\delta g^{G}_{4,R}+\delta g^{G}_{4,L})$. In terms of $\phi$ and
$\theta$, Eq.~\eqref{eq:Hquad} at $q\to0$ is the TLL Hamiltonian, which is often found
in the form~\cite{Haldane,GNT,Giamarchi}, supplemented by a chiral term:
\begin{equation}
H=\frac\hbar{2\pi}\int dx\big[v_N(\partial_x\phi)^2+v_J(\partial_x\theta)^2+\Delta v\,\partial_x\phi\,\partial_x\theta\big].
\label{eq:HTLL}
\end{equation}
For our system,  $v_N=(\bar M+M_{RL})/2\pi\hbar$, $v_J=(\bar M-M_{RL})/2\pi\hbar$ and $\bar M=\frac12(M_{RR}+M_{LL})$,
while $\Delta v=(M_{RR}-M_{LL})/2\pi\hbar=v_R-v_L$ at $q\to0$ [cf.\ the quadratic part of
Eq.~\eqref{eq:Hkin}]. The last term in Eq.~\eqref{eq:HTLL}, which vanishes when either
$\mathcal P$ or $\mathcal T$ is preserved, does not affect $K$ and $v_s$, but shifts the
velocities of the right- and left-propagating plasmons by $\pm\frac12\Delta v$
(see Sec.~\ref{sec:NRPlasmon}).
Hence
\begin{align}
  v_J &=\tilde v, \label{eq:vJDrude}\\
  v_N &=\tilde v+\frac{g_2^{\eff}}{\pi\hbar},\\
  K&=\left(1+\frac{g_2^{\eff}}{\pi\hbar\tilde v}\right)^{-1/2},\\
  v_s&=\sqrt{v_Nv_J}=\tilde v\left( 1+\frac{g_2^{\eff}}{\pi\hbar\tilde v}\right)^{1/2}. 
  \label{eq:vJvN}
\end{align}
Or, equivalently,
$v_{J,N}=\bar v\mp g_2^{\eff}/2\pi\hbar$, i.e. the Hartree-Fock velocity $\bar v$ lies halfway
between the phase and density stiffnesses. The zero-mode Hamiltonian is~\cite{Haldane}
\begin{equation}
H_{\rm ZM}=\frac{\pi\hbar}{2L}[v_N(\delta N)^2+v_JJ^2 + \Delta v\,\delta N J] .
\end{equation}
The last term is the zero-mode counterpart of the chiral term in Eq.~\eqref{eq:HTLL}. By
Eq.~\eqref{eq:enrl}, $H_{\rm ZM}$ contains no term linear in $J$. Two important consequences follow from this
\begin{enumerate}
   \item The Drude weight, i.e.\ the weight of the $\delta(\omega)$ peak of the conductivity,
  ${\rm Re}\,\sigma(\omega)=\pi D\,\delta(\omega)$, is fixed at $T=0$ by the phase stiffness, $D=e^2v_J/\pi\hbar$~\cite{Kohn1964,Giamarchi}. It is independent of $g_1$ (and of $g_2$) and is renormalized only by the band structure and by the geometric exchange $\delta\bar g^{G}_4$. In a
  Galilean-invariant system $v_J=\bar v^{(0)}_F$; geometry breaks this through
  $g_{4,\alpha}\neq g_2^{\eff}$, i.e.\ $\delta g^{G}_{4,\alpha}\neq0$ (see also below). 
  \item $g_1$ enters only the density stiffness (inverse compressibility) $v_N$, through
  $g_2^{\eff}=g_2-g_1$, and thereby controls $v_s$ and $K$. Geometry changes $K$ in two
  ways: Through $\delta g^{G}_4$ and through the overlap factor in $g_1$.
\end{enumerate}
 Let us consider a different perspective on  the mechanism by which the Drude weight gets renormalized in a band with non-trivial Bloch geometry. 
If the interaction Hamiltonian $H_{\rm int}$ can be written as a functional of a density operator that commutes with itself at
different wave numbers, then $[H_{\rm int},\rho(q)]=0$. As a consequence, it drops out of the f-sum rule~\cite{Mahan2000}, which in a single-band low-energy theory
fixes the Drude weight:
\begin{equation}
  \begin{split}  D&\propto\lim_{q\to0}\frac{\langle[[H,\rho(q)],\rho(-q)]\rangle}{q^2}\\
  &=\lim_{q\to0}\frac{\langle[[H_{\rm kin},\rho(q)],\rho(-q)]\rangle}{q^2}.
  \end{split}
  \label{eq:fsum}
\end{equation}
Within the framework of bosonization this implies that $g_{4,\alpha}=g_2^{\eff}$, i.e.\
$\delta g^{G}_{4,\alpha}=0$~\cite{Giamarchi}. Hence, $v_J=\bar v^{(0)}_F$, $\bar v^{(0)}_F$ being
obtained by linearizing $H_{\rm kin}$ (the reference band) around the Fermi points. The above result certainly holds for the full
multi-band \emph{physical} density, $\rho_{\rm phys}$,  for which completeness, $\sum_m\ket{u_{m,k}}\bra{u_{m,k}}=1$, makes the function $W(k;q,q^{\prime})$ in Appendix~\ref{app:algebra} vanish identically. It also holds for the
projected density of a band with trivial geometry, for which $\cF_q(k)=1$. However, in general,  projecting the
interaction onto band $n$ replaces the identity by the rank-one projector
$\ket{u_{n,k}}\bra{u_{n,k}}$. The projected densities obey a non-commutative algebra (Eq.~\eqref{eq:A1} in Appendix~\ref{app:algebra})
 and therefore do not commute with
$H^{(n)}_{\rm int}$.  There is no contradiction with the full (unprojected) theory for which
$[\rho_{\rm phys},H_{\rm int}]=0$ and the total f-sum weight is fixed by $H_{\rm kin}$ alone. The
total weight is shared between the intraband Drude peak and interband transitions, and when the
Bloch states change with $k$ the interaction transfers weight between them. The low-energy Drude
weight $D\propto v_J=\tilde v$ of Eq.~\eqref{eq:vJDrude} is renormalized even though the total weight is not.

%=====================================================================
\subsection{Long-range Coulomb interaction}\label{sec:Coulomb}

 For a wire of transverse width $d$,
the Fourier transform of the Coulomb interaction is~\cite{Schulz1993,Giamarchi}
\begin{equation}
V(q)= 2e^2K_0(|q|d)\simeq 2e^2 \ln\left(2e^{-\gamma_E}/|q|d\right),
\label{eq:VCoul}
\end{equation}
$\gamma_E = 0.57721\ldots$ being Euler's constant. The last expression on the right hand-side holds  for $|q|d\ll1$. The logarithm is cut off by $d$, or, in a tight-binding model with point-like Wannier orbitals (see Sec.~\ref{sec:TB}) and
$d\ll a$, by the lattice spacing $a$, since for spinless fermions there is no on-site interaction.
In the latter case the logarithmic singularity sits in the total-density channel,
$V_{\sigma\sigma'}(q)\simeq2e^2\ln(1/|q|a)+c_{\sigma\sigma'}$, and the sublattice-dependent constants
$c_{\sigma\sigma'}$ can be treated as the regular interactions of Sec.~\ref{sec:TB}.

Since $V(0)$ and $V''(0)$ diverge, the procedure of sections~\ref{sec:model}--\ref{sec:interaction}
cannot be applied as described. The boundary term of the Fock self-energy in Eq.~\eqref{eq:g4split}
contains $X_n(k_{F,\alpha},k_{F,\alpha})=V(0)$. Thus, near the Fermi point $\partial_k\Sigma^{\HF}_n$
diverges as $(e^2/\pi)\ln(1/|p|d)$, so that $E_n(k_{F,\alpha}+\eta_\alpha p)-\mu$ contains a term
$(e^2/\pi)\,p\ln(1/|p|d)$, cannot be linearized, and the velocity $v_\alpha$ of
Eq.~\eqref{eq:valphaparam} does not exist. This is the
logarithmic singularity of the Hartree-Fock Fermi velocity. The expansion of the vertex in
Eq.~\eqref{eq:Gammaaa} is likewise undefined. The divergent $V(0)$ of the velocity would cancel
against the $-V(0)$ of $U_{0,\alpha}(q)$, but only formally. To avoid manipulating divergent
quantities, we regularize the interaction by a metallic gate at a distance $D\gg d$ from the wire,
\begin{equation}
V_D(q)=2e^2\big[K_0(|q|d)-K_0(2|q|D)\big],
\label{eq:VDCoul}
\end{equation}
where the second term is the interaction with the image charges. For $|q|D\ll1$,
$V_D(q)\simeq V_D(0)=2e^2\ln(2D/d)$, whereas for $|q|D\gg1$, $V_D(q)\to V(q)$ of
Eq.~\eqref{eq:VCoul}. At finite $D$ the interaction is regular at $q=0$~\footnote{For a single
planar gate the image charges leave a dipolar tail, $V_D(x)\propto e^2D^2/|x|^3$, so that
$V_D(q)-V_D(0)\propto q^2D^2\ln(1/|q|D)$ and $V''_D(0)$ remains logarithmically divergent. This does
not affect what follows, since $V_D(q)$ is never expanded in $q$ and the range terms cancel from
$\Delta\omega$. A double or coaxial gate screens the interaction exponentially, with the same
$V_D(0)$ up to an $O(1)$ constant in the logarithm.}, and
Secs.~\ref{sec:model}--\ref{sec:interaction} apply to it. Therefore, we derive the parameters of the
low-energy theory at finite $D$ and take the limit $D\to\infty$ at the end. Since this limit is
taken at fixed $q$, i.e.\ it leaves the regime $|q|D\ll1$, the interaction must not be expanded in
powers of $q$: Only the form factors are expanded, which requires $q\sqrt{g_\alpha}\ll1$.

At finite $D$, the boundary term of the Fock self-energy contains $X_n(k_{F,\alpha},k_{F,\alpha})=V_D(0)$
and $X_n(k_{F,R},k_{F,L})=V_D(Q_B)|F_1|^2=g_1$. Thus, the Hartree-Fock velocities of
Eqs.~\eqref{eq:valphaparam} and~\eqref{eq:g4split},
\begin{equation}
  2\pi\hbar v_\alpha=2\pi\hbar v^{(0)}_\alpha+V_D(0)-g_1+\delta g^{G}_{4,\alpha},
  \label{eq:vsCoul}
\end{equation}
are finite, but grow as $\ln(D/d)$: The logarithmic singularity of the Hartree-Fock velocity is
cut off at $|p|\sim1/D$. On the other hand, $g_1\to V(Q_B)|F_1|^2$ and $\delta g^{G}_{4,\alpha}$ have
finite limits as $D\to\infty$. The integral in Eq.~\eqref{eq:dg4b} is finite, because the quantum
distance $D^2_n(k,k')\propto(k-k')^2$ removes the logarithmic singularity of the interaction
kernel. For this interaction $M_2=e^2/d^3$, so the gradient expansion of Eq.~\eqref{eq:vgeo}
requires $d\gg\sqrt g$, otherwise $\delta g^{G}_4$ must be evaluated from Eq.~\eqref{eq:dg4b}.

At $p_1=p_2=0$ the intra-branch vertex can be evaluated without expanding $V_D(q)$. Using the
dressed form factors, Eq.~\eqref{eq:Ftilde}, the direct term gives $V_D(q)F_\alpha(q)$ and the
exchange term, whose transfer vanishes, gives $-V_D(0)$, so that
$U_{0,\alpha}(q)=V_D(q)F_\alpha(q)-V_D(0)$ and, likewise, $M_{RL}(q)=V_D(q)F_{RL}(q)-g_1(q)$, where
\begin{equation}
  \begin{split}
F_\alpha(q)&=F(k_{F,\alpha}-\tfrac q2,q)=1-g_\alpha q^2+O(q^4),\\
  F_{RL}(q)&=\tilde\cF_q(k_{F,R}-\tfrac q2)\,\tilde\cF_{-q}(k_{F,L}+\tfrac q2),
  \end{split}
  \label{eq:FCoul}
\end{equation}
with $|F_{RL}(q)|=[F_R(q)F_L(q)]^{1/2}=1-\bar gq^2+O(q^4)$ and a phase of order $q^3$, and $g_1(q)$
is the exchange (backscattering) part of the interbranch vertex, with $g_1(0)=g_1$. The factors
$e^{\pm iq\bar x}$ cancel, and the $(\partial_kg)_\alpha$ terms of Eq.~\eqref{eq:rhochiral} yield
cubic boson operators, which we do not discuss here. Inserting these results and
Eq.~\eqref{eq:vsCoul} in Eq.~\eqref{eq:M}, the quadratic part of the Hamiltonian becomes
\begin{align}
  M_{\alpha\alpha}(q) &= 2\pi\hbar v_\alpha^{(0)} + \delta g^{G}_{4,\alpha}
  + V_D(q)F_\alpha(q) - g_1 + \frac{\pi\hbar\tilde\gamma_\alpha}{6}q^2,
  \nonumber\\
  M_{RL}(q) &= V_D(q)F_{RL}(q) - g_1(q).
  \label{eq:MCoul}
\end{align}
At finite $D$, $V_D(0)$ cancels identically between the Hartree-Fock velocity and $U_{0,\alpha}$.
Moreover, $\tilde\gamma_\alpha$ of Eq.~\eqref{eq:gammatilde} is defined with the same-point boundary term removed from $\partial_kE_n$ before differentiating. Thus, it contains neither $V_D(0)$ nor $V_D''(0)$, and it remains finite as $D\to\infty$. This removal does not rely on the expansion of $V$ used in Appendix~\ref{app:pointsplit}. The same-point boundary term of Eq.~\eqref{eq:dSigma} is the $k$-derivative of the Fock self-energy that normal ordering the intra-branch interaction generates from the Fermi sea of branch $\alpha$. Therefore, it recombines with the exchange part of $\Gamma_{\alpha\alpha}$ into $\frac1{2L}\sum_qV_D(q)F_\alpha(q)J_\alpha(q)J_\alpha(-q)$, which is exactly quadratic in the currents for any $V_D(q)$, up to the $(\partial_kg)_\alpha$ terms, which yield cubic operators. All the terms of
Eq.~\eqref{eq:MCoul} therefore have finite limits, and the limit $D\to\infty$ amounts to replacing
$V_D(q)\to V(q)$ of Eq.~\eqref{eq:VCoul}. The individual Hartree-Fock slopes at $k_{F,R}$ and
$k_{F,L}$ diverge in the same way, so their difference is finite and equals
$\Delta v=\Delta v^{(0)}+(\delta g^{G}_{4,R}-\delta g^{G}_{4,L})/2\pi\hbar$, as in Eq.~\eqref{eq:dw}.
Likewise, $\Sigma^{\HF}_n(k)$ itself is finite because the logarithm is integrable. The self-consistent
condition~\eqref{eq:enrl} can therefore be imposed with the full $E_n$ in the limit $D\to\infty$.

Finally, the above results allow us to obtain the Luttinger parameters $v_J, v_N, K$, and $v_s$.  Using $|M_{RL}|\simeq V(q)|F_{RL}(q)|-g_1$, the phase stiffness can be written as
\begin{align}
v_J(q)&=\tilde v+\frac{V(q)}{4\pi \hbar}\left[\sqrt{F_R(q)}-\sqrt{F_L(q)}\right]^2\nonumber \\
&=\tilde{v}
+O\big(e^2(\Delta g)^2q^4\ln|q|\big),
\end{align}
with $\tilde v$ of Eq.~\eqref{eq:vtilde}.
The phase stiffness is therefore not affected by the
long-range part of the interaction. However, the density stiffness is and takes the form:
\begin{equation}
v_N(q)\simeq\tilde v+\frac{1}{\pi \hbar}\left[V(q)(1-\bar gq^2)-g_1\right].
\end{equation}
Hence, the Luttinger parameter is
\begin{equation}
K(q)\simeq\Big[1+\frac{2e^2}{\pi\hbar\tilde v}\Big((1-\bar gq^2)\ln\frac{2e^{-\gamma_E}}{|q|d}-\frac{g_1}{2e^2}\Big)\Big]^{-1/2}
  \label{eq:KCoul}
\end{equation}
and vanishes logarithmically as $q\to0$ as it is also the case for geometrically trivial bands~\cite{Schulz1993,Giamarchi}. However, in the presence of the gate, the replacement $V(q)\to V_D(0)=2e^2\ln(2D/d)$ for $|q|D\ll1$ implies that
the Luttinger parameters of Sec.~\ref{sec:luttparam} hold with $g^{\rm eff}_2=V_D(0)-g_1$.  Thus, the plasmon is acoustic and
$K$ remains finite, $K\simeq[1+2e^2\ln(2D/d)/\pi\hbar\tilde v]^{-1/2}$~\footnote{In a finite wire
without a gate, $V(0)\to V(2\pi/L)\simeq2e^2\ln(L/d)$ plays the role of $V_D(0)$: it is the charging
energy of the wire, which describes the vanishing compressibility, i.e.\ the $q\to0$ limit of
$v_N(q)$.}.

\subsection{Nonreciprocal plasmon dispersion} \label{sec:NRPlasmon}

At the Gaussian level, i.e. neglecting self-energy corrections from irrelevant operators of scaling dimension $3$ or higher, and taking into account the quasiparticle (i.e. Hartree-Fock) velocity asymmetry  as well as the  $O(q^2)$ vertices yields
\begin{equation}
  \frac{M_{RR}(q)-M_{LL}(q)}{2\pi\hbar}=\Delta v+\Big(\frac{\Delta\tilde\gamma}{12}-V_{\rm QM}\,\mathcal G\Big)q^2,
  \label{eq:MRRMLL}
\end{equation}
where $\Delta v=v_R-v_L$ is the asymmetry of the Hartree-Fock velocities at the self-consistent
Fermi points, $\Delta\tilde\gamma$ is the asymmetry of the cubic dispersion [Eq.~\eqref{eq:dw} below and Appendix~\ref{app:pointsplit}], $\mathcal G=\Delta g/2\pi\hbar$ is the QMD, and $V_{\rm QM}=V(0)$ for a
total-density interaction (the corresponding result for a tight-binding model is derived in Sec.~\ref{sec:TB}). The
identity $\frac14(M_{RR}-M_{LL})^2+M_{RR}M_{LL}=\bar M^2$ yields the plasmon dispersion in closed form,
\begin{equation}
  \omega(q)=\frac12\Big[\Delta v+\Big(\frac{\Delta\tilde\gamma}{12}-V_{\rm QM}\mathcal G\Big)q^2\Big]q+v_s(q)|q|,
  \label{eq:omega}
\end{equation}
\begin{equation}
  v_s(q)=\frac{\sqrt{\bar M(q)^2-M_{RL}(q)^2}}{2\pi\hbar},
\end{equation}
with $\bar M/2\pi\hbar=\bar v+\bar U_0(q)/2\pi\hbar+\bar{\tilde\gamma} q^2/12$, $\bar U_0=\frac12(U_{0,R}+U_{0,L})$ and $\bar{\tilde\gamma}=\frac12(\tilde\gamma_R+\tilde\gamma_L)$.
$v_s(q)$ is even in $q$ and reduces to $\sqrt{v_Nv_J}$ at $q\to0$. Thus
$\omega(\pm|q|)\to v_\pm|q|$ with $v_\pm=v_s\pm\frac12\Delta v$. Since the square root is even in
$q$, and the  boundary term containing $g_1$ cancels from $v_R-v_L$, the nonreciprocal splitting is independent
of $g_1$:
\begin{align}
\Delta\omega(q)&=\omega(q)-\omega(-q)=\Delta v\,q+\Big(\frac{\Delta\tilde\gamma}{12}-V_{\rm QM}\,\mathcal G\Big)q^3,\nonumber\\
  \Delta v&=\Delta v^{(0)}+\frac{\delta g^{G}_{4,R}-\delta g^{G}_{4,L}}{2\pi\hbar},\nonumber\\
  \Delta\tilde\gamma&=\tilde\gamma_{R}-\tilde\gamma_{L}=\frac{1}{\hbar}\big[\partial_k^3E_n(k_{F,R})+\partial_k^3E_n(k_{F,L})\big]\nonumber\\
  &\quad+\frac{V(0)\Delta g}{\pi\hbar},\label{eq:dw}
\end{align}
where $\Delta v^{(0)}=v^{(0)}_R-v^{(0)}_L$ is the velocity asymmetry of the reference band at the
self-consistent Fermi points, and the last term of $\Delta\tilde\gamma$, which holds for a
total-density interaction 
[cf.\ Eq.~\eqref{eq:gammatilde2}], removes the exchange with the states at
the same Fermi point. The $V''(0)$ range terms cancel. The $O(q)$ term is fixed entirely by
the Hartree-Fock dispersion $E_n(k)$ of the doped band, evaluated where it crosses $\mu$; the
$O(q^3)$ term contains the QMD term and the asymmetry $\Delta\tilde\gamma$ of the cubic dispersion, which is
not geometric in form. Their relative weight depends on the range of the interaction (see below and
Sec.~\ref{sec:ARS-disp}).

Going beyond the Gaussian approximation, by power counting, the  cubic operators of scaling dimension $3$---the band-curvature terms $\no{J_\alpha^3}$
of Eq.~\eqref{eq:Hkin} and the backscattering vertex $H_{RL}^{(3)}$ of Eq.~\eqref{eq:H3RL}---also
contribute to $\Delta\omega(q)$. Since $J_\alpha$ has scaling
dimension $1$ (inverse length), writing $H^{(3)}\sim \hbar v_s\lambda_3\int dx\,J^3$ defines a
coupling $\lambda_3$ with dimension of length (e.g.\ $\lambda_{3,\alpha}\sim\hbar/m_\alpha v_s$
from curvature or $\Gamma_\alpha^{(1)}/\hbar v_s$ from backscattering). At second order (one loop)
in $H^{(3)}$, dimensional analysis suggests that the real part of the self-energy correction has the form
$\delta\omega(q)\sim v_s\lambda_3^2\Lambda^2_c q + v_s\lambda_3^2 q^3$, where $\Lambda_c$ is the UV
cutoff, up to a dimensionless function of  the Luttinger parameter $K$. Whenever $\mathcal P$ and $\mathcal T$ are both broken, the first term
renormalizes the linear velocity asymmetry $\Delta v$, but only at second order in the interaction.
Indeed, $\Delta v$ is a ground-state property, the coefficient of $\delta N J$ in $H_{\rm ZM}$, i.e.\
$\Delta v=(2L/\pi\hbar)\,\partial^2E_0/\partial N\partial J$, and to first order in the interaction
$E_0$ is the Hartree-Fock energy (for free fermions $\Delta v=\Delta v^{(0)}$ exactly, so the
cutoff-dependent term must vanish as the interaction goes to zero). The second term, since
$\lambda_{3,R}\neq\lambda_{3,L}$, shifts $\Delta\omega(q)$ at $O(q^3)$ by an amount of order
$\hbar^2|m_R^{-2}-m_L^{-2}|\,q^3/v_s$ for the curvature terms. For a total-density interaction in the
stiff-plasmon regime, $V(0)\gg\pi\hbar\tilde v$ (cf. Eq.~\eqref{eq:vtilde}), where $v_s^2\simeq\tilde vV(0)/\pi\hbar$ (cf. Eq.~\eqref{eq:vJvN}), its ratio to the QMD term is
\begin{equation}
\frac{\hbar^2|m_R^{-2}-m_L^{-2}|}{v_s\,V(0)|\mathcal G|}\simeq
\frac{2\hbar^2|m_R^{-2}-m_L^{-2}|\,\tilde v}{v_s^3\,|\Delta g|},
\label{eq:oneloop}
\end{equation}
i.e.\ it is suppressed by $(\tilde v/v_s)^3$, up to the band factor
$\hbar^2|m_R^{-2}-m_L^{-2}|/(\tilde v^2|\Delta g|)$. Here $m_\alpha$ are the Hartree-Fock masses defined in Eq.~\eqref{eq:bandparam}.
However, for short-range interactions the curvature scale that controls the dynamics is the mass
$m_*$ of the fermionic quasiparticles that diagonalize the Tomonaga-Luttinger
Hamiltonian~\cite{Rozhkov2005}. The latter is fixed by the dependence of $v_s$ and $K$ on the
chemical potential~\cite{Pereira2006,imambekov2009} and decreases as $m_*\propto\sqrt K$ at strong
coupling (see also Ref.~\cite{Pustilnik2015}). With $K\simeq\tilde v/v_s$ this weakens the
suppression to $(\tilde v/v_s)^2$, so that Eq.~\eqref{eq:oneloop} is only an estimate. Hence the
Gaussian $O(q^3)$ coefficient of Eq.~\eqref{eq:dw} is complete only when the plasmon is much faster
than the carriers, $v_s\gg\tilde v$, as for the Coulomb interaction discussed below. For weak
short-range interactions, $v_s\simeq v_\alpha$ ($K\simeq1$), the one-loop corrections are of the same
order as the Gaussian $O(q^3)$ terms (see Sec.~\ref{sec:ARS-disp}), and the QMD term cannot be
separated from them within the present approach. In addition, for $v_s\simeq v_\alpha$ the plasmon
acquires a chirality-dependent linewidth set by the curvature scale
$v_s\lambda_3q^2\sim\hbar q^2/|m_\alpha|$~\cite{Pustilnik2006}. A large $v_s$ alone does not remove
it: For short-range interactions the spectral weight at small $|q|$ is spread over a band of width
$\propto q^2$ even at strong coupling~\cite{Pustilnik2015}. By contrast, in the stiff-plasmon regime
with a concave dispersion, as for the Coulomb interaction, the spectral weight is carried by the
lower edge of the excitation spectrum and the effective linewidth is suppressed (cf.\
Refs.~\cite{Pustilnik2015,Lleopart2025}). A detailed calculation of these one-loop dispersion and
damping corrections will be reported elsewhere~\cite{unpub}.

Finally, for the Coulomb interaction discussed in the previous section, for $V(q)\gg\pi\hbar\tilde v$, we have
$v_s(q)\simeq[\tilde vV(q)/\pi\hbar]^{1/2}\propto[\ln(1/|q|d)]^{1/2}$, which is the familiar 1D plasmon~\cite{Schulz1993,Giamarchi}. Since
$F_R(q)-F_L(q)=-\Delta g\,q^2+O(q^4)$, Eq.~\eqref{eq:MCoul} yields the nonreciprocal splitting
\begin{equation}
  \Delta\omega(q)=\Delta v\,q-\frac{e^2}{\pi\hbar}\,\Delta g\,q^3\ln\frac{2e^{-\gamma_E}}{|q|d} + \frac{\Delta \tilde\gamma}{12} q^3,
  \label{eq:dwCoul}
\end{equation}
i.e.\ Eq.~\eqref{eq:dw} with $V_{\rm QM}\to V(q)$ and $\Delta\tilde\gamma$ evaluated from
Eq.~\eqref{eq:gammatilde} in the limit $D\to\infty$. 
Owing to the
logarithm, the QMD term is enhanced relative to the other $O(q^3)$ terms, but only moderately: the
exchange contributions to $\Delta\tilde\gamma$, and to $\Delta v$ through $\delta g^{G}_{4,\alpha}$,
involve the interaction at transfers of order $k_F$, and therefore grow at most as
$V(k_F)\simeq2e^2\ln(1/k_Fd)$ for $k_Fd\ll1$. Relative to them, the QMD term is enhanced by
$\ln(1/|q|d)/\ln(1/k_Fd)=1+\ln(k_F/|q|)/\ln(1/k_Fd)$,
which is large only for $|q|\ll k^2_F d$, where the
$O(q)$ term dominates. Nevertheless, the prefactors may favor the QMD term: for the example below,
$\Delta\tilde\gamma/12$ is more than an order of magnitude smaller than $V_D(0)|\mathcal G|$.
In the presence of the gate, the logarithm in
Eq.~\eqref{eq:dwCoul} saturates at $\ln(2D/d)$ for $|q|D\ll1$, i.e.\ $V_{\rm QM}=V_D(0)$. Since
$V_D(0)$ cancels from $\Delta v$ and $\Delta\tilde\gamma$, which depend only weakly on $D$ for
$k_FD\gg1$, the dependence on the distance to the gate isolates the QMD term,
\begin{equation}
\frac{\partial}{\partial\ln D}\Big(\frac{\Delta\tilde\gamma}{12}-V_D(0)\,\mathcal G\Big)\simeq-\frac{e^2\Delta g}{\pi\hbar},
\label{eq:dlnD}
\end{equation}
up to one-loop corrections, which depend on $D$ through $v_s$ and are suppressed according to Eq.~\eqref{eq:oneloop}. For model A of Sec.~\ref{sec:ARS} with the total-density interaction $V_D(q)$
($2e^2=0.5\,ua$, i.e.\ $e^2/\epsilon a=0.25\,u$ with $\epsilon$ the dielectric constant of the
environment, and $d=0.2\,a$, so that $V_D(0)$ ranges from $1.5$ to $4.6\,ua$ for $D=2a$--$1000a$,
comparable to the couplings of Table~\ref{tab:ARSsc}), the self-consistent Hartree-Fock solution confirms this: for $k_FD\gtrsim4$, doubling $D$ changes $\Delta v$ and $\Delta\tilde\gamma$ by less than $0.5\%$, and
Eq.~\eqref{eq:dlnD} holds to better than $1\%$. Note, however, that for $|q|D\lesssim1$ the plasmon
is acoustic and its dispersion nearly linear, so that, as for short-range interactions, its curvature linewidth is not suppressed.
Requiring $|V_D(0)\mathcal G|\,|q|^3\gtrsim\hbar q^2/m_*$ for $|q|D\lesssim1$, with $V_D(0)\simeq\pi\hbar\tilde v/K^2$, $m_*\propto\sqrt K$ and $m\tilde v\simeq\hbar k_F$, gives $K^{3/2}\lesssim k_F|\Delta g|/D$. Since $k_FD\gg1$, the isolation of the QMD term through Eq.~\eqref{eq:dlnD} therefore requires the strongly interacting regime $K\ll1$.
For the parameters above, $K$ decreases from $0.75$ at $D=2a$ to $0.48$ at $D=1000a$, and the $O(q^3)$ splitting remains below the curvature linewidth throughout $|q|D\lesssim1$.
The geometry therefore enters through $\tilde v$ and $\Delta v$ (via $\delta g^{G}_{4,\alpha}$), through $g_1=V(Q_B)|F_1|^2$, through the
form factors (the corrections $\propto\bar gq^2\ln(1/|q|d)$ in $K$), and through the logarithmically enhanced QMD term. Finally,
$g_1/V(q)\simeq|F_1|^2K_0(Q_Bd)/\ln(2e^{-\gamma_E}/|q|d)$ vanishes only logarithmically in the
plasmon regime.

%=====================================================================
\section{Tight-binding models}\label{sec:TB}
%=====================================================================

The formalism of Secs.~\ref{sec:model}--\ref{sec:interaction} applies to tight-binding models
once the Bloch envelopes are represented by the orbital amplitudes of the Bloch spinors. This
section describes the necessary modifications of the formalism introduced in previous sections that apply to tight-binding models.

\subsection{Bloch spinors in the atomic gauge}

Consider a crystal with orbitals (sublattices) $\sigma\in\{A,B,\dots\}$ at intracell positions
$\tau_\sigma$, so that the orbital coordinate is $x_{j,\sigma}=R_j+\tau_\sigma$, and expand
$\ket{\Psi_{n,k}}$ in Wannier orbitals $\ket{j,\sigma}$. We work in the atomic gauge, in which the
Bloch phase of each orbital carries its physical position,
\begin{equation}
\ket{\Psi_{n,k}}=\frac1{\sqrt N}\sum_{j,\sigma}e^{ikx_{j,\sigma}}u_{n,\sigma}(k)\ket{j,\sigma},
  \label{eq:atomic}
\end{equation}
with $\sum_\sigma|u_{n,\sigma}(k)|^2=1$. Eq.~\eqref{eq:atomic} is the tight-binding version of
Eq.~\eqref{eq:Bloch}. Treating the Wannier orbitals as point-like at their physical positions, the
envelope becomes the spinor $u_{n,\sigma}(k)$, the cell inner product becomes
$\braket{u_{n,k}}{u_{m,k'}}=\sum_\sigma u^*_{n,\sigma}(k)u_{m,\sigma}(k') = u^{\dag}_{n}(k) u_m(k^{\prime})$, and the intracell
position operator becomes $\hat x=\sum_\sigma\tau_\sigma\ket\sigma\bra\sigma$. The neglect of the
orbital shape is justified for $q$ small compared with the inverse orbital size. Under
$k\to k+2\pi/a$ the spinor transforms as $u_{n,\sigma}(k+2\pi/a)=e^{-i(2\pi/a)\tau_\sigma}u_{n,\sigma}(k)$,
i.e.\ $\ket{u_{n,k-G}}=e^{iG\hat x}\ket{u_{n,k}}$ with $e^{iG\hat x}={\rm diag}(e^{iG\tau_\sigma})$, 
which is the boundary condition~\eqref{eq:bc}. The derivation of Eqs.~\eqref{eq:me} and
\eqref{eq:rhophys} therefore carries over without modifications. Had the positions been omitted from the
Bloch phases, the spinors would be periodic in $k$, but the change $u_{n,\sigma}\to e^{ik\tau_\sigma}u_{n,\sigma}$
is a $k$-dependent unitary transformation in orbital space, not a $U(1)$ gauge transformation of
the type~\eqref{eq:gauge}. Thus, the density form factors would then carry explicit phases
$e^{iq\tau_\sigma}$, and the connection and metric computed from the periodic spinors would not be
those of the physical charge distribution. In the atomic gauge the geometric quantities of
Sec.~\ref{sec:conventions} describe the physical charge distribution:
$A_n=i\,u^\dagger_n\partial_ku_n$, $g_n=\partial_ku^\dagger_n(1-u_nu_n^\dagger)\partial_ku_n$, the Zak
phase and Wannier center $\bar x$, and the backscattering overlaps
\begin{equation}
  \begin{split}
  F_1&=\sum_\sigma u^*_{n,\sigma}(k_{F,L})u_{n,\sigma}(k_{F,R}),\\
  F_2&=\sum_\sigma e^{iG\tau_\sigma}u^*_{n,\sigma}(k_{F,L})u_{n,\sigma}(k_{F,R}).
  \end{split}
  \label{eq:F12TB}
\end{equation}
The backscattering transition density of Eq.~\eqref{eq:ntr} lives on the orbitals,
$\tilde n_B\to a\,\tilde u^*_{n,\sigma}(k_{F,L})\tilde u_{n,\sigma}(k_{F,R})$ at $x=x_{j,\sigma}$, so that
\begin{equation}
  \begin{split}
  m_B(x_{j,\sigma})= a {}&e^{iQ_Bx_{j,\sigma}}\,\tilde u^*_{n,\sigma}(k_{F,L})\tilde u_{n,\sigma}(k_{F,R})\\
&\times\psi^\dagger_L(x_{j,\sigma})\psi_R(x_{j,\sigma})+{\rm H.c.}
  \end{split}
\end{equation}
The forward component~\eqref{eq:rhochiral}, the zero-current condition~\eqref{eq:enrl} and the bosonized quasiparticle Hamiltonian~\eqref{eq:Hkin} carry over unchanged, using the geometric
quantities computed from the spinors.

\subsection{Sublattice-resolved interaction}

The Fourier component of the density on orbital $\sigma$ is
\begin{equation}
\rho_\sigma(q)=\sum_je^{iqx_{j,\sigma}}c^\dagger_{j,\sigma}c_{j,\sigma}.
\end{equation}
Expanding $c_{j,\sigma}=N^{-1/2}\sum_{n,k}e^{ikx_{j,\sigma}}u_{n,\sigma}(k)c_{n,k}$,
we have
\begin{equation}
\rho_\sigma(q)=\sum_{n,m}\sum_ku^*_{n,\sigma}(k+q)u_{m,\sigma}(k)\,c^\dagger_{n,k+q}c_{m,k},
\end{equation}
whose sum over $\sigma$ reproduces the expression in Eq.~\eqref{eq:rhophys} with 
$\langle u_{n,{k+q}}| u_{n,k}\rangle = u^{\dag}_n(k+q) u_n(k)$. A general density--density interaction
between orbitals (with the on-site terms $i=j$, $\sigma=\sigma'$ excluded for spinless fermions), 
\begin{equation}
H_{\rm int}=\frac12\sum_{i,j}\sum_{\sigma\sigma'}V_{\sigma\sigma'}(x_{i,\sigma}-x_{j,\sigma'})n_{i,\sigma}n_{j,\sigma'}
\end{equation}
takes the form
\begin{equation}
  H_{\rm int}=\frac1{2L}\sum_q\sum_{\sigma\sigma'}V_{\sigma\sigma'}(q)\: N\left[\rho_\sigma(q)\rho_{\sigma'}(-q)\right],
  \label{eq:Hinttb}
\end{equation}
where
\begin{equation}
  V_{\sigma\sigma'}(q)=a\sum_dV_{\sigma\sigma'}(d)\,e^{-iqd}.
  \label{eq:Vss}
\end{equation}
The sum runs over the displacements $d=x_{i,\sigma}-x_{j,\sigma'}$ and $V_{\sigma'\sigma}(q)=\left[ V_{\sigma\sigma'}(q)\right]^*$. The atomic-gauge phases
of the spinors and of $V_{\sigma\sigma'}(q)$ combine so that all integrands are periodic over the 1BZ. The total-density interaction of Sec.~\ref{sec:Bloch-int} is the special case
$V_{\sigma\sigma'}(q)=V(q)$ for all $\sigma,\sigma'$. A lattice interaction is generically not of
this form because for spinless fermions there is no on-site term, so even a smooth repulsion has
$V_{\sigma\sigma}(q= 0)\neq V_{\sigma\sigma'}(q= 0)$ for $\sigma\neq \sigma'$.

\subsection{Tight-binding formalism}

In the case of tight-binding models, every step of the procedure discussed in  Secs.~\ref{sec:model} and \ref{sec:interaction} carries over with the replacement of the product of two
form factors by  sublattice-resolved sums. Let us first define the sublattice-resolved form factors:
\begin{equation}
\cF^\sigma_q(k)=u^*_{n,\sigma}(k+q)u_{n,\sigma}(k)
\end{equation}
so that $\cF_q(k)=\sum_\sigma\cF^\sigma_q(k)$. Thus, 
the projected vertex of Eq.~\eqref{eq:Vn} becomes
\begin{equation}
V_n(k_1,k_2;q)=\sum_{\sigma\sigma'}V_{\sigma\sigma'}(q)\,\cF^\sigma_q(k_1)\,\cF^{\sigma'}_{-q}(k_2).
  \label{eq:VnTB}
\end{equation}

The antisymmetrization and normal ordering of the interaction are not changed. Since
$V_{\sigma'\sigma}(-q)=V_{\sigma\sigma'}(q)$, Eq.~\eqref{eq:GammaV} carries over, and the
antisymmetrized vertex reads
\begin{equation}
\begin{split}
  \Gamma_n(k_1,k_2;q)&=V_n(k_1,k_2;q) \\
   &\qquad-V_n(k_1,k_2;k_2-k_1-q),
\end{split}
  \label{eq:GammaTB}
\end{equation}
with $V_n$ given by Eq.~\eqref{eq:VnTB}, and momenta outside the 1BZ handled with the extended
spinors of Eq.~\eqref{eq:bc}. Its forward value is
\begin{equation}
  \begin{split}
  \Gamma_n(k_1,k_2;0)={}&\sum_{\sigma\sigma'}V_{\sigma\sigma'}(0)\,|u_{n,\sigma}(k_1)|^2|u_{n,\sigma'}(k_2)|^2\\
  &\qquad-X_n(k_1,k_2),
  \end{split}
  \label{eq:GammaTB0}
\end{equation}
which is symmetric under $k_1\leftrightarrow k_2$. The individual terms are as follows:
\paragraph{Intraband exchange kernel:} Eq.~\eqref{eq:X} is replaced by
\begin{equation}
    \begin{split}
    X_n(k_1,k_2)={}&\sum_{\sigma\sigma'}V_{\sigma\sigma'}(k_2-k_1)\,u^*_{n,\sigma}(k_2)\\
    &\times u_{n,\sigma}(k_1)u^*_{n,\sigma'}
    (k_1)u_{n,\sigma'}(k_2),
\end{split}
    \label{eq:XTB}
\end{equation}
which is no longer of the form $V(k_2-k_1)[1-D^2_n(k_1,k_2)]$, implying that $X_n(k,k)$ need not equal a constant.
\paragraph{Hartree term:} The direct part of the forward vertex becomes
\begin{equation}
\Gamma^{\rm H}_n(k,k';0)=\sum_{\sigma\sigma'}V_{\sigma\sigma'}(0)|u_{n,\sigma}(k)|^2|u_{n,\sigma'}(k')|^2.
\end{equation}
Hence, the Hartree self-energy is
\begin{equation}
\Sigma^H_n(k)=\sum_{\sigma\sigma'}V_{\sigma\sigma'}(0)|u_{n,\sigma}(k)|^2\rho_{\sigma'},
\end{equation}
$\rho_{\sigma'}$ being the density (per unit length) of the carriers of band $n$ on orbital
$\sigma'$. Let us recall that the Hartree potential of the filled bands is already contained in $H_{\rm ref}$. Here the Hartree self-energy depends on $k$ through the orbital weights. Unlike the $\ell=0$ Hartree term of Sec.~\ref{sec:HF},  this self-energy is not constant and it is part of $\Sigma^{\HF}_n$. Therefore, it modifies the band dispersion $E_n(k)$ and the
self-consistency condition~\eqref{eq:enrl} for the quasiparticle band structure. 
\paragraph{Quasiparticle velocities:} Let us write the intraband self-energy as follows
\begin{equation}
\Sigma^{\HF}_n(k)=\int_{\mathcal S}\frac{dk'}{2\pi}\Gamma_n(k,k';0).
\end{equation}
Using $\Gamma_n(k,k;0)=0$, the boundary term of $\partial_k\Sigma^{\HF}_n(k)$ at
 $k_{F,\alpha}$ is $\eta_\alpha\Gamma_n(k_{F,R},k_{F,L};0)/2\pi=\eta_\alpha g_2^{\eff}/2\pi$ in
general, so Eq.~\eqref{eq:g4split} holds, with the geometric term
\begin{equation}
 \delta g^{G}_{4,\alpha}=\eta_\alpha\int_{\mathcal S}dk'(\partial_k+\partial_{k'})\Gamma_n(k,k';0)|_{k_{F,\alpha}},
  \end{equation}
which in this case also includes the $k$ dependence of the orbital weights.
  
\paragraph{Interbranch coupling:} Eq.~\eqref{eq:g2eff} becomes
\begin{equation}
\begin{split}
&g_2^{\eff}=\sum_{\sigma\sigma'}V_{\sigma\sigma'}(0)\,|u_{n,\sigma}(k_{F,R})|^2|u_{n,\sigma'}(k_{F,L})|^2\\
    &\qquad-X_n(k_{F,R},k_{F,L}).
    \end{split}
    \label{eq:g2effTB}
  \end{equation}
\paragraph{Intra-branch Gaussian vertex:} Setting $p_1=p_2=0$ in Eq.~\eqref{eq:midpoints}, the direct
  and exchange parts of the vertex become
\begin{equation}
\begin{split}
    &U_{0,\alpha}(q)=\sum_{\sigma\sigma'}V_{\sigma\sigma'}(q)\,f_\sigma(q)f^*_{\sigma'}(q)\\
    &\qquad\qquad-\sum_{\sigma\sigma'}V_{\sigma\sigma'}(0)\,|u_{n,\sigma}(k_-)|^2|u_{n,\sigma'}(k_+)|^2,
\end{split}
\label{eq:U0TB}
\end{equation}
 with $k_\pm=k_{F,\alpha}\pm q/2$ and $f_\sigma(q)=u^*_{n,\sigma}(k_+)u_{n,\sigma}(k_-)$. The dressing
phases cancel between $f_\sigma(q)$ and $f^*_{\sigma'}(q)$, and therefore $U_{0,\alpha}$ is gauge invariant. For a
 total-density interaction this reduces
 to Eq.~\eqref{eq:U0}. In general, the coefficient of $O(q^2)$ in $U_{0,R}(q)-U_{0,L}(q)$ yields the QMD term of the plasmon nonreciprocity (cf. Eq.~\eqref{eq:MRRMLL}), 
$U_{0,R}(q)-U_{0,L}(q)=-V_{\rm QM}\Delta g\,q^2 + O(q^3)$, where $V_{\rm QM}$ depends on the orbital structure of
the interaction. 
The same replacements apply to the interbranch vertex and to the cubic operators of
Eqs.~\eqref{eq:H3G} and \eqref{eq:H3RL}. The tight-binding form of the interband exchange, which is needed
only when the input bands are the bare bands, is given in Sec.~\ref{sec:dc}.

%=====================================================================
\section{Application to a $\mathcal P$- and $\mathcal T$-breaking bipartite chain}\label{sec:ARS}
%=====================================================================

Next we shall apply the above formalism to the 1D lattice model introduced by Arora, Rudner, and Song in Ref.~\cite{ARS}. As in
Secs.~\ref{sec:model}--\ref{sec:interaction}, we shall assume that the tight-binding bands are the band
structure of the reference state, in this case an undoped insulating crystal. Thus, the interband Hartree-Fock self-energy is already contained in the hopping amplitudes and only the Fermi-sea exchange of the fermions needs to be added (this corresponds to case 2 discussed in 
Sec.~\ref{sec:dc}). The  Hartree-Fock dispersion of the partially filled band $n= +$ is $E_+(k)$. The self-consistent Fermi
points are obtained in Sec.~\ref{sec:ARS-HF} and all couplings of the low-energy theory (i.e. the auxiliary LM of Sec.~\ref{sec:boson}) are evaluated at these points. The
density is fixed by the reference band at the chemical potentials used in Ref.~\cite{ARS}; the
chemical potential is then re-determined self-consistently at that density.

\subsection{Model and geometric data}

The chain has sublattices $A$ at $x_{j,A}=ja$ and $B$ at $x_{j,B}=ja+a/2$ and the real nearest-neighbor hoppings $u$ (intracell) and $v$ (intercell) and the complex third-neighbor hopping $w=|w|e^{i\Phi}$ shown in Fig.~\ref{fig:ARS}. The lattice can be drawn as a two-leg ladder, see Fig.~\ref{fig:ARS}. In the atomic gauge, the Fourier transform of the Hamiltonian reads:
\begin{equation}
  \begin{split}
  H_{1D}(k)&=\begin{pmatrix}0&\mathcal{J}^*(k)\\ \mathcal{J}(k)&0\end{pmatrix} = 
  \mathcal{J}(k) \tau^{-} + \mathcal{J}^*(k) \tau^{+},\\
  \mathcal{J}(k)&=ue^{-ika/2}+ve^{ika/2}+|w|e^{-i(3ka/2-\Phi)}.
  \end{split}
  \label{eq:HARS}
\end{equation}
Here $\tau^{\pm} = (\tau^1\pm i \tau^2)/2$, $\tau^{a=1,2,3}$ being the Pauli matrices in sublattice space.  The  dispersion of the bands is  $\epsilon_\pm(k)=\pm|\mathcal{J}(k)|$, where $n=+$ corresponds to the conduction band, and $m=-$ to the valence band. The sublattice spinors lie on the equator of the Bloch sphere:
\begin{align}
\ket{u_\pm(k)}&=\frac1{\sqrt2}\begin{pmatrix}1\\\pm e^{i\vartheta(k)}\end{pmatrix},\notag\\
  A_\pm(k)&=-\tfrac12\partial_k\vartheta(k),
  \qquad g_\pm(k)=\tfrac14(\partial_k\vartheta(k))^2,
\label{eq:spinors}
\end{align}
where $\vartheta(k)=\arg \mathcal{J}(k)$. These spinors satisfy Eq.~\eqref{eq:bc}, since $\mathcal J(k+G)=-\mathcal J(k)$. The equatorial nature of the Bloch spinors is a consequence of the chiral symmetry of the model, i.e.   $\left\{H_{1D}(k),\tau^3 \right\}  = 0$, where $\tau^3 = \mathrm{diag}[1,-1]$. The expression for $A_\pm$ holds in this (atomic) gauge only. The azimuthal angle $\vartheta$ of an
equatorial spinor is gauge invariant, and therefore $\frac12\partial_k\vartheta=\pm\sqrt{g_{\pm}}$ 
is physical and coincides with $-A_\pm$ in this particular gauge. 
For any filling, the overlap between the Fermi-point spinors is fixed by the difference of azimuthal angles
$\Delta\vartheta=\vartheta(k_{F,R})-\vartheta(k_{F,L})$, taken continuously along the occupied arc. Hence, it follows that 
\begin{align} |F_1|^2&=\cos^2\left(\tfrac{\Delta\vartheta}{2}\right),\\
\Gamma_{\rm occ}&=0.
  \label{eq:Dtheta}
\end{align}
The second line follows from $\arg\braket{u_{k_{F,L}}}{u_{k_{F,R}}}=\Delta\vartheta/2$ [for
$\cos(\Delta\vartheta/2)>0$, as for both parameter sets below] being canceled by
$\int_{k_{F,L}}^{k_{F,R}} dk\,  A_{+}(k)=-\Delta\vartheta/2$.
Since the spinors are equatorial, a commensurate umklapp would pin the
density wave at $\varpi=\pm\pi/4$ (cf. Sec.~\ref{sec:2kF}).
\begin{figure*}[t]
\centering
\begin{tikzpicture}[scale=1.05, every node/.style={font=\small}]
    % Two legs of the ladder: A sites at x_{j,A}=ja (bottom), B sites at x_{j,B}=ja+a/2 (top)
    \draw[dashed, gray!50, thick] (-0.8, 0) -- (11.3, 0) node[right, black] {leg $A$};
    \draw[dashed, gray!50, thick] (-0.8, 2.0) -- (11.3, 2.0) node[right, black] {leg $B$};

    % Shaded four-site plaquette threaded by the flux Phi
    \fill[purple!8] (3,0) -- (4.5,2) -- (6,0) -- (7.5,2) .. controls (6.0,1.65) and (4.8,0.35) .. (3,0) -- cycle;
    \node[purple!80!black, font=\footnotesize\bfseries] at (5.75, 1.68) {$\Phi$};
    % Third-neighbor bonds w = |w| e^{i Phi} from (j,A) to (j+1,B)
    \foreach \xStart/\xEnd in {0/4.5, 3/7.5, 6/10.5} {
        \draw[thick, purple!80!black, postaction={decorate},
              decoration={markings, mark=at position 0.58 with {\arrow[scale=1.2]{stealth}}}]
              (\xStart,0) .. controls (\xStart+1.8, 0.35) and (\xStart+3.0, 1.65) .. (\xEnd,2.0)
              node[pos=0.26, below=2pt, sloped, font=\footnotesize] {$|w|e^{i\Phi}$};
    }
    % Nearest-neighbor backbone: u (intracell A-B) and v (intercell B-A)
    \foreach \xA/\xB/\xAnext in {0/1.5/3, 3/4.5/6, 6/7.5/9} {
        \draw[very thick, blue!75!black] (\xA, 0) -- (\xB, 2.0)
            node[pos=0.68, left=2pt] {$u$};
        \draw[very thick, teal!75!black] (\xB, 2.0) -- (\xAnext, 0)
            node[pos=0.22, right=2pt] {$v$};
    }
    \draw[very thick, blue!75!black] (9, 0) -- (10.5, 2.0)
        node[pos=0.68, left=2pt] {$u$};
    % A sites
    \foreach \x/\lbl in {0/{j-1,A}, 3/{j,A}, 6/{j+1,A}, 9/{j+2,A}} {
        \filldraw[fill=white, draw=blue!80!black, very thick] (\x, 0) circle (3.2pt);
        \node[below=5pt] at (\x, 0) {$(\lbl)$};
    }
    % B sites
    \foreach \x/\lbl in {1.5/{j-1,B}, 4.5/{j,B}, 7.5/{j+1,B}, 10.5/{j+2,B}} {
        \filldraw[fill=blue!80!black, draw=blue!80!black, very thick] (\x, 2.0) circle (3.2pt);
        \node[above=5pt] at (\x, 2.0) {$(\lbl)$};
    }
    % Horizontal (physical) distances
    \draw[<->, >=stealth, gray!80!black] (3, -0.80) -- (4.5, -0.80)
        node[midway, below] {$a/2$};
    \draw[<->, >=stealth, gray!80!black] (3, -1.45) -- (6, -1.45)
        node[midway, below] {$a$};
    \draw[<->, >=stealth, purple!70!black] (3, -2.10) -- (7.5, -2.10)
        node[midway, below] {$3a/2$};
\end{tikzpicture}
\caption{The $\mathcal P$- and $\mathcal T$-breaking chain introduced in Ref.~\cite{ARS}. It is drawn as a two-leg
ladder: Sites $A$ (open circles) sit at $x_{j,A}=ja$ and sites $B$ (filled circles) at
$x_{j,B}=ja+a/2$; the vertical offset between the legs is for clarity only, and all orbitals lie
on a line. The real hoppings $u$ (intracell, $+a/2$) and $v$ (intercell, $-a/2$) form a zig-zag
backbone; the complex third-neighbor hopping $|w|e^{i\Phi}$ (arrows, $+3a/2$) closes four-site
plaquettes (shaded) threaded by the synthetic flux $\Phi$. Horizontal arrows mark the physical
displacements entering the atomic-gauge Bloch phases.}
\label{fig:ARS}
\end{figure*}

\paragraph*{Symmetric reference band (model A of Ref.~\cite{ARS}):} With $\tilde k=ka-\Phi/2$ and the tuning $v=|w|$,
\begin{equation}
  \mathcal{J}(\tilde k)=e^{-i(\tilde k/2+\Phi/4)}\big[X(\tilde k)+iY(\tilde k)\big],
\end{equation}
$X=u+2v\cos\frac\Phi2\cos\tilde k$, $Y=2v\sin\frac\Phi2\cos\tilde k$. Both depend on $\tilde k$
only through $\cos\tilde k$, so the reference band is exactly symmetric about $\tilde k=\pi$, which is its minimum for
$u\cos(\Phi/2)\geq2v$ (as for the parameters used below). Its Fermi points at fixed density are $\tilde k=\pi\pm k_Fa$, i.e.\ $k_0\pm k_F$ with
$k_0=(\pi+\Phi/2)/a$, where $v^{(0)}_R=v^{(0)}_L$ and $m^{(0)}_R=m^{(0)}_L$. The azimuthal angle is
\begin{equation}
\vartheta(\tilde k)=-\frac{\Phi}{4}-
 \frac{\tilde k}{2}+\tilde\alpha(\tilde k)
\end{equation}
with $\tilde\alpha(\tilde k) =\tan^{-1}(Y(\tilde k)/X(\tilde k))$ even about
$\tilde k=\pi$. The cross term between the even embedding part ($-\frac12$) and the odd
$\partial_{\tilde k}\tilde\alpha$ in $g_+(k)=\frac14(\partial_k\vartheta)^2$ yields a non-zero QMD for
$\Phi\neq0,\pi$:
\begin{equation}
  \begin{split}
  \Delta g=g_R-g_L&=-\frac{a^2uv\sin(\Phi/2)\sin(k_Fa)}{\big[\epsilon_+(k_0+k_F)\big]^2}\\
  &=-\frac a2\,\partial_k\tilde\alpha\big|_{\tilde k=\pi+k_Fa}.
  \end{split}
  \label{eq:Dg}
\end{equation}
Since $\tilde\alpha(\pi+k_Fa)=\tilde\alpha(\pi-k_Fa)$, the angle between these points comes from
the embedding alone, $\Delta\vartheta=-k_Fa=-Q_Ba/2$, and $|F_1|^2=\cos^2(k_Fa/2)$. These
expressions hold at the reference Fermi points. Since exchange shifts the Fermi points
(see Sec.~\ref{sec:ARS-HF}), the geometric quantities are then evaluated at the shifted points.

\paragraph*{Asymmetric reference band (model B of Ref.~\cite{ARS}):} For $v\neq|w|$ the reference band is not
symmetric about any point, and its Fermi points at a given $\mu$ are not symmetric about the band
minimum: $v^{(0)}_R\neq v^{(0)}_L$, $m^{(0)}_R\neq m^{(0)}_L$ and $\Delta\vartheta\neq-Q_Ba/2$.

\paragraph*{Dressed spinors.} In the Wannier-dressed gauge of Sec.~\ref{sec:auxLM}, where the
connection is the constant $\bar x$, the spinors read
\begin{equation}
\ket{\tilde u_\pm(k)}=\frac{e^{-ik\bar x}}{\sqrt{2}}(e^{-i\vartheta(k)/2},\pm e^{i\vartheta(k)/2})^T
\end{equation}
up to a global phase. Hence, the sublattice-resolved form factors $\tilde\cF^A_q(k)$ and $\tilde\cF^B_q(k)$ then
carry opposite phases $\pm[\vartheta(k+q)-\vartheta(k)]/2$, which is how the metric enters the
sublattice-resolved vertices below. For both parameter sets the Wannier center of the conduction band is $\bar x=a/4$ (mod $a$),
i.e.\ the center of the intracell bond, since $u>v+|w|$.

\subsection{Interaction and sublattice-resolved couplings}\label{sec:ARS-g2}

We shall treat the tight-binding Hamiltonian of the chain as an effective low-energy model for the conduction band ($n=+$). Just as the hoppings are taken to describe the
quasiparticle bands of the undoped chain, the interaction~\eqref{eq:HintARS} will be assumed to be the
effective interaction between the conduction band electrons~\cite{KBF}, already screened by the valence band, the remote
bands and the environment, but not by the carriers themselves, whose screening is described by
the low-energy (bosonized) theory of the doped system. Therefore, no interband polarization is added, and the same effective
interaction enters the vertices and the Fock kernel of $\Sigma^{\HF}_{+}(k)$. Treating it as static
requires $\hbar\omega\ll\Delta$, with $\Delta$ the gap between the valence and conduction bands. This condition holds in the
long-wavelength regime of interest here. Notice that screening is not just a  rescaling of the interaction strength: It acts at $O(q^2)$ in
the total-density channel but at $O(1)$ in the staggered channel. Thus, $V_u$ and $V_v$ should be read as effective parameters, and
$V_{\rm QM}=V_{AB}(0)$ as the effective inter-sublattice coupling.
Thus, we consider the model
\begin{equation}
  H_{\rm int}=\sum_{j}\big(V_un_{j,A}n_{j,B}+V_vn_{j,B}n_{j+1,A}\big).
  \label{eq:HintARS}
\end{equation}
In Eq.~\eqref{eq:Vss}, only $V_{AB}(q)=V^*_{BA}(q)=a(V_ue^{iqa/2}+V_ve^{-iqa/2})$ is non-zero
($V_{AA}=V_{BB}=0$); for
$V_u=V_v$, $V_{AB}(q)=V_{AB}(0)\cos(qa/2)$ with $V_{AB}(0)=2aV_u$. With Eq.~\eqref{eq:spinors} the
direct coupling and the intraband exchange kernel~\eqref{eq:XTB} are, for $V_u=V_v$ (assumed from now on),
\begin{align}
g_2&=\tfrac14\big[V_{AB}(0)+V_{BA}(0)\big]=\tfrac12V_{AB}(0),
\label{eq:g2latt}
\\
  X_+(k,k')&=\tfrac12V_{AB}(0)\cos\frac{(k'-k)a}2\cos\big[\vartheta(k)-\vartheta(k')\big].
  \label{eq:Xsub}
\end{align}
The Hartree self-energy is independent of $k$ because the spinors are equatorial and therefore $|u_{+,\sigma}(k)|^2=\frac12$. Thus, 
$\Sigma^{\HF}_{+}(k)$ is purely an exchange self-energy. Using $g_1=X_+(k_{F,R},k_{F,L})=\frac12V_{AB}(0)\cos(Q_Ba/2)\cos\Delta\vartheta$,
Eq.~\eqref{eq:g2effTB} yields
\begin{equation}
g_2^{\eff}=\tfrac12V_{AB}(0)\big[1-\cos(Q_Ba/2)\cos\Delta\vartheta\big]
  \label{eq:g2ARS}
\end{equation}
for any position of the Fermi sea. For the symmetric band at its reference  Fermi points, we have 
$\Delta\vartheta=-Q_Ba/2=-k_Fa$ and
\begin{equation}
g_2^{\eff}=\tfrac12V_{AB}(0)\sin^2(k_Fa)\simeq\tfrac12V_{AB}(0)(k_Fa)^2.
  \label{eq:g2ARSsym}
\end{equation}

\paragraph*{Intra-branch Gaussian vertex and $V_{\rm QM}$:} In Eq.~\eqref{eq:U0TB}, using the
dressed spinors and $\delta_\alpha(q)=\vartheta(k_+)-\vartheta(k_-)\simeq2s_\alpha\sqrt{g_\alpha}\,q$,
where $s_\alpha={\rm sgn}[\partial_k\vartheta(k_{F,\alpha})]$,
the direct part is $\frac12V_{AB}(q)\cos\delta_\alpha(q)$ and the exchange part is
$\frac12V_{AB}(0)$. Hence
\begin{equation}
  U^{\rm sub}_{0,\alpha}(q)=-\Big(V_{AB}(0)g_\alpha+V_{AB}(0)\frac{a^2}{16}\Big)q^2+O(q^4).
  \label{eq:U0sub}
\end{equation}
The $q\to0$ direct coupling is $\frac12V_{AB}(0)$, but the metric coefficient is
$V_{AB}(0)g_\alpha$. To understand the origin of this factor of two difference, let us rewrite the direct  part, Eq.~\eqref{eq:U0TB}, as follows
\begin{align}
V_{AB}(q)\,2\,{\rm Re}\big[f_A(q)f_B^*(q)\big] 
&=\tfrac12V_{AB}(q)\left[|f_A(q)+f_B(q)|^2 \right. \nonumber\\ 
&\left. \qquad  -|f_A(q)- f_B(q)|^2\right],
\label{eq:vABdiff}
\end{align}
where the first term is the total-density channel, with $V(q)=\frac12V_{AB}(q)$ and
$|f_A+f_B|^2=\cos^2(\delta_\alpha/2)\simeq1-g_\alpha q^2$, and the second is the staggered density
channel $n_A-n_B$, with $|f_A-f_B|^2=\sin^2(\delta_\alpha/2)\simeq g_\alpha q^2$. The
total-density channel alone yields Eq.~\eqref{eq:U0} with $V(0)=\frac12V_{AB}(0)$, i.e.\ half
the metric coefficient of Eq.~\eqref{eq:U0sub}; the staggered channel, whose form factor vanishes at
$q=0$, contributes the other half. Hence $V_{\rm QM}=V_{AB}(0)$ in Eq.~\eqref{eq:dw}. The
range term $a^2/16$ comes from the total-density channel only, being $-\frac12V''(0)$ for
$V(q)=\frac12V_{AB}(q)$.

\subsection{Hartree-Fock dispersion and self-consistent Fermi points}\label{sec:ARS-HF}

Since the  Hartree term is constant, Eq.~\eqref{eq:Sigmab} with
the kernel~\eqref{eq:Xsub} gives, up to a constant,
\begin{equation}
  \begin{split}
  \Sigma^{\HF}_{+}(k)={}&-\frac{V_{AB}(0)}2\int_{k_{F,L}}^{k_{F,R}}\frac{dk'}{2\pi}\,
  \cos\frac{(k'-k)a}2\\
  &\times\cos\big[\vartheta(k)-\vartheta(k')\big],
  \end{split}
  \label{eq:SigmabARS}
\end{equation}
and $E_+(k)=\epsilon_+(k)+\Sigma^{\HF}_{+}(k)$. For model A, using
$\vartheta(\tilde k)-\vartheta(\tilde k')=-\frac{\tilde k-\tilde k'}2+\tilde\alpha(\tilde k)-\tilde\alpha(\tilde k')$,
the kernel takes the manifestly $2\pi$-periodic form
\begin{equation}
  \begin{split}
  X_+(\tilde k,\tilde k')={}&\frac{V_{AB}(0)}4\Big\{\cos\big[\tilde\alpha-\tilde\alpha'\big]\big[1+\cos(\tilde k-\tilde k')\big]\\
  &+\sin\big[\tilde\alpha-\tilde\alpha'\big]\sin(\tilde k-\tilde k')\Big\},
  \end{split}
  \label{eq:Xperiodic}
\end{equation}
expressed through the gauge-invariant  angle $\tilde\alpha(\tilde k)$. The first term is even under
the reflection $\tilde k\to2\pi-\tilde k$ about the minimum of the reference band and the second is
odd. The odd part makes $E_+$ asymmetric and the self-consistent Fermi sea moves away from the reference points $k_0\pm k_F$.

After introducing the above quantities, we are ready to  solve Eq.~\eqref{eq:kcroot} for $k_c$ at the density of
the reference band. We evaluate the integral in Eq.~\eqref{eq:SigmabARS} by numerical integration on the
shifted Fermi sea, and check that $E_+<\mu$ inside and $E_+>\mu$ outside it. The velocities, curvatures,
metric and overlaps are then evaluated at $k_c\pm k_F$. 
Table~\ref{tab:ARSsc} lists the results for
both models over a range of interaction strengths. In all cases the Fermi sea remains a single interval. The larger couplings ($V_{AB}(0)/ua=2,4$, i.e.\ $V_u/u=1,2$) are included to illustrate the
trends beyond weak coupling and to facilitate the comparison with Ref.~\cite{ARS}, although they already reach or exceed the reference band gap
($\Delta\approx 0.97\,u$ for model A) and conduction bandwidth, where interband 
Hartree-Fock mixing of the Bloch spinors (see Sec.~\ref{sec:summary}) is generally no longer negligible.

\begin{figure}[!t]
\centering
\includegraphics[width=\columnwidth]{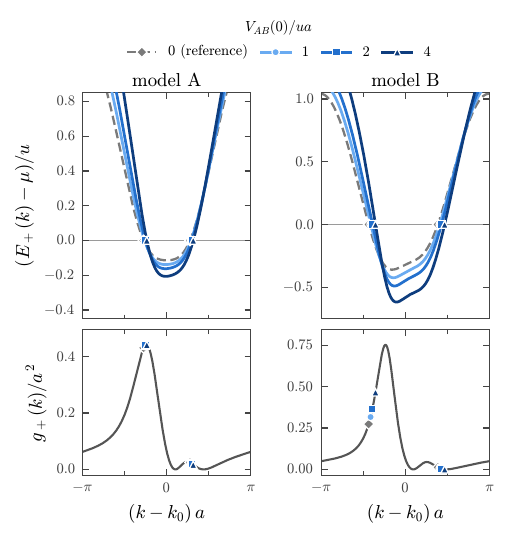}
\caption{Upper row: Self-consistent Hartree-Fock band $E_+(k)$ for
$V_{AB}(0)/ua=1,2,4$; the dashed curve is the reference band.
Markers (one shape per coupling) show the self-consistent Fermi
points $k_{F,L}$ and $k_{F,R}$. Lower row: quantum metric $g_+(k)$ of
the reference band, which does not depend on the coupling; the same
markers placed on it give $\Delta g=g_+(k_{F,R})-g_+(k_{F,L})$ for each
coupling. The momentum $k$ is measured from $k_0=(\pi+\Phi/2)/a$.
Model A: $v=|w|=0.4u$, $\mu=0.6u$; model B: $v=0.5u$, $|w|=0.4u$,
$\mu=0.8u$.}
\label{fig:HFbands}
\end{figure}

Figure~\ref{fig:HFbands} shows the resulting band dispersion. Exchange  lowers the band
inside the Fermi sea and steepens it, more strongly on the left branch than on the right. As a consequence, the
self-consistent Fermi points move to larger $k$ ($\delta k_c>0$). For model A, whose reference band
is symmetric about $k_0$, the asymmetry of $E_+(k)$ is entirely due to exchange.
\begin{table*}
\caption{Self-consistent Hartree-Fock solution for the A--B interaction~\eqref{eq:HintARS} ($V_u=V_v$;
$u=1$, $\Phi=1$, $a=1$; velocities in units $ua/\hbar$, $g_2^{\rm eff}$ in units $ua$,
$\Delta\tilde\gamma$ in units $ua^3/\hbar$, $q_\ast$ in units $1/a$). Model A: $v=|w|=0.4$, $\mu=0.6$,
reference $v^{(0)}_{R,L}=0.367$. Model B: $v=0.5$, $|w|=0.4$, $\mu=0.8$, reference $v^{(0)}_R=0.613$,
$v^{(0)}_L=0.767$. The density is that of the reference band. $\delta k_c$ is the shift of the center
of the Fermi sea. The label ``frozen'' means that the Hartree-Fock velocity asymmetry has been
evaluated at the reference Fermi points, where the two chemical potentials differ.
$\Delta\tilde\gamma=\Delta\gamma+V_{AB}(0)\Delta g/\pi\hbar$ [Eq.~\eqref{eq:gammatilde}], and $q_\ast$
is given by Eq.~\eqref{eq:qstar}.}
\label{tab:ARSsc}
\begin{ruledtabular}
\begin{tabular}{ccccccccccccc}
Model & $V_{AB}(0)/ua$ & $\delta k_c a$ & $v_R$ & $v_L$ & $\Delta v$ & $\Delta v$ (frozen) & $\Delta g/a^2$
& $\Delta\tilde\gamma$ & $g_2^{\rm eff}$ & $v_J$ & $K$ & $q_\ast a$\\
\hline
A & 0.5 & $+0.019$ & 0.392 & 0.412 & $-0.020$ & $-0.048$ & $-0.411$ & 0.087 & 0.142 & 0.380 & 0.945 & 0.71 \\
A & 1 & $+0.037$ & 0.417 & 0.458 & $-0.040$ & $-0.095$ & $-0.415$ & 0.169 & 0.277 & 0.393 & 0.904 & 0.71 \\
A & 2 & $+0.070$ & 0.466 & 0.548 & $-0.082$ & $-0.191$ & $-0.420$ & 0.318 & 0.530 & 0.423 & 0.846 & 0.72 \\
A & 4 & $+0.123$ & 0.559 & 0.727 & $-0.169$ & $-0.382$ & $-0.425$ & 0.526 & 0.988 & 0.486 & 0.779 & 0.73 \\
B & 0.5 & $+0.035$ & 0.653 & 0.815 & $-0.161$ & $-0.195$ & $-0.285$ & 0.401 & 0.248 & 0.695 & 0.948 & 1.70 \\
B & 1 & $+0.070$ & 0.694 & 0.869 & $-0.174$ & $-0.235$ & $-0.310$ & 0.329 & 0.491 & 0.703 & 0.905 & 1.51 \\
B & 2 & $+0.137$ & 0.775 & 0.997 & $-0.222$ & $-0.316$ & $-0.361$ & 0.412 & 0.957 & 0.734 & 0.841 & 1.22 \\
B & 4 & $+0.254$ & 0.925 & 1.330 & $-0.405$ & $-0.478$ & $-0.466$ & 1.874 & 1.830 & 0.836 & 0.768 & 0.94 \\
\end{tabular}
\end{ruledtabular}
\end{table*}

\paragraph*{Weak coupling and $v\ll u$.} For model A the integrals can be done in closed form to
first order in $V_{AB}(0)$ and in $v/u$, using $\tilde\alpha(\pi+s)\simeq-\beta\cos s$ with
$\beta=2(v/u)\sin(\Phi/2)$. With $\kappa$ measured from $k_0$, the antisymmetric part of the
self-energy is
\begin{equation}
  \begin{split}
  \Sigma_a(\kappa)\simeq{}&\frac{V_{AB}(0)\beta}{8\pi a}\sin(\kappa a)\big[2\cos(\kappa a)\sin(k_Fa)\\
  &-k_Fa-\sin(k_Fa)\cos(k_Fa)\big].
  \end{split}
\end{equation}
At the reference points the chemical potentials therefore differ by
$\Delta\Sigma=2\Sigma_a(k_F)=\frac{V_{AB}(0)\beta}{4\pi a}\sin(k_Fa)[\sin(k_Fa)\cos(k_Fa)-k_Fa]<0$.
To first order, Eq.~\eqref{eq:enrl} moves the Fermi sea by
$\delta k_c=-\Delta\Sigma/(\hbar v^{(0)}_R+\hbar v^{(0)}_L)>0$. The velocity asymmetry at the
self-consistent Fermi points is the bare asymmetry generated by moving along the curved reference
band plus the Fock asymmetry, $\Delta v=\Delta v^{(0)}+(\delta g^{G}_{4,R}-\delta g^{G}_{4,L})/2\pi\hbar$
[Eq.~\eqref{eq:dw}], and the two combine into
\begin{equation}
  \Delta v\simeq-\frac{V_{AB}(0)}{\pi\hbar}\frac vu\sin\frac\Phi2\sin^3(k_Fa).
  \label{eq:dvbtot}
\end{equation}
At $v=|w|=0.05u$ this agrees with the numerical solution to $\lesssim17\%$; at the ARS parameters,
where $v/u=0.4$ is not small, it gives $-0.027\,V_{AB}(0)/\hbar$, compared with the numerical
weak-coupling slope $\Delta v/V_{AB}(0)\to-0.039/\hbar$.

\paragraph*{Results.} Four conclusions follow from Table~\ref{tab:ARSsc}.
(i) The exchange displaces the Fermi sea, $\delta k_ca\simeq0.040\,V_{AB}(0)/ua$ for model A at
weak coupling. Holding the Fermi points at their reference positions would leave the two
chemical potentials unequal by $|\Delta\Sigma|\simeq0.029\,V_{AB}(0)/a$, i.e.\ a state with a
persistent current, and would overestimate $|\Delta v|$ by a factor $\approx2.4$.
(ii) For model A, whose reference band is symmetric, the exchange creates a velocity asymmetry
that is nearly linear in the interaction up to $V_{AB}(0)=4\,ua$ ($\Delta v/V_{AB}(0)$ changes from
$-0.040$ to $-0.042\,\hbar^{-1}$), with $v_L>v_R$.
(iii) For model B the exchange increases the reference asymmetry from $-0.154$ to
$-0.405\,ua/\hbar$ at $V_{AB}(0)=4\,ua$. At that coupling the curvature of the left branch nearly
vanishes ($\hbar^2/m_L=0.023\,ua^2$), and stronger interactions may split the Fermi sea.
(iv) The phase stiffness $v_J=\bar v-g_2^{\eff}/2\pi\hbar$ exceeds the reference velocity
($0.393$ versus $0.367\,ua/\hbar$ for model A at $V_{AB}(0)=ua$). Since the shift changes
$\bar v^{(0)}$ only at second order for a symmetric band, this increase is the geometric
renormalization $\delta\bar g^{G}_4$ of the Drude weight.

Regarding the Luttinger parameters, using $v_{J,N}=\bar v\mp g_2^{\eff}/2\pi\hbar$ and
Eq.~\eqref{eq:g2ARSsym}, we find
\begin{equation}
  K\simeq1-\frac{V_{AB}(0)\sin^2(k_Fa)}{4\pi\hbar\tilde v}\;\xrightarrow{k_Fa\to0}\;1 ,
  \label{eq:KARS}
\end{equation}
where we have retained $g_1$. Thus, a spin-polarized system with short-range interactions is nearly non-interacting at low doping~\cite{Giamarchi}. For example, from Table~\ref{tab:ARSsc},  $K\ge0.77$ up to $V_{AB}(0)=4\,ua$ at the typical band fillings considered in Ref.~\cite{ARS}.

\subsection{Geometric corrections to the plasmon dispersion}\label{sec:ARS-disp}

Collecting the results of this section, the matrix $M(q)$ of Eq.~\eqref{eq:M} for the ARS chain
with the A--B interaction is, with all quantities at the self-consistent Fermi points,
\begin{align}
  M_{\alpha\alpha}(q)&=2\pi\hbar v_\alpha+U^{\rm sub}_{0,\alpha}(q)+\frac{\pi\hbar\tilde\gamma_\alpha}{6}q^2,\\
  M_{RL}(q)&=g^{\rm eff}_2+O(q^2),
\end{align}
Thus, within the Gaussian approximation, the nonreciprocal splitting~\eqref{eq:dw} is
\begin{equation}
  \Delta\omega(q)=\Delta v\,q+\Big(\frac{\Delta\tilde\gamma}{12}-V_{AB}(0)\,\mathcal G\Big)q^3, \label{eq:DeltaomegaARS}
\end{equation}
where, as before, $\mathcal G=\Delta g/2\pi\hbar$, and
$\Delta\tilde\gamma=\Delta\gamma+V_{AB}(0)\Delta g/\pi\hbar$ follows from Eq.~\eqref{eq:gammatilde}
with $\Gamma_{\alpha\alpha}(p_1,p_2;0)=V_{AB}(0)\big(g_\alpha+\frac{a^2}{16}\big)(p_1-p_2)^2$.
\begin{enumerate}
  \item \emph{The backscattering overlap} reduces the Pauli cancellation in $g_2^{\eff}$,
  Eq.~\eqref{eq:g2ARS}, which sets $v_N$, $v_s$ and $K$ [Eq.~\eqref{eq:KARS}].
  \item \emph{The metric} at the Fermi points smears the chiral charges, Eq.~\eqref{eq:U0sub},
  and its dipole produces the $O(q^3)$ nonreciprocity with $V_{\rm QM}=V_{AB}(0)$.
  \item \emph{The quantum distance} within the Fermi sea renormalizes the Drude weight through
  $\delta g^{G}_{4,\alpha}$ and, together with the shift of the Fermi points, produces the
  $O(q)$ term $\Delta v$ (Table~\ref{tab:ARSsc}).
\end{enumerate}
For model A at weak coupling all terms of Eq.~\eqref{eq:DeltaomegaARS} are proportional to $V_{AB}(0)$: the asymmetry
of the cubic dispersion is generated by the exchange ($\Delta\tilde\gamma^{(0)}=0$ for the symmetric
reference band), and $\Delta\tilde\gamma/12$ has the same sign as $-V_{AB}(0)\mathcal G$, being
0.22 of it at $V_{AB}(0)=0.5\,ua$ and 0.16 at $4\,ua$
(Table~\ref{tab:ARSsc}). Since $\Delta v<0$ while the $O(q^3)$ coefficient is positive, the two orders
cancel at
\begin{equation}
  q_\ast=\Big[\frac{|\Delta v|}{|\Delta\tilde\gamma/12-V_{AB}(0)\mathcal G|}\Big]^{1/2}\approx 0.71/a,
  \label{eq:qstar}
\end{equation}
almost independently of the coupling (from 0.71$/a$ at $V_{AB}(0)=0.5\,ua$ to
0.73$/a$ at $4\,ua$; retaining only the QMD term would give 0.78$/a$). However, note that $q_\ast\simeq0.82\,k_F$ lies at the edge of the range of validity of the
expansion [e.g.\ $q_\ast\sqrt{g_L}\simeq0.47$ for model A at $V_{AB}(0)=ua$], so that $q_\ast$ only
measures the relative size of the two coefficients.
For the short-range A--B interaction the exchange tilt therefore dominates the $O(q^3)$ terms
throughout the long-wavelength regime $qa\ll1$, even though the reference band is symmetric. For
model B, $\Delta v\to\Delta v^{(0)}$ and $\Delta\tilde\gamma\to\Delta\gamma^{(0)}\neq0$ as
$V_{AB}(0)\to0$, so the $O(q^3)$ coefficient is dominated by the band dispersion at weak coupling
($\Delta\tilde\gamma/12\approx 1.5\,V_{AB}(0)|\mathcal G|$ at $V_{AB}(0)=0.5\,ua$)
and stays finite as $V_{AB}(0)\to0$, where $q_\ast\to 1.9/a$. The $O(q)$ term is
still larger: $q_\ast\approx 1.7/a$ at $V_{AB}(0)=0.5\,ua$, decreasing to
0.94$/a$ at $4\,ua$. 

Moreover, for these short-range interactions $v_s\simeq v_\alpha$ ($K\gtrsim0.77$), and the $O(q^3)$
terms of Eq.~\eqref{eq:DeltaomegaARS} cannot be resolved within the model. For model A at
$V_{AB}(0)=ua$, with $\hbar^2/m_\alpha\simeq0.78\,ua^2$, the curvature linewidth
$\sim\hbar q^2/m_\alpha$~\cite{Pustilnik2006} exceeds the $O(q)$ splitting for $qa\gtrsim0.05$, and the $O(q^3)$
splitting for all $qa\lesssim10$, i.e.\ throughout the range of validity of the theory. In
addition, the one-loop scale $\hbar^2|m_R^{-2}-m_L^{-2}|/v_s\simeq0.25\,ua^3/\hbar$ exceeds the
Gaussian coefficient $\Delta\tilde\gamma/12-V_{AB}(0)\mathcal G\simeq0.080\,ua^3/\hbar$
(see Sec.~\ref{sec:NRPlasmon}). For short-range interactions, therefore, only the $O(q)$ splitting
is observable, for $qa\lesssim 0.05$.

\subsection{Geometric Cubic Operators }\label{sec:ARS-cubic}

Beyond the quadratic Hamiltonian, the band geometry generates chirality-dependent cubic boson
operators. They do not shift the plasmon frequency at quadratic order, but control its
nonreciprocal damping~\cite{Pereira2006,ISG} and, at one loop, shift $\Delta\omega$ at
$O(q^3)$ (see Sec.~\ref{sec:NRPlasmon}), which we do not pursue here. Three sources can be identified,
falling into two distinct scaling dimensions: band curvature and asymmetric backscattering
overlaps produce operators of scaling dimension $3$, whereas the gradient of the quantum metric
carries two extra spatial derivatives and has scaling dimension $5$, making it subleading in the
long-wavelength limit:
\begin{enumerate}
\item  \emph{Band curvature:} The $\no{J_\alpha^3}$ terms of Eq.~\eqref{eq:Hkin},
\begin{equation}
  H^{(3)}_{\rm curv}=\sum_{\alpha}\frac{2\pi^2\hbar^2}{3m_\alpha}\int dx\,\no{J_\alpha^3(x)},
  \label{eq:H3curv}
\end{equation}
have chirality-dependent coefficients whenever $m_R\neq m_L$. For model B this holds already for the
reference band; for model A it is generated by the exchange, e.g.\
$\hbar^2/m_R=0.748\,ua^2$ and $\hbar^2/m_L=0.818\,ua^2$ at $V_{AB}(0)=ua$.
\item \emph{Gradient of the metric:} Eq.~\eqref{eq:H3G} with $V(0)\to V_{\rm QM}=V_{AB}(0)$, which
follows from expanding $\cos[\delta_\alpha(q)]$ around the mid-points.
\item \emph{Asymmetric backscattering overlaps:} In the interbranch vertex between a right mover   at $k_{F,R}+p_1$ and a left mover at $k_{F,L}-p_2$, $\Gamma_{RL}(p_1,p_2;0)=\frac12V_{AB}(0)-X_+(k_{F,R}+p_1,k_{F,L}-p_2)$ with
\begin{align}
    X_+&=\tfrac12V_{AB}(0)\cos\Big(\frac{Q_Ba}2+\frac{(p_1+p_2)a}2\Big)\nonumber\\
&\times\cos\big[\vartheta(k_{F,R}+p_1)-\vartheta(k_{F,L}-p_2)\big].
  \end{align}
  Here $\partial_k\vartheta(k_{F,\alpha})=2s_\alpha\sqrt{g_\alpha}$,
  $s_\alpha={\rm sgn}[\partial_k\vartheta(k_{F,\alpha})]$. Hence, to linear order in $p_{1,2}$,
  \begin{align}
    &\quad\Gamma_{RL}=g_2^{\eff}+\tfrac a4V_{AB}(0)\sin\frac{Q_Ba}2\cos\Delta\vartheta\,(p_1+p_2)\nonumber\\
    &\qquad+V_{AB}(0)\cos\frac{Q_Ba}2\sin\Delta\vartheta\nonumber\\
&\qquad\times\big(s_R\sqrt{g_R}\,p_1+s_L\sqrt{g_L}\,p_2\big)+\dots
  \end{align}
  The term $\propto(p_1+p_2)$ is symmetric in chirality. Inserting the rest into
  Eq.~\eqref{eq:H3RL} gives an explicitly parity-breaking cubic operator,
  \begin{align}
   & \qquad\delta H^{\rm (3)}_{B}=\pi V_{B}\sin\Delta\vartheta\nonumber\\
&\qquad\times\!\int\!dx\big[s_R\sqrt{g_R}\no{J_R^2}J_L+s_L\sqrt{g_L}\no{J_L^2}J_R\big],
    \label{eq:H2kFQM}
  \end{align}
  with $V_{B}=V_{AB}(0)\cos(Q_Ba/2)$.  The overlap expansion contains only azimuthal, gauge-invariant
  quantities and no Berry connection. For the symmetric band and $v/u\ll1$, $s_R=s_L=-1$ and
  $s_R\sqrt{g_R}-s_L\sqrt{g_L}\simeq2a(v/u)\sin(\Phi/2)\sin(k_Fa)$.
\end{enumerate}

\subsection{Comparison with RPA}\label{sec:ARS-compare}

 In Ref.~\cite{ARS}, the above chain model was  introduced 
as a toy model. The tight-binding parameters are  not fitted to a mean-field calculation or to experiment for any specific material. 
Interactions enter only through the RPA dielectric function $1-V_{1D}\Pi(q,\omega)$, with a  coupling to the total density $V_{1D}$ independent of $q$ and motivated by the model
interaction considered in Ref.~\cite{KBF} for carbon nanotubes. Furthermore, the value $V_{1D}/ua=20$ is chosen large because a stiff plasmon
widens the window in which the QMD term dominates. 

However, since the fermions are spinless,
a contact interaction coupled to the total electron density of the unit cell, $\frac{V_{1D}}{2a}\sum_jN[(n_{j,A}+n_{j,B})^2]$, reduces to the intracell inter-sublattice interaction $V_u=V_{1D}/a$, $V_v=0$, i.e.\ $V_{AB}(q)=V_{1D}e^{iqa/2}$. Its real part coincides with the symmetric case $V_u=V_v$ used above, so $g_2$ and $V_{\rm QM}$ are unchanged. Its imaginary part adds $-\frac a2V_{1D}\,s_\alpha\sqrt{g_\alpha}\,q^2$ to $U_{0,\alpha}(q)$, a nonreciprocal term proportional to $s_R\sqrt{g_R}-s_L\sqrt{g_L}$ rather than to $\Delta g$, which is generally of the same order as the QMD term.  Assuming a $V_{AB}(q) = V_{1D}$, i.e. independent of $q$ for all points in the 1BZ as in Ref.~\cite{ARS}, implies that RPA, which omits exchange, retains   intra-orbital interactions (i.e. $V_{AA}$ and $V_{BB}$) as well. Thus, a direct long-wavelength coupling is
$V_{1D}$ instead of $g_2=\frac12V_{1D}$ (cf.\ Eq.~\eqref{eq:g2latt}).

Expanding the intraband Lindhard function at high frequency,
with the coherence factor $F(k,q)$ of Eq.~\eqref{eq:fidelity}, at $T=0$ in 1D yields~\cite{ARS}
\begin{equation}
  \Pi_{\rm intra}(q,\omega)\simeq\frac{\mathcal D q^2}{\omega^2}-\frac{\mathcal G\,q^3}{\omega}+\frac{\mathcal C\,q^3}{\omega^3},
\end{equation}
with $\mathcal D=\bar v^{(0)}/\pi\hbar=D/e^2$ the Drude weight of the input bands in units of $e^2$, the velocity-asymmetry term $\mathcal C=\bar v^{(0)}\Delta v^{(0)}/\pi\hbar$ of the input bands, and
 $\mathcal G=\Delta g/2\pi\hbar$ the QMD. The  term $\propto \mathcal G$ originates from
$\sum_kf_k[F(k,q)-F(k,-q)]=-\frac L{2\pi}\Delta g\,q^3$, which holds for any Fermi sea
$[k_{F,L},k_{F,R}]$. Looking for the zeros of the dielectric function, $1-V_{1D}\Pi_{\rm intra}=0$ to the leading order gives
$\Delta\omega_{\rm RPA}=\Delta v^{(0)}q-V_{1D}\mathcal G\,q^3$.
For a total-density interaction the QMD part of the $q^3$ term coincides with that of Eq.~\eqref{eq:dw} with $V_{\rm QM}=V_{1D}$.  The truncation of $\Pi_{\rm intra}$ at $O(q^3)$ drops the $\Delta\gamma^{(0)}q^3/12$ term. However,
the $O(q)$ terms differ:
RPA has the asymmetry $\Delta v^{(0)}$ of the input bands, while Eq.~\eqref{eq:dw} has the asymmetry
$\Delta v$ of the Hartree-Fock band at its self-consistent Fermi points.

The bosonized result~\eqref{eq:secular} does not rely on an expansion in $v_F|q|/\omega$, and
therefore its $O(q)$ term holds even when the plasmon lies close to the particle--hole continuum, whereas the
expansion above requires $\omega\gg v_F|q|$, which for a contact interaction amounts to
$V_{1D}\gg\pi\hbar v_F$ (i.e. the stiff plasmon regime of Ref.~\cite{ARS}). At $O(q^3)$, by contrast,
the Gaussian result is controlled only in the same stiff-plasmon regime [Eq.~\eqref{eq:oneloop}].

 It is worth stressing that RPA keeps the direct (Hartree) channel only. In the language of Eq.~\eqref{eq:M}, built on the reference-state  (i.e. the undoped insulator) bands, it sets $M_{\alpha\alpha}=2\pi\hbar v^{(0)}_\alpha+V(q)$
and $M_{RL}=V(q)$, so that $v_J=\bar v^{(0)}$ and $v_N=\bar v^{(0)}+V(0)/\pi\hbar$. Compared with the present treatment, such RPA treatment misses the following:
(i) the Fermi-sea exchange, i.e.\ the Hartree-Fock dispersion, the self-consistent shift of
the Fermi points and the resulting $O(q)$ tilt and Drude-weight renormalization of
Sec.~\ref{sec:ARS-HF}; (ii) the Pauli cancellation in the interbranch coupling, $g_2^{\eff}=g_2-g_1$,
Eq.~\eqref{eq:g2ARS}. For short-range interactions this cancellation is  responsible for the expected behavior $K\to1$ at low doping
[Eq.~\eqref{eq:KARS}]. Instead, the RPA yields
\begin{equation}
K_{\rm RPA}= \left[1+ \frac{V(0)}{\pi\hbar\bar v^{(0)}}\right]^{-1/2}\to 0,
\end{equation}
since the phase stiffness  $v_J=\bar v^{(0)}$ vanishes at the bottom of the band while the density
stiffness remains finite, $v_N\to V(0)/\pi\hbar$; (iii) the Pauli cancellation in the same-branch coupling, which removes $V(0)$
from the diagonal of $M$ and leaves $U_{0,\alpha}$ (were RPA built on bands that already contain
the Fermi-sea exchange, it would count it twice and give $v_J=\bar v$ instead of
$\bar v-g_2^{\eff}/2\pi\hbar$, violating Galilean invariance for a trivial band); 
(iv) for a strictly short-range lattice interaction ($V_{AA}=V_{BB}=0$), the cancellation of the Pauli-forbidden intra-orbital terms, which halves the direct long-wavelength coupling, $g_2=\frac12V_{1D}$, while leaving $V_{\rm QM}=V_{1D}$, so that relative to the direct coupling the metric enters with twice the weight (cf. Eq.~\eqref{eq:vABdiff}); for an interaction of range $\gg a$, such as the screened Coulomb interaction of Ref.~\cite{KBF}, intercell intra-orbital couplings are allowed, $V_{AA}(0)\simeq V_{BB}(0)\simeq V_{AB}(0)$, and $g_2\simeq V_{\rm QM}$, as for the total-density interaction of Sec.~\ref{sec:Coulomb}; (v) the cubic operators of Sec.~\ref{sec:ARS-cubic}.

%=====================================================================
\section{Hartree-Fock: To include or not?}\label{sec:dc}
%=====================================================================

The low-energy theory of Secs.~\ref{sec:model}--\ref{sec:interaction} takes a band structure as
input and adds to it the interaction effects that the input does not already contain. Which
Hartree-Fock self-energies must be added therefore depends on where the bands originate from. Adding
too few such effects misses important physics. However, adding too many is also a problem, known as double counting.

Let us return to Eq.~\eqref{eq:Hmodel} and consider the different one-body terms and how they affect the quasiparticle band structure. 
The density matrix of the doped crystal is $P=P_{\rm ref}+\delta P$, with
$P_{\rm ref}=\sum_{m<n}\sum_k\ket{\Psi_{m,k}}\bra{\Psi_{m,k}}$ for the filled bands and
$\delta P=\sum_{k\in\mathcal S}\ket{\Psi_{n,k}}\bra{\Psi_{n,k}}$ for the partially filled band.
Projected onto band $n$, the one-body terms  combine into
\begin{equation}
E_n(k)=\epsilon_n(k)+\bra{u_{n,k}}\Sigma_\HF[P_{\rm ref}+\delta P]-H_{\rm dc}\ket{u_{n,k}},
  \label{eq:Endc}
\end{equation}
where $\Sigma_\HF[P]$ is the Hartree-Fock mean field generated by normal ordering the interaction $H_{\rm int}$. Here $H_{\rm dc}$ describes  the mean field effects already contained in the Hamiltonian describing the reference state, i.e. $H_{\rm ref}$. The expectation value of
$H_{\rm dc}$ therefore never appears on its own: For bare bands, we have $H_{\rm dc}=0$. However,  for the
quasiparticle bands of the undoped insulator (i.e. the reference state used above) $H_{\rm dc}$ cancels $\Sigma_\HF[P_{\rm ref}]$ and
only $\Sigma^{\HF}_n=\bra{u_{n,k}}\Sigma_\HF[\delta P]\ket{u_{n,k}}$ survives (for GW bands, whose self-energy depends on frequency,
the cancellation holds by defining $H_{\rm dc}$ through the static quasiparticle Hamiltonian of the reference
calculation, Eq.~\eqref{eq:HQP} below). For the quasiparticle bands of the doped crystal it cancels $\Sigma_\HF[\delta P]$ as well; for
LDA bands the remainder is Eq.~\eqref{eq:dcLDA}. Where the cancellation is incomplete, the
interband matrix elements of $\Sigma_\HF-H_{\rm dc}$ also mix the bands and modify the
envelopes, which must then be re-diagonalized before projecting.
Since the Hartree-Fock
self-energy is linear in the density matrix,
we have
\begin{equation}
\Sigma_\HF[P]=\Sigma_\HF[P_{\rm ref}]+\Sigma_\HF[\delta P],
\label{eq:SigmaHFsplit}
\end{equation}
i.e.\ the mean field of the filled bands (their Hartree potential and the interband exchange
$\Sigma^{ib}$) plus that of the partially filled band (its Hartree potential and the intraband exchange
$\Sigma^{\HF}_n$ of Eq.~\eqref{eq:Sigmab}).

Thus, if cancellation is incomplete, we need to consider the interband exchange. The latter results from normal ordering the terms of Eq.~\eqref{eq:int1} with two
operators in band $n$ and two in a filled band $m$, the exchange contraction
$\langle c^\dagger_{m,k_2-q}c_{m,k_1}\rangle=\delta_{k_1,k_2-q}$ appears with a minus sign in
Eq.~\eqref{eq:wick}. Together with its mirror assignment, 
it yields
\begin{equation}
  \Sigma^{ib}_{\HF,n}(k)=-\sum_{m<n}\int_{\rm 1BZ}\frac{dk'}{2\pi}\,V(k'-k)\,|\braket{u_{n,k}}{u_{m,k'}}|^2.
  \label{eq:Sigmaib}
\end{equation}
For an interaction of range $\xi\gg\max\{a,\sqrt{g_n}\}$, the gradient expansion of
Sec.~\ref{sec:gradexp} gives $\Sigma^{ib}_{\HF,n}(k)\simeq-M_2\sum_{m<n}g^{nm}(k)$, i.e.\ the
$k$ dependence of the interband exchange, and hence its contribution to the asymmetry of the
reference band, is controlled by the interband-resolved metric.
For the quasiparticle bands of the undoped crystal used in Secs.~\ref{sec:model}--\ref{sec:ARS},
this contribution is already contained in the reference band structure, and we do not pursue it further.
In the case of a total-density interaction the Hartree contractions give a constant at
fixed particle number, canceled by the background charge; in tight-binding models their $G\neq0$
(intracell) part depends on $k$ through the orbital weights (see Sec.~\ref{sec:TB}). If the envelopes did not depend on $k$, the overlaps between different
bands would vanish and so would $\Sigma^{ib}$. In a two-band model, completeness gives
$|\braket{u_{n,k}}{u_{m,k'}}|^2=D^2_n(k,k')$, so the valence-band exchange is itself a
quantum-distance effect. For tight-binding models,
\begin{equation}
  \begin{split}
  \Sigma^{ib}_{\HF,n}(k)={}&-\sum_{m<n}\int_{\rm 1BZ}\frac{dk'}{2\pi}\sum_{\sigma\sigma'}V_{\sigma\sigma'}(k-k')\\
  &\times u^*_{n,\sigma}(k)u_{m,\sigma}(k')u^*_{m,\sigma'}(k')u_{n,\sigma'}(k).
  \end{split}
  \label{eq:SigmaibTB}
\end{equation}
Because the integral runs over the whole zone, $\Sigma^{ib}$ remains finite as $\rho_F\to0$ and,
when $\mathcal P$ and $\mathcal T$ are broken, is in general not symmetric in $k$.

\subsection{Types of input bands}
\begin{enumerate}
  \item \emph{Bare bands}, e.g.\ a tight-binding model with hand-chosen hoppings, or bands
  fitted to LDA/GGA. Neither the filled-band exchange nor the partially filled band mean field is contained.
  One must first construct the reference by adding $\Sigma^{ib}$ (or, for LDA, the
  correction~\eqref{eq:dcLDA} below), and then proceed as in Sec.~\ref{sec:HF}.
  \item \emph{Quasiparticle bands of the undoped insulator}, from hybrid functionals or GW
  calculations of the undoped crystal. They already contain the
  screened mean field of the filled bands, so $\Sigma^{ib}(k)$ must not be added. They do not contain
  the carriers' (electrons' or holes') own mean field, which must be added as in Sec.~\ref{sec:HF}: $E_n(k)=\epsilon_n(k)+\Sigma^{\HF}_n(k)$,
  with self-consistent Fermi points. This is the case treated in
  Secs.~\ref{sec:model}--\ref{sec:interaction} and, for the ARS chain, in Sec.~\ref{sec:ARS}.
  For GW bands, the self-energy $\Sigma^{GW}(k,\omega)$ depends on frequency and is not a one-body
  operator. However, the polarization of the undoped insulator contains only interband transitions.
  Thus ${\rm Im}\,\Sigma^{GW}$ vanishes and ${\rm Re}\,\Sigma^{GW}$ varies smoothly with $\omega$ for
  energies within the gap $\Delta$ of the band edge. In this window only the quasiparticle pole
  matters, and the GW bands are the eigenvalues of the static, Hermitian quasiparticle
  Hamiltonian~\cite{vanSchilfgaarde2006}
\begin{equation}
  H_{\rm QP}=H_0+\frac12\sum_{ij}\ket{\psi_i}\,{\rm Re}\: M_{ij}\bra{\psi_j},
  \label{eq:HQP}
\end{equation}
where $H_0$ is the one-body Hamiltonian from which the GW calculation starts, with its
exchange--correlation potential removed (e.g.\ $H_{\rm LDA}-V^{\rm LDA}_{xc}$), $\ket{\psi_i}$ and
$\epsilon_i$ are the quasiparticle states and energies, and ${\rm Re}$ denotes the Hermitian part of the matrix $M_{ij} = \big[\Sigma^{GW}(\epsilon_i)+\Sigma^{GW}(\epsilon_j)\big]_{ij}$. The eigenvectors of $H_{\rm QP}$ provide the envelopes $u_{n,k}$, and hence $g_n$ and $\Delta g$. Note that the
  self-energy must be evaluated at the quasiparticle energies. Setting $\omega=\mu$ would miss
  the factor $Z=[1-\partial_\omega{\rm Re}\,\Sigma^{GW}]^{-1}$ that renormalizes the velocities and
  curvatures. The carriers' Hartree-Fock self-energy and residual vertices are then added to $H_{\rm QP}$ as for quasiparticles of unit spectral weight. Since ${\rm Re}\,\Sigma^{GW}$ depends on frequency, a static self-energy added to it shifts the quasiparticle energies by $Z\Sigma^{\HF}_n(k)$ rather than by $\Sigma^{\HF}_n(k)$, and the exchange vertices acquire similar factors. We neglect them, which assumes $1-Z\ll1$. The neglected terms are of second order in $W$, because $1-Z=O(W)$, and charge conservation protects the long-wavelength density vertex, so that $g_2$ is not affected.
  Since the carriers are absent from the reference system, their dynamical screening is
  not contained in the GW bands. It is generated by the bosonized theory without double counting. However,
  two conditions must hold: The interaction of the low-energy theory must be the same
  interband-screened $W$ as in the GW calculation~\cite{Aryasetiawan2004} (see also the remarks
  below Eq.~\eqref{eq:dcLDA}), and all low-energy scales, namely the Fermi energy of the carriers
  and the plasmon energy at the cutoff, $\hbar v_s\Lambda_c$, must be small compared with $\Delta$.
  \item \emph{Quasiparticle bands of the doped crystal at the filling of interest}, from
  Hartree-Fock, hybrid-functional or GW calculations at that doping. They already contain the
  mean field of the filled bands and of the partially filled band, including the intraband exchange of the Fermi
  sea. No Hartree-Fock correction is needed: $E_n(k)$ is the given band, its Fermi points are where it
  crosses $\mu$ (Eq.~\eqref{eq:enrl} holds automatically), and its velocities already include
  $g_{4,\alpha}$. Only the residual vertices of Sec.~\ref{sec:vertex} must be added. Adding
  $\Sigma^{\HF}_n(k)$ on top would count the Fermi-sea exchange twice. GW bands at that doping,
  however, also contain the correlation (dynamically screened) part of the carriers' self-energy,
  which the bosonized theory generates again; strictly, only their Hartree-Fock part should be
  used.
\end{enumerate}
In all three cases the residual vertices ($g_2^{\eff}$ including $g_1$, $U_{0,\alpha}$ and the
cubic operators) are never contained in a band structure and must always be added.
Table~\ref{tab:dc} summarizes which terms must be added for each type of input bands.

\begin{table*}[t]
\caption{Interaction terms that must be added in the low-energy theory for each type of input band
structure.}
\label{tab:dc}
\renewcommand{\arraystretch}{1.2}
\begin{ruledtabular}
\begin{tabular}{llll}
\cell{4.4cm}{Term} & \cell{3.8cm}{Bare tight-binding or LDA/GGA bands} & \cell{4.4cm}{Quasiparticle bands of the undoped crystal (hybrid, GW)} & \cell{4.4cm}{Quasiparticle bands of the doped crystal (HF, hybrid or GW at that filling; see text)}\\
\hline
\cell{4.4cm}{Hartree, $q=0$} & \cell{3.8cm}{no (canceled by background)} & \cell{4.4cm}{no (canceled)} & \cell{4.4cm}{no (canceled)}\\
\cell{4.4cm}{Filled bands: Hartree $G\neq0$ and $\Sigma^{ib}$} & \cell{3.8cm}{yes (LDA: only non-local exchange, Eq.~\eqref{eq:dcLDA})} & \cell{4.4cm}{no (contained, screened)} & \cell{4.4cm}{no (contained)}\\
\cell{4.4cm}{Partially filled band: Hartree $G\neq0$ and $\Sigma_n^{\HF}$; self-consistent Fermi points} & \cell{3.8cm}{yes} & \cell{4.4cm}{yes (see Sec.~\ref{sec:HF})} & \cell{4.4cm}{no (contained)}\\
\cell{4.4cm}{Residual vertices: $g_2^{\eff}$ (incl.\ $g_1$), $U_{0,\alpha}$, cubic terms} & \cell{3.8cm}{yes} & \cell{4.4cm}{yes} & \cell{4.4cm}{yes}\\
\end{tabular}
\end{ruledtabular}
\end{table*}

The following remarks are in order: (i) the intraband exchange must enter exactly once. In the present scheme
the antisymmetrized intra-branch vertex vanishes at $q\to0$, so the whole $O(q^0)$ same-branch
coupling resides in the velocities $v_\alpha$. However, in textbook $g$-ology, one keeps the direct
$g_4=V(0)$, and therefore the Fock velocity correction should not be added separately or double counting will occur. (ii) The undoped crystal
is the natural reference because its band structure does not depend on the doping; using the
doped crystal requires a new band structure for each filling. For materials that are metallic at
neutrality, the state with the low-energy band empty is a computational reference. (iii) The Hartree potential of the carriers is a constant for a total-density
interaction, but in tight-binding models it depends on $k$ through the orbital weights
(see Sec.~\ref{sec:TB}); it belongs to $\Sigma_\HF[\delta P]$ and is treated together with
$\Sigma^{\HF}_n$.

\paragraph*{Bands fitted to  an LDA calculation:} LDA contains the Hartree potential exactly (for $\rho_{\rm ref}$)
but replaces exchange by a local potential. The interband term to add is the difference between
non-local exchange and the local surrogate,
\begin{equation}
  \Delta\Sigma^{ib}(k)=\Sigma^{\rm NL}_x[P_{\rm ref};W](k)-\bra{u_k}v^{\rm LDA}_{xc}[\rho_{\rm ref}]\ket{u_k},
  \label{eq:dcLDA}
\end{equation}
the analogue of the DFT$+U$ double-counting correction. A local potential projected onto a band
depends on $k$ only through orbital weights, never through quantum distances. In practice, $W$
should include screening by remote bands and the environment but not by the carriers; non-local
exchange also renormalizes $g$ and $\Delta g$ (re-diagonalize before projecting if it is not
small); and if LDA was run at the doped filling, the carriers' local exchange--correlation must be
subtracted too.

\paragraph*{Example:}   Section~\ref{sec:ARS} treats the bands of the ARS chain
 as those of the undoped chain (case 2). If we treat them instead as quasiparticle bands of the
doped chain (case 3), they should not receive any Hartree-Fock correction: the Fermi points would be
those of the reference band and $\Delta v=\Delta v^{(0)}$, which vanishes for model A. On the other
hand, if we treat them as bare bands (case 1), they would also require the interband self-energy
$\Sigma^{ib}$. For $v\ll u$ its antisymmetric part is, to leading order, proportional to
the band velocity, i.e.\ a rigid displacement of the conduction band in momentum, which the
self-consistent Fermi points absorb.

%=====================================================================
\section{Summary and outlook}\label{sec:summary}
%=====================================================================

Quantum geometry enters the bosonized theory of a 1D band only through the form factors of the
projected density. The Berry connection relates band coordinates to positions and can be
removed by a Wilson-line (Wannier) dressing; the physical data are the metric, its gradient,
quantum distances, and the Pancharatnam and Zak phases. Projecting a density--density interaction
onto a band with non-trivial geometry produces a general momentum-conserving interaction. Its
antisymmetrization and normal ordering with respect to the carriers' Fermi sea yields the
Hartree-Fock self-energy that corrects the dispersion and a residual interaction vertex. When $\mathcal P$ and $\mathcal T$ are broken, the
Hartree-Fock dispersion is asymmetric in general, and its Fermi points are fixed by the density and by the
absence of a ground-state current. This condition determines them non-perturbatively, and bosonization must be
then carried out around two inequivalent Fermi points. The Fermi-sea exchange makes
$g_{4,\alpha}\neq g_2^{\eff}$.
With a consistent bookkeeping of $g_1$, the phase stiffness $v_J=\tilde v$ and the splitting $\Delta\omega$
are independent of $g_1$, which only enters $v_N$. The nonreciprocal splitting is the sum of the
velocity asymmetry of the Hartree-Fock band at its Fermi points and an $O(q^3)$ term that contains the quantum-metric dipole (QMD) term and the asymmetry of the cubic band dispersion, and
geometry makes the cubic boson operators chirality dependent. For the ARS chain, with its tight-binding bands read as those of the undoped chain (see Sec.~\ref{sec:dc}),
the Hartree-Fock self-energy
creates a velocity asymmetry even for a symmetric reference band, which dominates the QMD term at
long wavelengths for short-range interactions.  This includes the contact interaction of Ref.~\cite{ARS}. 
For interactions that are smooth on the scale of $a$ and $Q_B^{-1}$, it is suppressed by the range of the interaction (see Sec.~\ref{sec:gradexp}).
For the long-range Coulomb interaction, the QMD term is only logarithmically enhanced relative to the other $O(q^3)$ terms.
Therefore, 
in general the QMD contribution is not easily separated from other corrections, chiefly the $O(q)$ term $\Delta v$ and the one-loop corrections from cubic and higher-order operators, which are parametrically small only in the stiff-plasmon regime.

The predictions of this work can be tested with the infrared nano-imaging techniques that have
been used to observe Luttinger-liquid plasmons in single-walled carbon nanotubes~\cite{Shi2015,Wang2020}. In these
experiments, the tip of a scattering-type near-field microscope launches plasmons in an
individual nanotube, and their wavelength and quality factor are extracted from the interference
pattern formed by the plasmons reflected at the nanotube ends~\cite{Shi2015}. Electrostatic
gating, moreover, allows the carrier density to be tuned continuously. This has been used to
show that the plasmon velocity and damping of semiconducting nanotubes follow nonlinear
Tomonaga-Luttinger-liquid theory, i.e.\ that the band curvature, which enters through cubic boson
operators like those of Sec.~\ref{sec:ARS-cubic}, controls the plasmon lifetime~\cite{Wang2020}. Resolving the velocities $v_\pm=v_s\pm\frac12\Delta v$ of the plasmons propagating in opposite directions, and their quality factors, which the chirality-dependent cubic operators make direction dependent, requires a one-way geometry, e.g.\ plasmons launched by a metal antenna~\cite{AlonsoGonzalez2014}, an edge or a defect and imaged on both sides of the launcher, or detection at a point other than the launching one. Such a geometry has been used to measure the current-induced nonreciprocity of graphene plasmons~\cite{Dong2021,Zhao2021}. Varying the excitation frequency would separate the $O(q)$ exchange tilt from the $O(q^3)$ terms in Eq.~\eqref{eq:dw}. Varying the carrier density by gating would change $k_{F,\alpha}$, and with it $\Delta v$, $\Delta g$, $g_2^{\eff}$ and $K$.
Finally, a metallic gate close to the wire would cut off the long-range part of the interaction.
Since $\Delta v$ and $\Delta\tilde\gamma$ depend only weakly on the distance $D$ to the gate for
$k_FD\gg1$, whereas the QMD term grows as $\ln D$ [Eq.~\eqref{eq:dlnD}], comparing the $O(q^3)$
splitting at different gate distances 
would, in principle, isolate the QMD contribution, provided the $O(q^3)$ splitting exceeds the curvature linewidth for $|q|D\lesssim1$, which requires the strongly interacting regime $K\ll1$ (see Sec.~\ref{sec:NRPlasmon}).

Let us also mention a number of open problems regarding the  approach to the $\mathcal P$-  and $\mathcal T$-breaking chain introduced in Ref.~\cite{ARS} and studied using bosonization here:
\begin{enumerate}
  \item \emph{Scheme dependence:} Which self-energies must be added depends on the input band
  structure (see Sec.~\ref{sec:dc}); for bare bands, the interband exchange contributes to the
  asymmetry of the reference dispersion and must be fixed per model.
  \item \emph{Correction to the orbitals:} We kept the band envelopes of the reference state.
  The carriers' Hartree–Fock mean field $\Sigma_{\rm HF}[\delta P]$ also has interband matrix elements, which mix the bands.  This changes the quasiparticle energies only at second order in the
  interaction, but modifies the spinors, and hence the geometric quantities at the Fermi points,
  already at first order.
  \item \emph{Reference state:} Throughout, we have assumed a uniform undoped reference state. For
  spin-polarized electrons there is no on-site repulsion, and a sufficiently strong short-range
  interaction can drive the undoped chain towards sublattice charge order, which would make the
  spinors non-equatorial. The determination of the critical value of the interaction strength at which   the transition occurs should be accessible to density-matrix renormalization group  (DMRG) calculations.  In addition, for sufficiently strong
  interactions the self-consistent Fermi sea could break into several intervals, requiring a   multi-branch bosonization.
  \item \emph{Plasmon lifetime and one-loop corrections:} The cubic operators of Sec.~\ref{sec:ARS-cubic} determine the
  nonreciprocal damping of the plasmon and, at $O(q^3)$, compete with the QMD term unless $v_s\gg v_\alpha$  [Eq.~\eqref{eq:oneloop}]. Their one-loop analysis will be reported elsewhere~\cite{unpub}.
\end{enumerate}

\acknowledgments 
Discussions with  T. Giamarchi are gratefully acknowledged.
This work is supported by the Spanish MCIN/AEI/10.13039/501100011033 through Grant No. PID2023-148225NB-C32 (SUNRISE).
The author used Claude Opus 5.5  for code development, checking analytical calculations, and manuscript revision. The author retains full responsibility for this
work.

\appendix

%=====================================================================
\section{Exact projected density algebra}\label{app:algebra}
%=====================================================================

In order to better understand  the band-geometric corrections to the Kac-Moody commutator, let us evaluate the commutator of the band-projected density operator, i.e. 
$[\bar\rho_n(q),\bar\rho_n(q')]$. Recalling that
$\bar\rho_n(q)=\sum_k\cF_q(k)c^\dagger_{n,k+q}c_{n,k}$ and using
$[c^\dagger_ac_b,c^\dagger_cc_d]=\delta_{bc}c^\dagger_ac_d-\delta_{ad}c^\dagger_cc_b$,
we obtain:
\begin{equation} [\bar\rho_n(q),\bar\rho_n(q')]=\sum_kW(k;q,q')\,c^\dagger_{n,k+q+q'}c_{n,k},
  \label{eq:A1}
\end{equation}
where the function $W(k;q,q^{\prime})$
is the difference of two Bargmann invariants~\cite{zhang2026} given by the expression:
\begin{equation}
  W(k;q,q')=\cF_q(k+q')\cF_{q'}(k)-\cF_{q'}(k+q)\cF_q(k).
\end{equation}
Had we considered the physical density operator $\rho_{\rm phys}(q)$ instead, we would have obtained $W = 0$ because the Bloch waves form a complete basis set and, therefore at every $k$ point in the 1BZ we have $\sum_m\ket{u_{m,k}}\bra{u_{m,k}}=1$,
i.e. the identity operator.
For the projected density operator, $\bar\rho_n$, the identity operator is replaced by a rank-one projector operator, $\ket{u_{n,k}}\bra{u_{n,k}}$.

The above algebra, Eq.~\eqref{eq:A1},  is the  1D
analogue of the Girvin--MacDonald--Platzman algebra~\cite{GMP}. Normal ordering the right hand-side using
$c^\dagger_{k+q+q'}c_k=n_0(k)\delta_{q+q',0}+\no{c^\dagger_{k+q+q'}c_k}$ splits Eq.~\eqref{eq:A1}
into a c-number part equal to $S(q)\delta_{q+q',0}$ (see below) and a normal-ordered operator part. Regarding the c-number part,  notice that for $q'=-q$ (as required by the Kronecker delta),
$W(k;q,-q)=F(k,-q)-F(k,q)$, which is manifestly gauge invariant.  Shifting $k\to k+q$ in the first
term yields
\begin{equation}
  S(q)=\sum_k|\cF_q(k)|^2\big[n_0(k+q)-n_0(k)\big].
\end{equation}
States deep inside the Fermi sea do not contribute to $S(q)$.  The non-vanishing contributions stem from states near  shells of width $\propto q$ near the Fermi points. Thus, projecting around the latter, we obtain for $q>0$ (with $k=k_{F,\alpha}+p$):
\begin{equation}
  \begin{split}
  [\bar\rho_{n,\alpha}(q),\bar\rho_{n,\beta}(-q')]_c={}&-\eta_\alpha L\,\delta_{\alpha\beta}\delta_{qq'}\\
  &\times\int_{-q}^0\frac{dp}{2\pi}F(k_{F,\alpha}+p,q),
  \end{split}
\end{equation}
where $[\dots]_c$ is the c-number part. With the mid-point variable $w=p+q/2$ the linear term
$w(\partial_kg)_\alpha$ integrates to zero, and
\begin{equation}
  [\bar\rho_{n,\alpha}(q),\bar\rho_{n,\beta}(-q')]_c=-\eta_\alpha\frac{qL}{2\pi}\delta_{\alpha\beta}\delta_{qq'}
  \big[1-g_\alpha q^2+O(q^4)\big].
  \label{eq:KMgeo}
\end{equation}
Here $\bar\rho_{n,\alpha}(q)$ is labelled by the physical transfer $q$, whereas $J_\alpha(q)$ in
Eq.~\eqref{eq:KM} carries the chiral momentum $\eta_\alpha q$; this accounts for the factor
$\eta_\alpha$.
The operator part depends on the three-point Bargmann invariants~\cite{zhang2026}. Writing
$\log\cF_q(k)=\sum_na_n(k)q^n$, the Berry-connection terms cancel between the two products in $W(k;q,q^{\prime})$ and we obtain
\begin{equation}
W(k;q,q')=-\tfrac12\,\partial_kg(\bar k)\,qq'(q-q')+O(q^4),
  \label{eq:Wcubic}
\end{equation}
where $\bar k=k+(q+q')/2$ is the middle point. At $q'=-q$ this gives $W=+(\partial_kg)q^3$, consistent with $F(k,-q)-F(k,q)$ and
Eq.~\eqref{eq:fidelity}. Expanded at $k=k_{F,\alpha}+\eta_\alpha p$,
$W=(\partial_kg)_\alpha q^3+\eta_\alpha(\partial^2_kg)_\alpha pq^3+O(q^5)$, which generates operator
corrections proportional to the zero-mode charge $N_\alpha$ and to the chiral momentum
$\sum_pp\no{\psi^\dagger_\alpha(p)\psi_\alpha(p)}=\pi\int dx\no{J_\alpha^2}$. 
Because there is no Berry curvature, there is no $O(qq')$ term like for 2D Chern bands. Hence, 
the $U(1)$ Kac-Moody structure survives, with corrections that are irrelevant in the renormalization-group sense. The renormalized Schwinger
term~\eqref{eq:KMgeo} appears for the band-projected density $\bar\rho_n$. On the other hand, the dynamical variables $J_\alpha$ (dressed) obey
the canonical Kac-Moody algebra~\eqref{eq:KM}, with all geometry-dependent terms contained in the form factors~\eqref{eq:Ftilde}. It is important not to mix the two in order to avoid counting the metric twice. Hence the importance of working within the framework of the auxiliary Luttinger model, once the modified bosonization rules have been applied.  

\section{Point-splitting identities}\label{app:pointsplit}
%=====================================================================

Expanding the Hartree-Fock dispersion as $E_n(k_{F,\alpha}+\eta_\alpha p)-\mu=\hbar v_\alpha p+\hbar^2p^2/2m_\alpha+\hbar\gamma_\alpha p^3/6 + O(p^4)$, where $\hbar\gamma_\alpha=\eta_\alpha\partial_k^3 E_n|_{k_{F,\alpha}}$, and taking into account that there is  no term linear in the zero modes $N$ and $J$ [Eq.~\eqref{eq:enrl}], the kinetic energy is
\begin{align}
  H_{\rm qp}=\sum_\alpha\int dx &\Big[\hbar v_\alpha\no{\psi^\dagger_\alpha(-i\eta_\alpha\partial_x)\psi_\alpha}\nonumber\\
  &+\frac{\hbar^2}{2m_\alpha}\no{\psi^\dagger_\alpha(-\partial_x^2)\psi_\alpha}\nonumber\\
  &+\frac{\hbar\gamma_\alpha}{6}\no{\psi^\dagger_\alpha(i\eta_\alpha\partial_x^3)\psi_\alpha}\Big].
\end{align}
For the symmetric point-split bilinear
$O_\alpha(x;\epsilon)=\psi^\dagger_\alpha(x-\epsilon/2)\psi_\alpha(x+\epsilon/2)$, expanding in
$\epsilon$ and integrating by parts (i.e.\ up to total derivatives) gives
$\no{O_\alpha}=\no{\psi^\dagger_\alpha\psi_\alpha}+\epsilon\no{\psi^\dagger_\alpha\partial_x\psi_\alpha}
+\frac{\epsilon^2}2\no{\psi^\dagger_\alpha\partial^2_x\psi_\alpha}
+\frac{\epsilon^3}6\no{\psi^\dagger_\alpha\partial^3_x\psi_\alpha}+O(\epsilon^4)$. On the bosonic side,
with Eq.~\eqref{eq:bosonization} and
$\bra D\psi^\dagger_\alpha(x-\epsilon/2)\psi_\alpha(x+\epsilon/2)\ket D=\frac{-i\eta_\alpha}{2\pi(\epsilon-i\eta_\alpha a_0)}$,
\begin{equation}
  \no{O_\alpha(x;\epsilon)}=\frac{-i\eta_\alpha}{2\pi\epsilon}\no{e^{i\eta_\alpha[\phi_\alpha(x+\epsilon/2)-\phi_\alpha(x-\epsilon/2)]}-1}.
\end{equation}
Expanding $\phi_\alpha(x+\frac\epsilon2)-\phi_\alpha(x-\frac\epsilon2)=2\pi(\epsilon J_\alpha+\frac{\epsilon^3}{24}\partial_x^2J_\alpha)+O(\epsilon^5)$ leads to the result
\begin{equation}
  \begin{split}
  \no{O_\alpha}={}&J_\alpha+i\pi\eta_\alpha\epsilon\no{J_\alpha^2}
  -\frac{\epsilon^2}2\Big(\frac{4\pi^2}3\no{J_\alpha^3}-\frac1{12}\partial_x^2J_\alpha\Big)\\
  &-\frac{i\eta_\alpha\epsilon^3}6\Big(2\pi^3\no{J_\alpha^4}-\frac\pi2\no{J_\alpha\partial_x^2J_\alpha}\Big)+O(\epsilon^4).
  \end{split}
  \label{eq:Osplit}
\end{equation}
Comparing term by term, up to total derivatives,
\begin{align}
  \no{\psi^\dagger_\alpha(-i\eta_\alpha\partial_x)\psi_\alpha}&=\pi\no{J_\alpha^2}\, =\frac1{4\pi}\no{(\partial_x\phi_\alpha)^2},\\
  \no{\psi^\dagger_\alpha(-\partial_x^2)\psi_\alpha}& =\frac{4\pi^2}3\no{J_\alpha^3}-\frac1{12}\partial_x^2J_\alpha ,\\  \no{\psi^\dagger_\alpha(i\eta_\alpha\partial_x^3)\psi_\alpha}&= 2\pi^3\no{J_\alpha^4}-\frac\pi2\no{J_\alpha\partial_x^2J_\alpha} ,
\end{align}
to $O(\epsilon^4)$.
Integrating over $x$, using $\int dx \, \partial_x^2J_\alpha=0$ and integrating by parts $\int dx\,\no{J_\alpha\partial_x^2J_\alpha}=-\int dx\,\no{(\partial_xJ_\alpha)^2}$, yields Eq.~\eqref{eq:Hkin}, whose $\gamma_\alpha$ terms are
\begin{equation}
  \delta H_{\rm qp}^{(\gamma)}=\sum_\alpha\int dx\Big[\frac{\pi\hbar\gamma_\alpha}{12}\no{(\partial_xJ_\alpha)^2}
  +\frac{\pi^3\hbar\gamma_\alpha}{3}\no{J_\alpha^4}\Big].
  \label{eq:Hgamma}
\end{equation}
The  term quadratic in $J_{\alpha}$  adds an $O(q^2)$ correction of the form $\delta M_{\alpha\alpha}(q)=\frac{\pi\hbar\gamma_\alpha}{6}q^2$ to the diagonal of $M(q)$ in Eq.~\eqref{eq:M}.

\paragraph{Momentum-weighted currents:} Eq.~\eqref{eq:Osplit} also determines exactly, i.e.\ without
integrating by parts, the momentum-weighted currents $J^{(m)}_\alpha$ used in
Sec.~\ref{sec:interaction}. In momentum space, the symmetric splitting attaches the phase
$e^{i\eta_\alpha\epsilon p}$ to each bilinear, $p$ being the mid-point momentum of the
particle--hole pair, so that
\begin{align}
  \int dx\,e^{i\eta_\alpha qx}\no{O_\alpha(x;\epsilon)}
  &=\sum_p e^{i\eta_\alpha\epsilon p}\no{\psi^\dagger_\alpha(p+\tfrac q2)\psi_\alpha(p-\tfrac q2)}\nonumber\\
  &=\sum_{m\geq0}\frac{(i\eta_\alpha\epsilon)^m}{m!}\,J^{(m)}_\alpha(q).
\end{align}
Comparing with Eq.~\eqref{eq:Osplit} order by order in $\epsilon$ yields $J^{(1)}_\alpha(q)=\pi\int dx\,e^{i\eta_\alpha qx}\no{J^2_\alpha(x)}$ and
\begin{equation}
  J^{(2)}_\alpha(q)=\frac{4\pi^2}{3}\int dx\,e^{i\eta_\alpha qx}\no{J^3_\alpha(x)}+\frac{q^2}{12}\,J_\alpha(q).
  \label{eq:J2lin}
\end{equation}
Unlike $J^{(1)}_\alpha$, $J^{(2)}_\alpha$ contains a term linear in the currents. Its coefficient is
the mean square of the mid-point momentum of a particle--hole pair with transfer $q$, which is
uniformly distributed in $(-q/2,q/2)$, i.e.\ $\langle p^2\rangle=q^2/12$. The same kinematics yields
the factor $\frac1{12}$ in Eq.~\eqref{eq:Hgamma}.

This term has the following consequences for the theory at the Gaussian level. Owing to Eq.~\eqref{eq:J2lin}, the $(p_1-p_2)^2$ terms
of the intra-branch vertex, Eq.~\eqref{eq:Gammaaa}, are not purely quartic. Writing
$\Gamma_{\alpha\alpha}(p_1,p_2;q)=\mathcal{A}_\alpha\big[(p_1-p_2)^2-q^2\big]+\ldots$, where
$\mathcal{A}_\alpha=V(0)g_\alpha-\frac12V''(0)$ for a total-density interaction [cf.\ Eq.~\eqref{eq:U0}], the
terms $\mathcal{A}_\alpha(p_1^2+p_2^2)$ of the intra-branch Hamiltonian $H_{\alpha\alpha}$ of
Sec.~\ref{sec:interaction} contain $J^{(2)}_\alpha J_\alpha$, 
whose linear part [which multiplies $J_\alpha(-\eta_\alpha q)$
and is therefore quadratic in the currents] adds $\frac16 \mathcal{A}_\alpha q^2$ to $M_{\alpha\alpha}(q)$. 
On the other hand, the Fermi-surface boundary term of
$\partial_k\Sigma^{\HF}_n(k)$ at the same Fermi point [cf.\ Eq.~\eqref{eq:g4split}] contributes
$-\frac{1}{2\pi}\partial_p^2\Gamma_n(k_{F,\alpha}+p,k_{F,\alpha};0)|_{p=0}=-\mathcal{A}_\alpha/\pi$ to
$\hbar\gamma_\alpha$, i.e.\ $-\frac16\mathcal{A}_\alpha q^2$ to $\delta M_{\alpha\alpha}(q)$. These  two
terms must cancel each other because the exchange with the states at the same Fermi point is already contained in
the residual vertex, and it must not be counted again through the curvature of the Hartree-Fock
dispersion. This cancellation holds without expanding $V$, and therefore also for the Coulomb interaction (see Sec.~\ref{sec:Coulomb}).  Thus, the cubic dispersion enters $M(q)$ only through $\tilde\gamma_\alpha$ of
Eq.~\eqref{eq:gammatilde}, which shifts $[M_{RR}(q)-M_{LL}(q)]/2\pi\hbar$ by
$\frac{1}{12}(\tilde\gamma_R-\tilde\gamma_L)q^2$ and $\Delta\omega(q)$ by
$\frac{1}{12}(\tilde\gamma_R-\tilde\gamma_L)q^3$. We can check this  for a geometrically trivial band with
linear dispersion, for which $\hbar\gamma_\alpha=V''(0)/2\pi$ comes entirely from the boundary
term,  so that $\tilde\gamma_\alpha=0$, and $M_{\alpha\alpha}(q)=2\pi\hbar v^{(0)}_\alpha+V(q)$ (up to
backscattering). The latter is the exact result for chiral fermions with a density--density interaction~\cite{GNT,Giamarchi}.

\bibliography{references}

@article{Haldane,
doi = {10.1088/0022-3719/14/19/010},
url = {https://doi.org/10.1088/0022-3719/14/19/010},
year = {1981},
month = {jul},
publisher = {},
volume = {14},
number = {19},
pages = {2585},
author = {F D M Haldane},
title = {{``Luttinger liquid theory''} of one-dimensional quantum fluids. {I}. {Properties} of the {Luttinger} model and their extension to the general {1D} interacting spinless {Fermi} gas},
journal = {J. Phys. C: Solid State Phys.}
}

@book{GNT,
  author    = {Gogolin, A. O. and Nersesyan, A. A. and Tsvelik, A. M.},
  title     = {Bosonization and Strongly Correlated Systems},
  publisher = {Cambridge University Press},
  address   = {Cambridge},
  year      = {1999}
}

@book{Giamarchi,
  author    = {Giamarchi, T.},
  title     = {Quantum Physics in One Dimension},
  publisher = {Oxford University Press},
  address   = {Oxford},
  year      = {2003}
}

@article{Pereira2006,
  title = {Dynamical Spin Structure Factor for the Anisotropic Spin-$1/2$ {Heisenberg} Chain},
  author = {Pereira, R. G. and Sirker, J. and Caux, J.-S. and Hagemans, R. and Maillet, J. M. and White, S. R. and Affleck, I.},
  journal = {Phys. Rev. Lett.},
  volume = {96},
  issue = {25},
  pages = {257202},
  numpages = {4},
  year = {2006},
  month = {Jun},
  publisher = {American Physical Society},
  doi = {10.1103/PhysRevLett.96.257202},
  url = {https://link.aps.org/doi/10.1103/PhysRevLett.96.257202}
}

@article{Sirker2008,
  author        = {Sirker, J. and Pereira, R. G. and Caux, J.-S. and Hagemans, R. and Maillet, J. M. and White, S. R. and Affleck, I.},
  title         = {Boson decay and the dynamical structure factor for the {XXZ} chain at finite magnetic field},
  journal       = {Physica B},
  volume        = {403},
  doi           = {10.1016/j.physb.2007.10.304},
  pages         = {1520},
  year          = {2008},
  eprint        = {0705.3312},
  archivePrefix = {arXiv},
  url           = {https://arxiv.org/abs/0705.3312}
}

@article{ARS,
  author  = {Arora, A. and Rudner, M. S. and Song, J. C. W.},
  journal = {Nano Lett.},
  title = {Quantum Plasmonic Nonreciprocity in Parity-Violating Magnets},
  volume  = {22},
  pages   = {9351},
  year    = {2022}
}

@article{Solyom,
  author  = {S{\'o}lyom, J.},
  title = {The {Fermi} gas model of one-dimensional conductors},
  journal = {Adv. Phys.},
  volume  = {28},
  pages   = {201},
  year    = {1979}
}

@article{Zak,
  title = {{Berry's} phase for energy bands in solids},
  author = {Zak, J.},
  journal = {Phys. Rev. Lett.},
  volume = {62},
  issue = {23},
  pages = {2747--2750},
  numpages = {0},
  year = {1989},
  month = {Jun},
  publisher = {American Physical Society},
  doi = {10.1103/PhysRevLett.62.2747},
  url = {https://link.aps.org/doi/10.1103/PhysRevLett.62.2747}
}

@article{MarzariRMP,
  title = {Maximally localized {Wannier} functions: Theory and applications},
  author = {Marzari, Nicola and Mostofi, Arash A. and Yates, Jonathan R. and Souza, Ivo and Vanderbilt, David},
  journal = {Rev. Mod. Phys.},
  volume = {84},
  issue = {4},
  pages = {1419--1475},
  numpages = {0},
  year = {2012},
  month = {Oct},
  publisher = {American Physical Society},
  doi = {10.1103/RevModPhys.84.1419},
  url = {https://link.aps.org/doi/10.1103/RevModPhys.84.1419}
}

@article{GMP,
  title = {Magneto-roton theory of collective excitations in the fractional quantum {Hall} effect},
  author = {Girvin, S. M. and MacDonald, A. H. and Platzman, P. M.},
  journal = {Phys. Rev. B},
  volume = {33},
  issue = {4},
  pages = {2481--2494},
  numpages = {0},
  year = {1986},
  month = {Feb},
  publisher = {American Physical Society},
  doi = {10.1103/PhysRevB.33.2481},
  url = {https://link.aps.org/doi/10.1103/PhysRevB.33.2481}
}

@article{KBF,
  title = {{Coulomb} Interactions and Mesoscopic Effects in Carbon Nanotubes},
  author = {Kane, Charles and Balents, Leon and Fisher, Matthew P. A.},
  journal = {Phys. Rev. Lett.},
  volume = {79},
  issue = {25},
  pages = {5086--5089},
  numpages = {0},
  year = {1997},
  month = {Dec},
  publisher = {American Physical Society},
  doi = {10.1103/PhysRevLett.79.5086},
  url = {https://link.aps.org/doi/10.1103/PhysRevLett.79.5086}
}

@article{LapaHughes,
  title = {Semiclassical wave packet dynamics in nonuniform electric fields},
  author = {Lapa, Matthew F. and Hughes, Taylor L.},
  journal = {Phys. Rev. B},
  volume = {99},
  issue = {12},
  pages = {121111(R)},
  numpages = {5},
  year = {2019},
  month = {Mar},
  publisher = {American Physical Society},
  doi = {10.1103/PhysRevB.99.121111},
  url = {https://link.aps.org/doi/10.1103/PhysRevB.99.121111}
}

@article{Abouelkomsan,
  title = {Quantum metric induced phases in {Moir\'e} materials},
  author = {Abouelkomsan, Ahmed and Yang, Kang and Bergholtz, Emil J.},
  journal = {Phys. Rev. Res.},
  volume = {5},
  issue = {1},
  pages = {L012015},
  numpages = {8},
  year = {2023},
  month = {Feb},
  publisher = {American Physical Society},
  doi = {10.1103/PhysRevResearch.5.L012015},
  url = {https://link.aps.org/doi/10.1103/PhysRevResearch.5.L012015}
}

@article{Wu,
  title = {Quantum-metric-induced quantum {Hall} conductance inversion and reentrant transition in fractional {Chern} insulators},
  author = {Wu, Ang-Kun and Sarkar, Siddhartha and Wan, Xiaohan and Sun, Kai and Lin, Shi-Zeng},
  journal = {Phys. Rev. Res.},
  volume = {6},
  issue = {3},
  pages = {L032063},
  numpages = {7},
  year = {2024},
  month = {Sep},
  publisher = {American Physical Society},
  doi = {10.1103/PhysRevResearch.6.L032063},
  url = {https://link.aps.org/doi/10.1103/PhysRevResearch.6.L032063}
}

@article{Salerno,
  title = {Drude weight and the many-body quantum metric in one-dimensional {Bose} systems},
  author = {Salerno, G. and Ozawa, T. and T{\"o}rm{\"a}, P.},
  journal = {Phys. Rev. B},
  volume = {108},
  issue = {14},
  pages = {L140503},
  numpages = {6},
  year = {2023},
  month = {Oct},
  publisher = {American Physical Society},
  doi = {10.1103/PhysRevB.108.L140503},
  url = {https://link.aps.org/doi/10.1103/PhysRevB.108.L140503}
}

@article{Herzog,
  title = {Superfluid Weight Bounds from Symmetry and Quantum Geometry in Flat Bands},
  author = {Herzog-Arbeitman, Jonah and Peri, Valerio and Schindler, Frank and Huber, Sebastian D. and Bernevig, B. Andrei},
  journal = {Phys. Rev. Lett.},
  volume = {128},
  issue = {8},
  pages = {087002},
  numpages = {8},
  year = {2022},
  month = {Feb},
  publisher = {American Physical Society},
  doi = {10.1103/PhysRevLett.128.087002},
  url = {https://link.aps.org/doi/10.1103/PhysRevLett.128.087002}
}

@book{AGD,
  author    = {Abrikosov, A. A. and Gor'kov, L. P. and Dzyaloshinski, I. E.},
  title     = {Methods of Quantum Field Theory in Statistical Mechanics},
  publisher = {Prentice-Hall, Inc.},
  address   = {New Jersey},
  year      = {1963}
}

@article{Fogedby1978,
  author  = {Fogedby, H. C.},
  title   = {Correlation functions for the {Heisenberg-Ising} chain at {$T = 0$}},
  journal = {J. Phys. C: Solid State Phys.},
  volume  = {11},
  pages   = {4767},
  year    = {1978}
}

@article{Fowler1980,
  author  = {Fowler, M.},
  title   = {Bosonisation, cut-offs and the spin wave velocity for the {Heisenberg-Ising} chain},
  journal = {J. Phys. C: Solid State Phys.},
  volume  = {13},
  pages   = {1459},
  year    = {1980}
}

@article{Haldane1982,
  author  = {Haldane, F. D. M.},
  title   = {Spontaneous dimerization in the {$S=\tfrac{1}{2}$} {Heisenberg} antiferromagnetic chain with competing interactions},
  journal = {Phys. Rev. B},
  volume  = {25},
  pages   = {4925},
  year    = {1982}
}

@article{Bohm,
  author  = {Bohm, D.},
  title   = {Note on a theorem of {Bloch} concerning possible causes of superconductivity},
  journal = {Phys. Rev.},
  volume  = {75},
  pages   = {502},
  year    = {1949}
}

@article{WatanabeBloch,
  author  = {Watanabe, H.},
  title   = {A proof of the {Bloch} theorem for lattice models},
  journal = {J. Stat. Phys.},
  volume  = {177},
  pages   = {717},
  year    = {2019}
}

@article{Kohn1964,
  author  = {Kohn, W.},
  title   = {Theory of the insulating state},
  journal = {Phys. Rev.},
  volume  = {133},
  pages   = {A171},
  year    = {1964}
}

@misc{zhang2026,
      title={A Survey of {Bargmann} Invariants: Geometric Foundations and Applications}, 
      author={Lin Zhang and Bing Xie},
      year={2026},
      eprint={2601.01858},
      archivePrefix={arXiv},
      primaryClass={quant-ph},
      url={https://arxiv.org/abs/2601.01858}, 
}

@book{Mahan2000,
  address = {New York},
  author = {Mahan, G. D.},
  comment = {Referencia general, ferro-AF Hubbard},
  publisher = {Plenum},
  title = {Many Particle Physics, Third Edition},
  year = 2000
}

@article{Schulz1993,
  title = {{Wigner} crystal in one dimension},
  author = {Schulz, H. J.},
  journal = {Phys. Rev. Lett.},
  volume = {71},
  issue = {12},
  pages = {1864--1867},
  numpages = {0},
  year = {1993},
  month = {Sep},
  publisher = {American Physical Society},
  doi = {10.1103/PhysRevLett.71.1864},
  url = {https://link.aps.org/doi/10.1103/PhysRevLett.71.1864}
}

@article{imambekov2009,
  title={Universal theory of nonlinear {Luttinger} liquids},
  author={Imambekov, Adilet and Glazman, Leonid I},
  journal={Science},
  volume={323},
  number={5911},
  pages={228--231},
  year={2009},
  publisher={American Association for the Advancement of Science}
}

@article{ISG,
  title = {One-dimensional quantum liquids: Beyond the {Luttinger} liquid paradigm},
  author = {Imambekov, Adilet and Schmidt, Thomas L. and Glazman, Leonid I.},
  journal = {Rev. Mod. Phys.},
  volume = {84},
  issue = {3},
  pages = {1253--1306},
  numpages = {0},
  year = {2012},
  month = {Sep},
  publisher = {American Physical Society},
  doi = {10.1103/RevModPhys.84.1253},
  url = {https://link.aps.org/doi/10.1103/RevModPhys.84.1253}
}

@misc{unpub, 
      title= {to be published},
      author={Cazalilla, Miguel A.},
      year={2026},
}

@misc{cheng2013,
      title={Quantum Geometric Tensor ({Fubini-Study} Metric) in Simple Quantum System: A pedagogical Introduction}, 
      author={Ran Cheng},
      year={2013},
      eprint={1012.1337},
      archivePrefix={arXiv},
      primaryClass={quant-ph},
      url={https://arxiv.org/abs/1012.1337}, 
}

@article{Zak1982,
  title = {Band Center---A Conserved Quantity in Solids},
  author = {Zak, J.},
  journal = {Phys. Rev. Lett.},
  volume = {48},
  issue = {5},
  pages = {359--362},
  numpages = {0},
  year = {1982},
  month = {Feb},
  publisher = {American Physical Society},
  doi = {10.1103/PhysRevLett.48.359},
  url = {https://link.aps.org/doi/10.1103/PhysRevLett.48.359}
}

@article{Park2026,
  title = {Quantum geometry from the {Moyal} product: Quantum kinetic equation and nonlinear response},
  author = {Park, Takamori and Huang, Xiaoyang and Savary, Lucile and Balents, Leon},
  journal = {Phys. Rev. B},
  volume = {113},
  issue = {4},
  pages = {045146},
  numpages = {29},
  year = {2026},
  month = {Jan},
  publisher = {American Physical Society},
  doi = {10.1103/x9pk-lb4x},
  url = {https://link.aps.org/doi/10.1103/x9pk-lb4x}
}

@misc{JiYang,
      title={Quantum metric induced hole dispersion and emergent particle-hole symmetry in topological flat bands}, 
      author={Guangyue Ji and Bo Yang},
      year={2024},
      eprint={2409.08324},
      archivePrefix={arXiv},
      primaryClass={cond-mat.str-el},
      url={https://arxiv.org/abs/2409.08324}, 
}

@article{Cazalilla_rmp,
  title = {One dimensional bosons: From condensed matter systems to ultracold gases},
  author = {Cazalilla, M. A. and Citro, R. and Giamarchi, T. and Orignac, E. and Rigol, M.},
  journal = {Rev. Mod. Phys.},
  volume = {83},
  issue = {4},
  pages = {1405--1466},
  numpages = {0},
  year = {2011},
  month = {Dec},
  publisher = {American Physical Society},
  doi = {10.1103/RevModPhys.83.1405},
  url = {https://link.aps.org/doi/10.1103/RevModPhys.83.1405}
}

@article{Tovmasyan,
  title = {Effective theory and emergent {$\text{SU}(2)$} symmetry in the flat bands of attractive {Hubbard} models},
  author = {Tovmasyan, Murad and Peotta, Sebastiano and T{\"o}rm{\"a}, P{\"a}ivi and Huber, Sebastian D.},
  journal = {Phys. Rev. B},
  volume = {94},
  issue = {24},
  pages = {245149},
  numpages = {17},
  year = {2016},
  month = {Dec},
  publisher = {American Physical Society},
  doi = {10.1103/PhysRevB.94.245149},
  url = {https://link.aps.org/doi/10.1103/PhysRevB.94.245149}
}

@article{Antebi,
  title = {Drude weight of an interacting flat-band metal},
  author = {Antebi, Ohad and Mitscherling, Johannes and Holder, Tobias},
  journal = {Phys. Rev. B},
  volume = {110},
  issue = {24},
  pages = {L241111},
  numpages = {7},
  year = {2024},
  month = {Dec},
  publisher = {American Physical Society},
  doi = {10.1103/PhysRevB.110.L241111},
  url = {https://link.aps.org/doi/10.1103/PhysRevB.110.L241111}
}

@article{Shi2015,
  author  = {Shi, Zhiwen and Hong, Xiaoping and Bechtel, Hans A. and Zeng, Bo and
             Martin, Michael C. and Watanabe, Kenji and Taniguchi, Takashi and
             Shen, Yuen-Ron and Wang, Feng},
  title   = {Observation of a {Luttinger}-liquid plasmon in metallic single-walled
             carbon nanotubes},
  journal = {Nat. Photon.},
  volume  = {9},
  pages   = {515--519},
  year    = {2015},
  doi     = {10.1038/nphoton.2015.123}
}

@article{Wang2020,
  author  = {Wang, Sheng and Zhao, Sihan and Shi, Zhiwen and Wu, Fanqi and Zhao, Zhiyuan and
             Jiang, Lili and Watanabe, Kenji and Taniguchi, Takashi and Zettl, Alex and
             Zhou, Chongwu and Wang, Feng},
  title   = {Nonlinear {Luttinger} liquid plasmons in semiconducting single-walled carbon
             nanotubes},
  journal = {Nat. Mater.},
  volume  = {19},
  pages   = {986--991},
  year    = {2020},
  doi     = {10.1038/s41563-020-0652-5}
}

@article{Kitamura2026,
    author = {Kitamura, Taisei and Daido, Akito and Yanase, Youichi},
    title = {Quantum geometry in correlated electron phases: From flatband to dispersive band},
    journal = {Appl. Phys. Lett.},
    volume = {128},
    number = {13},
    pages = {130501},
    year = {2026},
    month = {04},
    issn = {0003-6951},
    doi = {10.1063/5.0319517},
    url = {https://doi.org/10.1063/5.0319517},
}

@article{Dutta2023,
  author  = {Dutta, Debasis and Chakraborty, Atasi and Agarwal, Amit},
  title   = {Intrinsic nonreciprocal bulk plasmons in noncentrosymmetric magnetic systems},
  journal = {Phys. Rev. B},
  volume  = {107},
  pages   = {165404},
  year    = {2023},
  doi     = {10.1103/PhysRevB.107.165404},
  eprint  = {2212.02158},
  archivePrefix = {arXiv}
}

@article{Dutta2024,
  author  = {Dutta, Debasis and Agarwal, Amit},
  title   = {Large quantum nonreciprocity in plasmons dragged by drifting electrons},
  journal = {Phys. Rev. B},
  volume  = {110},
  pages   = {045403},
  year    = {2024},
  doi     = {10.1103/PhysRevB.110.045403},
  eprint  = {2312.05949},
  archivePrefix = {arXiv}
}

@article{RodriguezEcharri2026,
  author  = {Rodr{\'i}guez Echarri, {\'A}lvaro and Garc{\'i}a de Abajo, F. Javier and Cox, Joel D.},
  title   = {Nonreciprocal plasmons in one-dimensional carbon nanostructures},
  journal = {Nat. Commun.},
  volume  = {17},
  pages   = {1114},
  year    = {2026},
  doi     = {10.1038/s41467-025-67872-5},
  eprint  = {2509.16109},
  archivePrefix = {arXiv}
}

@article{Gao2019,
  author  = {Gao, Yang and Xiao, Di},
  title   = {Nonreciprocal Directional Dichroism Induced by the Quantum Metric Dipole},
  journal = {Phys. Rev. Lett.},
  volume  = {122},
  pages   = {227402},
  year    = {2019},
  doi     = {10.1103/PhysRevLett.122.227402},
  eprint  = {1810.02728},
  archivePrefix = {arXiv}
}

@FOOTNOTE{fn_localfield,
  note = {Here and in what follows we retain only momentum transfers within the 1BZ. Strictly, the sum over $q$ in
Eq.~\eqref{eq:int1} also contains transfers shifted by $\ell G$ ($\ell\neq0$), which add
$\sum_{\ell\neq0}V(\ell G)\,\rho_{k_1}(\ell G)\rho_{k_2}(-\ell G)$ to $V(0)$ and
$\sum_{\ell\neq0}V(k_2-k_1-\ell G)\,|\bra{u_{n,k_2}}e^{-i\ell G\hat x}\ket{u_{n,k_1}}|^2$ to
$X_n(k_1,k_2)$, where $\rho_k(G)=\bra{u_{n,k}}e^{iG\hat x}\ket{u_{n,k}}$ is a harmonic of the
intracell density. The two additions coincide at $k_1=k_2$, so the Pauli cancellation
$\Gamma_n(k,k;0)=0$ is preserved. These local-field terms are negligible when $V(x)$ is smooth on
the scale of $a$. In the tight-binding treatment of Sec.~\ref{sec:TB} they are included
automatically, since $V_{\sigma\sigma'}(q)$ is periodic in $q$.}
}

@article{Pustilnik2015,
  title = {Solitons in a one-dimensional Wigner crystal},
  author = {Pustilnik, M. and Matveev, K. A.},
  journal = {Phys. Rev. B},
  volume = {91},
  issue = {16},
  pages = {165416},
  numpages = {5},
  year = {2015},
  month = {Apr},
  publisher = {American Physical Society},
  doi = {10.1103/PhysRevB.91.165416},
  url = {https://link.aps.org/doi/10.1103/PhysRevB.91.165416}
}

@misc{Lleopart2025,
      title={Dynamic correlations in Calogero-Sutherland model}, 
      author={G. Lleopart Motis and D. M. Gangardt and M. Pustilnik and G. E. Astrakharchik},
      year={2025},
      eprint={2507.17397},
      archivePrefix={arXiv},
      primaryClass={cond-mat.quant-gas},
      url={https://arxiv.org/abs/2507.17397}, 
}

@article{Pustilnik2006,
  title = {Dynamic Response of One-Dimensional Interacting Fermions},
  author = {Pustilnik, M. and Khodas, M. and Kamenev, A. and Glazman, L. I.},
  journal = {Phys. Rev. Lett.},
  volume = {96},
  issue = {19},
  pages = {196405},
  numpages = {4},
  year = {2006},
  month = {May},
  publisher = {American Physical Society},
  doi = {10.1103/PhysRevLett.96.196405},
  url = {https://link.aps.org/doi/10.1103/PhysRevLett.96.196405}
}

@article{Rozhkov2005,
  author  = {Rozhkov, A. V.},
  title   = {Fermionic Quasiparticle Representation of {Tomonaga-Luttinger} {Hamiltonian}},
  journal = {Eur. Phys. J. B}, volume = {47}, pages = {193--206}, year = {2005},
  doi     = {10.1140/epjb/e2005-00312-3}
}

@article{Fontana2025,
  title = {Quantum Geometry and the Electric Magnetochiral Anisotropy in Noncentrosymmetric Polar Media},
  author = {Fontana, Pierpaolo and Velasco, Victor and Niu, Chang and Ye, Peide D. and Lopes, Pedro V. and de Souza, Kaio E. M. and Moutinho, Marcus V. O. and Lewenkopf, Caio and Neto, Marcello B. Silva},
  journal = {Phys. Rev. Lett.},
  volume = {135},
  issue = {10},
  pages = {106602},
  numpages = {7},
  year = {2025},
  month = {Sep},
  publisher = {American Physical Society},
  doi = {10.1103/7nxc-j62y},
  url = {https://link.aps.org/doi/10.1103/7nxc-j62y}
}

@article{vanSchilfgaarde2006,
  author  = {van Schilfgaarde, M. and Kotani, Takao and Faleev, S.},
  title   = {Quasiparticle Self-Consistent {$GW$} Theory},
  journal = {Phys. Rev. Lett.}, volume = {96}, pages = {226402}, year = {2006},
  doi     = {10.1103/PhysRevLett.96.226402}
}

@article{Aryasetiawan2004,
  author  = {Aryasetiawan, F. and Imada, M. and Georges, A. and Kotliar, G. and Biermann, S. and Lichtenstein, A. I.},
  title   = {Frequency-dependent local interactions and low-energy effective models from electronic structure calculations},
  journal = {Phys. Rev. B}, volume = {70}, pages = {195104}, year = {2004},
  doi     = {10.1103/PhysRevB.70.195104}
}

@article{KingSmith1993,
  author = {King-Smith, R. D. and Vanderbilt, David},
  title = {Theory of polarization of crystalline solids},
  journal = {Phys. Rev. B}, volume = {47}, pages = {1651}, year = {1993},
  doi = {10.1103/PhysRevB.47.1651}}

@article{AlonsoGonzalez2014,
  author  = {Alonso-Gonz{\'a}lez, P. and Nikitin, A. Y. and Golmar, F. and Centeno, A. and Pesquera, A. and V{\'e}lez, S. and Chen, J. and Navickaite, G. and Koppens, F. and Zurutuza, A. and Casanova, F. and Hueso, L. E. and Hillenbrand, R.},
  title   = {Controlling graphene plasmons with resonant metal antennas and spatial conductivity patterns},
  journal = {Science}, volume = {344}, pages = {1369--1373}, year = {2014},
  doi     = {10.1126/science.1253202}
}

@article{Dong2021,
  author  = {Dong, Y. and Xiong, L. and Phinney, I. Y. and Sun, Z. and Jing, R. and McLeod, A. S. and Zhang, S. and Liu, S. and others},
  title   = {Fizeau drag in graphene plasmonics},
  journal = {Nature}, volume = {594}, pages = {513--516}, year = {2021},
  doi     = {10.1038/s41586-021-03640-x}
}

@article{Zhao2021,
  author  = {Zhao, W. and Zhao, S. and Li, H. and Wang, S. and Wang, S. and others},
  title   = {Efficient {Fizeau} drag from {Dirac} electrons in monolayer graphene},
  journal = {Nature}, volume = {594}, pages = {517--521}, year = {2021},
  doi     = {10.1038/s41586-021-03574-4}
}

\end{document}